\documentclass[a4paper,11pt]{article}

\pdfoutput=1 

\usepackage{jheppub} 

\usepackage[T1]{fontenc} 
\usepackage[font=footnotesize,labelfont=bf]{caption}
\usepackage{tikz}
\usepackage{sidecap}
\usepackage{graphicx}
\usepackage{subcaption}
\usepackage{bm}
\usepackage{indentfirst}
\usepackage{amsmath}
\usepackage{enumitem}
\usepackage{dirtytalk}
\usepackage{ulem}
\usepackage{float}
\usepackage{array}
\usepackage{tabularx}
\usepackage{booktabs}
\usepackage{ragged2e}

\usepackage{colortbl}
\definecolor{sectiongray}{gray}{0.94}

\def\beq{\begin{equation}}
\def\eeq{\end{equation}}
\def\bea{\begin{eqnarray}}
\def\eea{\end{eqnarray}}

\newcommand{\dd}{\mathrm{d}}

\def\spose#1{\hbox to 0pt{#1\hss}}
\def\lta{\mathrel{\spose{\lower 3pt\hbox{$\mathchar"218$}}
     \raise 2.0pt\hbox{$\mathchar"13C$}}}
\def\gta{\mathrel{\spose{\lower 3pt\hbox{$\mathchar"218$}}
     \raise 2.0pt\hbox{$\mathchar"13E$}}}

\newcommand{\de}[2]{\kern - #1 em \mathrm{d} #2}

\newcommand{\GRcyl}{ND-GR$_{\rm cyl}$}
\newcommand{\GRsph}{ND-GR$_{\rm sph}$}
\newcommand{\GRtidal}{ND-GR$_{\rm sph+tidal}$}
\newcommand{\NFWSHMR}{NFW$_{\rm SHMR}$}
\newcommand{\NFWfree}{NFW$_{\rm free}$}
\newcommand{\Mond}{MOND}

\title{\boldmath
Galactic rotation curves from non-Dirichlet General Relativity without dark matter}

\author[a]{K. Sravan Kumar}
\author[a,b]{Wolfgang J. R. Enzi}
\author[a]{David Bacon}

\affiliation[a]{Institute of Cosmology and Gravitation, University of Portsmouth,
Dennis Sciama Building, Burnaby Road,
Portsmouth, PO1 3FX, United Kingdom}

\affiliation[b]{INAF $-$ Istituto di Radioastronomia, Via Gobetti 101, I$-$40129, Bologna, Italy}

\emailAdd{sravan.kumar@port.ac.uk}
\emailAdd{wolfgang.enzi@inaf.it}
\emailAdd{david.bacon@port.ac.uk}

\abstract{
We investigate whether the galactic mass discrepancy can arise from a non-Dirichlet variational principle of General Relativity (ND-GR), without introducing dark matter haloes or modifying the Einstein--Hilbert (EH) action. Treating a galaxy as a finite gravitational system, we develop a method of statistical coarse-graining of the canonical geometrical contributions and derive effective Einstein field equations with an additional geometrical source.
In the stationary weak-field regime, this framework yields an effectively pressureless geometrical sector sourced by the observed baryonic matter distribution. We derive new solutions for the gravitational potential that predict galactic rotation curves.
We test these predictions using 143 galaxies from the Spitzer Photometry and Accurate Rotation Curves (SPARC) database and compare them with cosmologically constrained and unconstrained Navarro-Frenk-White (NFW) dark matter halo models and Modified Newtonian Dynamics (MOND), using Bayesian evidence and goodness-of-fit statistics (posterior-averaged normalized $\chi^2$).
The results show that ND-GR provides a favourable or competitive description of the galactic mass discrepancy across all twelve morphological classes in SPARC for the majority of galaxies. The cylindrical ND-GR model achieves a median
$\chi^2\simeq1.03$, comparable to those of
cosmologically constrained (1.24) and unconstrained
(1.01) NFW halo models, and substantially smaller
than that of MOND (2.42). Among the 108 galaxies fitted by ND-GR with $\overline{\chi^2}<2$, ND-GR is preferred or statistically competitive with both NFW models in approximately $90\%$ of cases and with MOND in approximately $70\%$ of cases.
In a companion paper, we further investigate the ND-GR framework using Milky Way rotation-curve observations.
}

\makeatother
\makeatletter
\gdef\@fpheader{}
\makeatother

\begin{document} 
\maketitle
\raggedbottom

\section{Introduction}

Galaxy rotation curves exhibit systematic deviations
from the predictions of the conventional weak-field
formulation of General Relativity (GR) based on the
observed distribution of stars and gas
\cite{Rubin1980,SofueRubin2001,Lelli2016SPARC}.
For a finite, isolated baryonic mass distribution,
the circular velocity is expected to approach
a Keplerian decline, $V_c\propto r^{-1/2}$,
at sufficiently large galactocentric radii.
However, many observed rotation curves remain
approximately flat or continue rising over their
measured outer regions, while others exhibit
declining profiles after an initial increase and flattening behavior. This diversity is found
across galaxies spanning broad ranges of mass,
surface brightness, gas fraction, and morphology
\cite{Lelli2016SPARC}.
The observed radial accelerations also exhibit
an empirical correlation with those calculated
from the baryonic mass distribution, known as
the radial acceleration relation
\cite{McGaugh2016RAR}.
These observations raise a fundamental question:
how do the baryonic matter distribution and the
underlying spacetime geometry determine the
gravitational dynamics of galaxies?

The standard dark-matter interpretation attributes the additional
gravitational field to a non-luminous material halo, commonly described by
Navarro--Frenk--White (NFW), Einasto or related profiles motivated by
cosmological structure formation
\cite{Navarro1997,Navarro2004Einasto,Li2020SPARCHalos}. In particular, the
NFW profile is closely associated with the $\Lambda$CDM (Cold-Dark-Matter) description of
structure formation. Modified Newtonian Dynamics (MOND) follows a different
route and modifies the relation between the baryonic gravitational field and
the observed acceleration below a characteristic acceleration scale
\cite{Milgrom1983,FamaeyMcGaugh2012}. These explanations are physically
distinct, although galaxy rotation curves are normally analysed in the
Newtonian or weak-field regime, as appropriate to their small gravitational
potentials and non-relativistic orbital velocities. Covariant formulations
of MOND have also been developed
\cite{Bekenstein2004TeVeS,SkordisZlosnik2021}, while direct relativistic
calculations of baryonic discs show that conventional post-Newtonian
corrections are far too small to account for the observed discrepancy
\cite{Ciotti2022}. 
Relativistic explanations of galactic rotation curves have also been explored \cite{2020MNRAS.496.2107C,2024MNRAS.529.4681B}, although their physical viability remains debated \cite{2024PhRvD.110f4056C}.
While the dark matter paradigm has achieved considerable observational and theoretical success, the physical nature of dark matter remains an open question. Motivated by this, we investigate whether the canonical geometry of finite gravitational regions can provide an additional gravitational contribution capable of accounting for the galactic mass discrepancy without invoking dark matter.

The metric variation of the Einstein--Hilbert (EH) action
naturally contains the intrinsic and extrinsic geometry of
finite timelike hypersurfaces $\Sigma$. Their canonical
momentum, $\Pi_{ab}=K_{ab}-Kh_{ab}$, underlies the
Brown--York (BY) quasilocal description of gravity
\cite{York1972,GibbonsHawking1977,BrownYork1993,Padmanabhan2014}.
In the conventional Dirichlet formulation of GR, the EH
action is supplemented by the Gibbons--Hawking--York (GHY)
term and the induced metric $h_{ab}$ is held fixed:
\begin{equation}
 \delta(S_{\rm EH}+S_{\rm GHY}+S_{\rm m})=0,
 \qquad \delta h_{ab}\big|_{\Sigma}=0
 \quad\Longrightarrow\quad G_{\mu\nu}=8\pi G T_{\mu\nu}.
 \label{StandGReq}
\end{equation}
Here $S_{\rm m}$ is the matter action.\footnote{Alternatively, the standard Einstein equations can also be formulated without the GHY term as 
\begin{equation}
 \delta(S_{\rm EH}+S_{\rm m})=0,
 \qquad \delta h_{ab}\big|_{\Sigma}=0,\quad \delta(\sqrt{\vert h\vert }K)=0
 \quad\Longrightarrow\quad G_{\mu\nu}=8\pi G T_{\mu\nu}.
 \label{StandGReq1}
\end{equation}}
We consider a
non-Dirichlet (ND) variational formulation of GR based
on the EH action without the GHY term, imposing
\begin{equation}
 \delta\!\left(\sqrt{|h|}\,K\right)=0,
 \qquad \delta h_{ab}\neq0,
 \label{eq:intro_non_dirichlet}
\end{equation}
where $K=h^{ab}K_{ab}$ is the trace of the extrinsic
curvature. The condition correlates variations of the
induced metric and extrinsic curvature, retaining the
canonical pairing $\Pi_{ab}\delta h^{ab}$ in the EH variation.

The macroscopic gravitational description of matter and
radiation relies on the statistical averaging of their
microscopic degrees of freedom. In a similar spirit,
we consider the collective contribution of the canonical
geometry of finite timelike hypersurfaces to the
macroscopic gravitational field. This geometrical
perspective is particularly relevant to galaxies,
whose present gravitational configuration is the
outcome of the evolution, collapse and virialization
of cosmological overdensities. We therefore develop
a statistical description of the canonical geometry
associated with these finite gravitational regions.
The BY tensor characterizes quasilocal energy and stress
per unit surface area, while the macroscopic Einstein
equations involve energy and stress per unit spatial volume.
Even in flat (Minkowski) spacetime, a finite timelike hypersurface
possesses extrinsic curvature due to its embedding.
To isolate the gravitational contribution, we subtract
the canonical momentum of an isometrically matched
hypersurface in Minkowski spacetime. We then combine the residual canonical geometry through
a covariant area-to-volume prescription, which collects
the statistically weighted surface energy contributions
of timelike hypersurfaces per unit physical volume.
The resulting effective energy density provides an
additional geometrical source in the effective
Einstein field equations.
Schematically, the resulting geometrical energy density is
\begin{equation*}
 \rho_{\rm cg}=\frac{A_{\rm eff}}{V_{\rm eff}}
 \langle\varepsilon_\Sigma\rangle,
\end{equation*}
where $\varepsilon_\Sigma$ is the residual BY surface energy
density and $A_{\rm eff}/V_{\rm eff}$ is the statistically
weighted area per unit physical volume.
Table~\ref{tab:dirichlet_ndgr_comparison}
summarizes the common geometrical foundations, the variational
distinction and the statistical construction.

\begin{table}[!htbp]
\centering
\footnotesize
\setlength{\tabcolsep}{4pt}
\renewcommand{\arraystretch}{1.07}
\setlength{\extrarowheight}{1pt}

\begin{tabular}{
 >{\raggedright\arraybackslash\bfseries}p{\dimexpr0.25\linewidth-2\tabcolsep\relax}
 >{\raggedright\arraybackslash}p{\dimexpr0.35\linewidth-2\tabcolsep\relax}
 >{\raggedright\arraybackslash}p{\dimexpr0.40\linewidth-2\tabcolsep\relax}}
\toprule
\rowcolor[gray]{0.88}
Physical aspect
& \textbf{Standard (Dirichlet) GR + CDM}
& \textbf{Non-Dirichlet GR (this work)} \\
\midrule
\multicolumn{3}{l}{\normalfont\itshape Assumptions and Foundations} \\

\rowcolor[gray]{0.95}
Gravitational action
& \multicolumn{2}{c}{Einstein--Hilbert action ($S_{\rm EH}$)} \\

Variation with GHY term
& $\delta(S_{\rm EH}+S_{\rm GHY}+S_{\rm m})=0$
  \newline $\delta h_{ab}|_\Sigma=0$
& --- \\

\rowcolor[gray]{0.95}
Variation without GHY term
& $\delta(S_{\rm EH}+S_{\rm m})=0$
  \newline $\delta h_{ab}|_\Sigma=0$
  \newline $\delta(\sqrt{|h|}K)=0$
& $\delta(S_{\rm EH}+S_{\rm m})=0$
  \newline $\delta(\sqrt{|h|}K)=0$
  \newline $\delta h_{ab}|_\Sigma\neq0$ allowed \newline The variation $\delta\sqrt{|h|}$ is the same
on neighbouring hypersurfaces along their common normal. \\

Hierarchical structure formation
& Growth of overdensities and hierarchical
  assembly of dark matter haloes
& Hierarchical formation of galaxies from overdensities;
  evolution of finite timelike hypersurface geometry \\

\rowcolor[gray]{0.95}
Statistical description
& Coarse-grained distributions of matter
  and radiation, including CDM
& Statistical coarse-graining of matter, radiation and
  hypersurface geometry over finite physical length scales \\

Variational prescription
& Dirichlet variations on all scales
& Dirichlet on Solar System scales (standard Einstein equations);
  non-Dirichlet on galactic and cosmological scales \\

\midrule
\multicolumn{3}{l}{\normalfont\itshape
Physical motivation for additional gravitational effects} \\

\rowcolor[gray]{0.95}
Observational motivation
& \multicolumn{2}{>{\raggedright\arraybackslash}
p{\dimexpr0.75\linewidth-2\tabcolsep\relax}}{
Galactic dynamics and cosmological clustering require additional
 gravity beyond that sourced by baryons in conventional GR.} \\

Cosmological setting
& \multicolumn{2}{>{\raggedright\arraybackslash}
p{\dimexpr0.75\linewidth-2\tabcolsep\relax}}{
Galaxies form from overdensities through turnaround, collapse
and virialization within an evolving, non-asymptotically flat
cosmological spacetime.} \\

\rowcolor[gray]{0.95}
Origin of additional gravity
& Gravitational clustering of non-baryonic cold dark matter
& Statistical geometry of finite timelike hypersurfaces \\

\midrule
\multicolumn{3}{l}{\normalfont\itshape Derived results} \\

\rowcolor[gray]{0.95}
Canonical momentum of timelike hypersurfaces
& \multicolumn{2}{>{\raggedright\arraybackslash}
p{\dimexpr0.75\linewidth-2\tabcolsep\relax}}{
$\Pi_{ab}=K_{ab}-Kh_{ab}$, characterizing the canonical
 geometry of finite timelike hypersurfaces.} \\

Hypersurface term in the action variation
& $\delta S_\Sigma=0$ under Dirichlet conditions
& $\displaystyle\delta S_\Sigma=\frac{1}{2\kappa}
  \int_\Sigma d^3y\sqrt{|h|}\,\Pi_{ab}\delta h^{ab}$ \\

\rowcolor[gray]{0.95}
Effective gravitational source
& Dark matter tensor $T_{\mu\nu}^{\rm dm}$,
  pressureless at leading order
& Area-to-volume coarse-graining of Brown--York energy
  and stress into $T_{\mu\nu}^{\rm cg}$; pressureless in
  the adopted weak-field sector \\

Effective Einstein equations
& $G_{\mu\nu}=\kappa(T_{\mu\nu}^{\rm bar}+T_{\mu\nu}^{\rm dm})$
& $G_{\mu\nu}=\kappa(T_{\mu\nu}^{\rm bar}+T_{\mu\nu}^{\rm cg})$ \\

\rowcolor[gray]{0.95}
Galactic weak-field limit
& $\nabla^2\Phi=4\pi G(\rho_{\rm bar}+\rho_{\rm dm})$
& $\nabla^2\Phi=4\pi G(\rho_{\rm bar}+\rho_{\rm cg})$ \\

Galactic parameters
& Halo mass and concentration informed by cosmological halo formation
& Geometrical length scales and homogeneous modes informed by
  turnaround and matching \\
\bottomrule
\end{tabular}

\caption{
Physical assumptions, motivations and gravitational dynamics
in the standard CDM and ND-GR descriptions. Entries spanning
both columns are shared. The variational principles correspond to
Eqs.~\eqref{StandGReq}, \eqref{StandGReq1} and
\eqref{eq:intro_non_dirichlet}. Radiation and the cosmological
constant are neglected in the galactic field equations.
}
\label{tab:dirichlet_ndgr_comparison}
\end{table}

A cosmological realization of this statistical geometry
is developed in Ref.~\cite{Kumar2026}. For fixed comoving
statistics and conserved residual surface energies, the
area-to-volume factor scales as $a^{-1}$ and the mean
surface energy density as $a^{-2}$, giving a pressureless
geometrical contribution with $\bar\rho_H\propto a^{-3}$
at leading order in the matched weak-curvature regime.
This component can sustain gravitational clustering during
the acoustic oscillations of the photon--baryon plasma.
The cosmological construction motivates the study of its
stationary realization in galaxies, which originate from
expanding overdensities that gradually decouple from the
Hubble expansion, reach turnaround, collapse and virialize
\cite{GunnGott1972,BryanNorman1998,EllisStoeger2009,
Umeh2026BuildingBlock,Umeh2026ZoomIn}. For local gravitational systems such as the Solar
System, we adopt the Dirichlet variational condition,
recovering the standard Einstein field equations.
The cosmological formation history of galaxies
motivates instead non-Dirichlet variations and
geometrical coarse-graining over galactic scales. 

In this work, we derive the effective gravitational
field equations for the stationary weak-field regime.
Under the adopted geometrical symmetries and matching
conditions, we obtain $\Phi=\Psi$ and a pressureless
geometrical source with vanishing anisotropic stress at
leading order. The resulting radial equations admit
baryon-sourced particular solutions and homogeneous modes
expressed in terms of modified Bessel functions, with
formation and matching data determining the geometrical
parameters. Related radial dynamics has been investigated
through the cosmological zoom-in construction involving
matter horizons \cite{Umeh2026Edge}. We compute the
rotation curves for spherical and cylindrical geometries
and consider the leading environmental tidal contribution.

We test the non-Dirichlet GR (ND-GR) framework using rotation curves from the SPARC database
\cite{Lelli2016SPARC}. The ND-GR model, MOND, and NFW descriptions are
confronted with the measured gas, stellar-disc, and bulge contributions from the SPARC data analysis.
For the NFW comparison, we impose cosmologically motivated
stellar-to-halo-mass ratio relations (SHMR) and concentration priors, while the GR model is tested
both in its isolated form and with the leading environmental tidal
contribution with both spherical symmetry and cylindrically symmetric scenarios. We assess the models through direct goodness-of-fit statistics
and Bayesian evidence, thereby accounting for both the quality of the fit
and the prior volume required to obtain it.
The population-level analysis shows that the boundary response is not
restricted to a small number of selected systems. Across the heterogeneous
galaxy sample considered here, the ND-GR models reproduce rotation curves over broad ranges of morphology, surface brightness and data quality. Their sample-averaged goodness of fit is competitive with the MOND and cosmologically constrained NFW benchmarks, while the  GR model applied with cylindrical symmetry gives the strongest sample-averaged Bayesian evidence for some galaxies in the sample. The relative performance shows no strong systematic dependence on galaxy morphology or average signal-to-noise. These results indicate that the non-Dirichlet GR can provide a quantitatively significant contribution to the galactic mass discrepancy arising under its variational prescription considered here. Complementary to the population-level analysis of
SPARC galaxies presented here, we investigate the
Milky Way rotation curve in a companion paper
\cite{KumarEnziBacon2026MW}. The detailed stellar
and gas kinematic measurements of the Milky Way
provide an opportunity to probe the finite-radius
matching of the ND-GR solutions and the transition
towards a Keplerian decline of the rotation curve.

The paper is organized as follows.
In Section~\ref{sec:model_comparison} we introduce the ND-GR model together with the NFW and MOND comparison models using common baryonic inputs. We present a few rotation curves of SPARC galaxies and compare the models. In Section~\ref{sec:GRNDirich} we develop the gravitational construction: it
formulates the non-Dirichlet variational principle, derives the
coarse-grained boundary contribution and its stationary weak-field radial
dynamics, and then relates the homogeneous boundary modes to cosmological
turnaround and galaxy formation.
In Section~\ref{sec:SPARC_analysis} we confront the resulting rotation-curve prediction with the SPARC data and present the goodness-of-fit and Bayesian
model comparisons.
In Section~\ref{sec:discussion} we discuss the physical interpretation,
limitations and implications of the results.

The technical derivations are collected in the appendices.
In Appendix~\ref{app:boundary_to_bulk}, we present the detailed derivation from the
Einstein--Hilbert boundary variation to the coarse-grained geometrical source,
including the normal evolution selected by the non-Dirichlet condition and
the conversion of quasilocal canonical momentum into an effective
four-dimensional contribution.
In Appendix~\ref{app:weak_field_boundary} we derive the weak-field Brown--York
energy and stress, the vanishing gravitational slip and pressure in the
stationary radial sector, the resulting radial field equation, and the
leading environmental tidal correction.
In Appendix~\ref{app:finite_radius_matching} we discuss the complete finite-domain
construction by matching the interior boundary response to the exterior
geometry and discuss the homogeneous contribution
and its large-radius behavior.

\paragraph{Notations.} Throughout this paper, we follow the metric signature $(-+++)$ and $c=1, \kappa=8\pi G$ with $G$ being the gravitational constant. In the figures and tables, whenever we refer to ND-GR, we mean the non-Dirichlet (ND) variational principle formulation of GR that provides additional effective geometrical contributions associated with non-Dirichlet variations.

\section{Galaxy rotation curves from non-Dirichlet GR model, dark matter and MOND}

\label{sec:model_comparison}

\begin{table}[!htbp]
\centering
\footnotesize
\setlength{\tabcolsep}{4pt}
\renewcommand{\arraystretch}{1.07}
\setlength{\extrarowheight}{1pt}

\begin{tabular}{
 >{\raggedright\arraybackslash\bfseries}
 p{\dimexpr0.22\linewidth-2\tabcolsep\relax}
 >{\raggedright\arraybackslash}
 p{\dimexpr0.24\linewidth-2\tabcolsep\relax}
 >{\raggedright\arraybackslash}
 p{\dimexpr0.20\linewidth-2\tabcolsep\relax}
 >{\raggedright\arraybackslash}
 p{\dimexpr0.34\linewidth-2\tabcolsep\relax}}

\toprule
\rowcolor[gray]{0.88}
Physical aspect
& \textbf{NFW+SHMR}
& \textbf{MOND}
& \textbf{Non-Dirichlet GR} \\
\midrule

\multicolumn{4}{l}{\normalfont\itshape Physical foundations} \\

\rowcolor[gray]{0.95}
Origin of additional gravity
& Gravitational clustering of non-baryonic dark matter
& Modified acceleration law
& Statistical canonical geometry of finite timelike
  hypersurfaces \\

Gravitational description
& Halo density profile
  $\rho_{\rm NFW}(r)$
  \newline (Sec.~\ref{sec:dm_halo_models})
& $g_{\rm MOND}=\nu(g_{\rm bar}/a_0)g_{\rm bar}$
  \newline (Sec.~\ref{sec:mond_model})
& Effective geometrical energy--momentum tensor
  $T_{\mu\nu}^{\rm cg}$
  \newline (Sec.~\ref{sec:non_dirichlet_summary}) \\

\rowcolor[gray]{0.95}
Source of Gravity
& Separate baryonic and dark matter contributions
& Direct dependence on baryonic acceleration
& Baryonic distribution sources the geometrical
  radial equations
  \newline (Sec.~\ref{sec:weak_field_summary}) \\

\midrule
\multicolumn{4}{l}{\normalfont\itshape
Model parameters and physical scales} \\

\rowcolor[gray]{0.95}
Additional parameters
& $M_{200},\,c_{200}$
& $a_0$ (fixed)
& Spherical: $r_{\rm cg},\,C_{\rm sph}$ ($q$ fixed)
  \newline Cylindrical: $L_{\rm ax},\,C_{\rm cyl},\,q_{\rm cyl}$
  \newline (Sec.~\ref{sec:gr_boundary_comparison}) \\

Characteristic scales
& Halo scale radius $r_s$ and virial radius $r_{200}$
& Universal acceleration scale $a_0$
& Geometrical coarse-graining lengths:
  $r_{\rm cg}$ (spherical) and $L_{\rm ax}$ (cylindrical) \\

\rowcolor[gray]{0.95}
Stellar-to-halo mass relation
& Cosmologically motivated prior on $M_{200}$
  \cite{Moster2013,Li:2020iib}
& Not required
& Not required \\

Formation information
& Cosmological halo formation
  \newline (Sec.~\ref{sec:dm_halo_models})
& Universal phenomenological acceleration law
& Turnaround geometry, Brown--York energy
  and homogeneous modes
  \newline (Sec.~\ref{sec:matter_horizon_interpretation},
  App.~\ref{app:finite_radius_matching}) \\

\midrule
\multicolumn{4}{l}{\normalfont\itshape
Galactic dynamics and statistical inference} \\

\rowcolor[gray]{0.95}
Squared circular velocity
& $V_{\rm bar}^2+V_{\rm NFW}^2$
  \newline Eq.~\eqref{eq:nfw_rotation_curve}
& $V_{\rm MOND}^2$
  \newline Eq.~\eqref{eq:mond_rotation_curve}
& Spherical: $V_{\rm bar}^2+Y/r$
  \newline Eq.~\eqref{eq:gr_rotation_curve_comparison}
  \newline Cylindrical: $V_{\rm bar}^2+U_{\rm cyl}$
  \newline Eq.~\eqref{eq:cyl_rotation_curve} \\

Statistical benchmark
&  NFW haloes with and without SHMR
  \newline (Table~\ref{tab:Priors_NFW_MOND})
& Algebraic MOND
  \newline (Table~\ref{tab:Priors_NFW_MOND})
& Spherical, spherical with tidal effects,
  and cylindrical geometrical solutions
  \newline (Table~\ref{tab:Priors_GR}) \\

\bottomrule
\end{tabular}

\caption{
Physical foundations, characteristic scales and galactic
dynamics of the NFW, MOND and non-Dirichlet GR descriptions.
All models employ the same observational baryonic inputs
in Eq.~\eqref{eq:dm_velocity_components}.
The NFW models are considered with and without cosmologically
motivated SHMR and mass--concentration priors.
The spherical ND-GR model with environmental tidal effects
contains one additional parameter $\alpha_{\rm tidal}$
(Appendix~\ref{app:weak_field_boundary}).
}
\label{tab:galactic_model_comparison}
\end{table}

The three descriptions compared in this work attribute the galactic mass
discrepancy to physically distinct origins.  In the standard dark-matter (DM)
paradigm, the baryonic stress-energy tensor is supplemented by a
non-luminous matter component.  MOND instead modifies the low-acceleration
relation between the baryonic gravitational field and the observed
acceleration.  In the present construction, the additional gravitational
response arises from the finite-region canonical sector of General
Relativity.  Non-Dirichlet metric variations retain the new terms in the
Einstein--Hilbert action variation, whose coarse-grained contribution enters the effective field equations as a geometrical source,
\begin{equation}
G_{\mu\nu}
=
\kappa
\left(
T^{(m)}_{\mu\nu}
+
T^{\rm cg}_{\mu\nu}
\right).
\label{eq:effective_einstein_comparison}
\end{equation}
Thus, the additional rotational support is attributed neither to a new
matter halo nor to a direct modification of the acceleration law, but to
the macroscopic gravitational response associated with the finite-region
variational problem.  The derivation of \eqref{eq:effective_einstein_comparison} is given in Section~\ref{sec:GRNDirich} and Appendix~\ref{app:boundary_to_bulk}.

Despite their different physical interpretations, all three models are
confronted with the same observed baryonic distribution.  The baryonic
contribution ($V_{\rm bar}$) to the circular velocity ($V_c$) is constructed from the measured gas,
stellar-disc and bulge components of the SPARC mass models
\cite{Lelli2016SPARC}.  The models therefore differ in the physical origin and radial form of the gravitational contribution beyond that generated by the observed baryons.

The
circular velocity squared for a given galaxy is written as
\begin{equation}
V_{{\rm c}}^2(r)= V_{\rm bar}^2(r) +V_{\rm model}^2(r) = 
V_{\rm gas}^2(r)
+\Upsilon_d V_{\rm disc}^2(r)
+\Upsilon_b V_{\rm bulge}^2(r)
+V_{\rm model}^2(r)\,,
\label{eq:dm_velocity_components}
\end{equation}
where the stellar mass-to-light ratios for the disc and bulge components are
\(\Upsilon_d\) and \(\Upsilon_b\), respectively. 
For bulgeless galaxies in SPARC data, the bulge term and
\(\Upsilon_b\) are absent. The $V_{\rm model}^2$ is the contribution from DM, MOND, or the non-Dirichlet GR we study in this paper. 

In this section, we summarize the DM (with NFW halo), MOND, and the non-Dirichlet GR models that we study with SPARC (Spitzer Photometry \& Accurate Rotation Curves) data of 165 galaxies \cite{Lelli2016}.  We introduce the parameter space of each model and discuss the expected priors briefly for them, which we will use to study Bayesian evidence and goodness-of-fit statistics in Sec.~\ref{sec:SPARC_analysis}.

\begin{figure}
    \centering
    \includegraphics[width=0.9\linewidth]{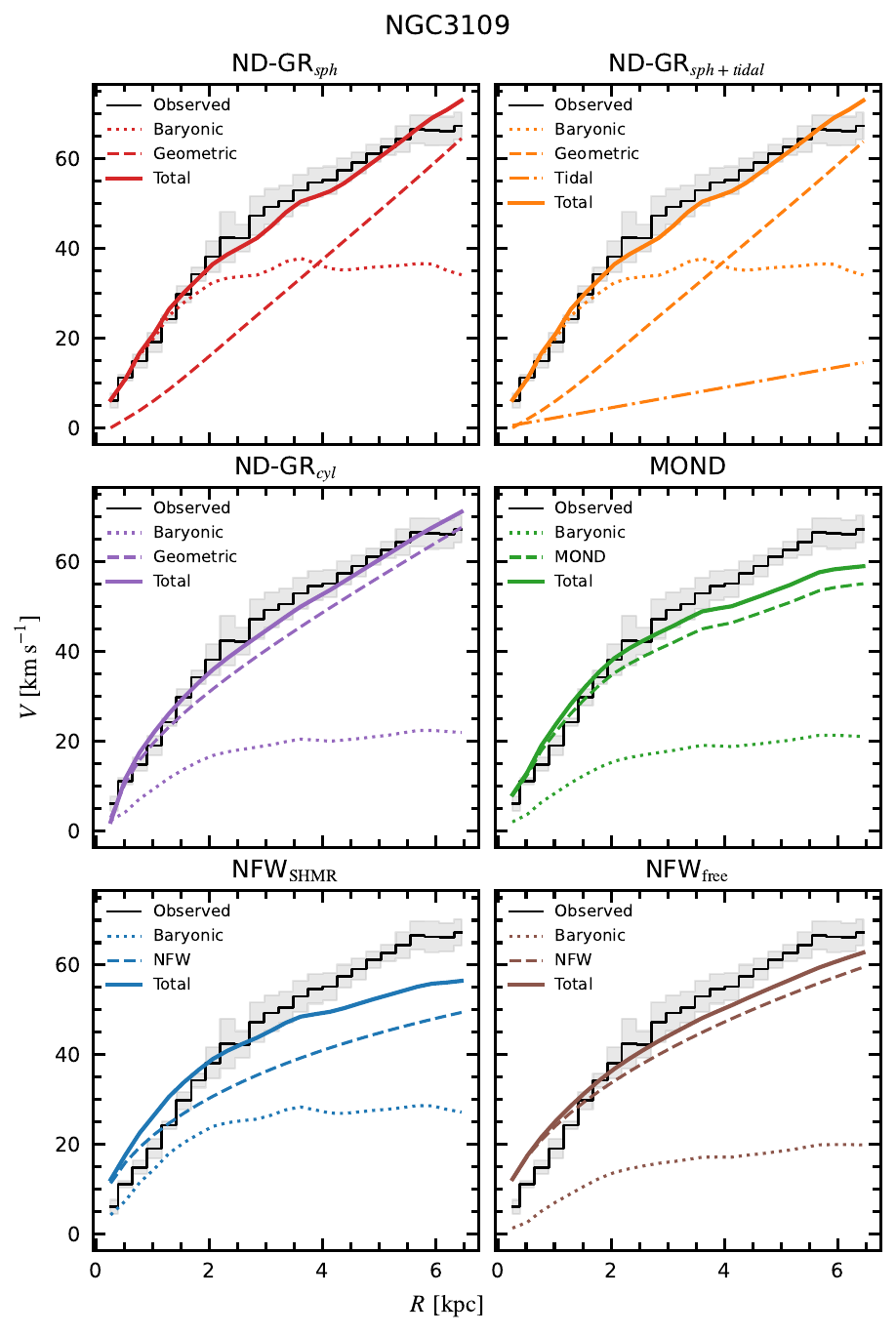}
    \caption{Model decomposition of the rotation curve of NGC3109, illustrating
the corrections introduced by each model relative to the Newtonian contribution $V_{\rm bar}^2$ of the observed baryonic matter. The black stepped line shows the observed rotation curve, with shaded $1\sigma$ uncertainties. Solid lines represent the total model predictions, dotted lines the Newtonian baryonic contribution (as in the standard Dirichlet formulation of GR), and dashed or dash-dotted lines the additional model-dependent terms. We emphasize that, in both ND-GR and MOND, these corrections are not independent of the baryonic distribution.}
    \label{fig:exampleNGC3109}
\end{figure}

\begin{figure}
    \centering
    \includegraphics[width=0.9\linewidth]{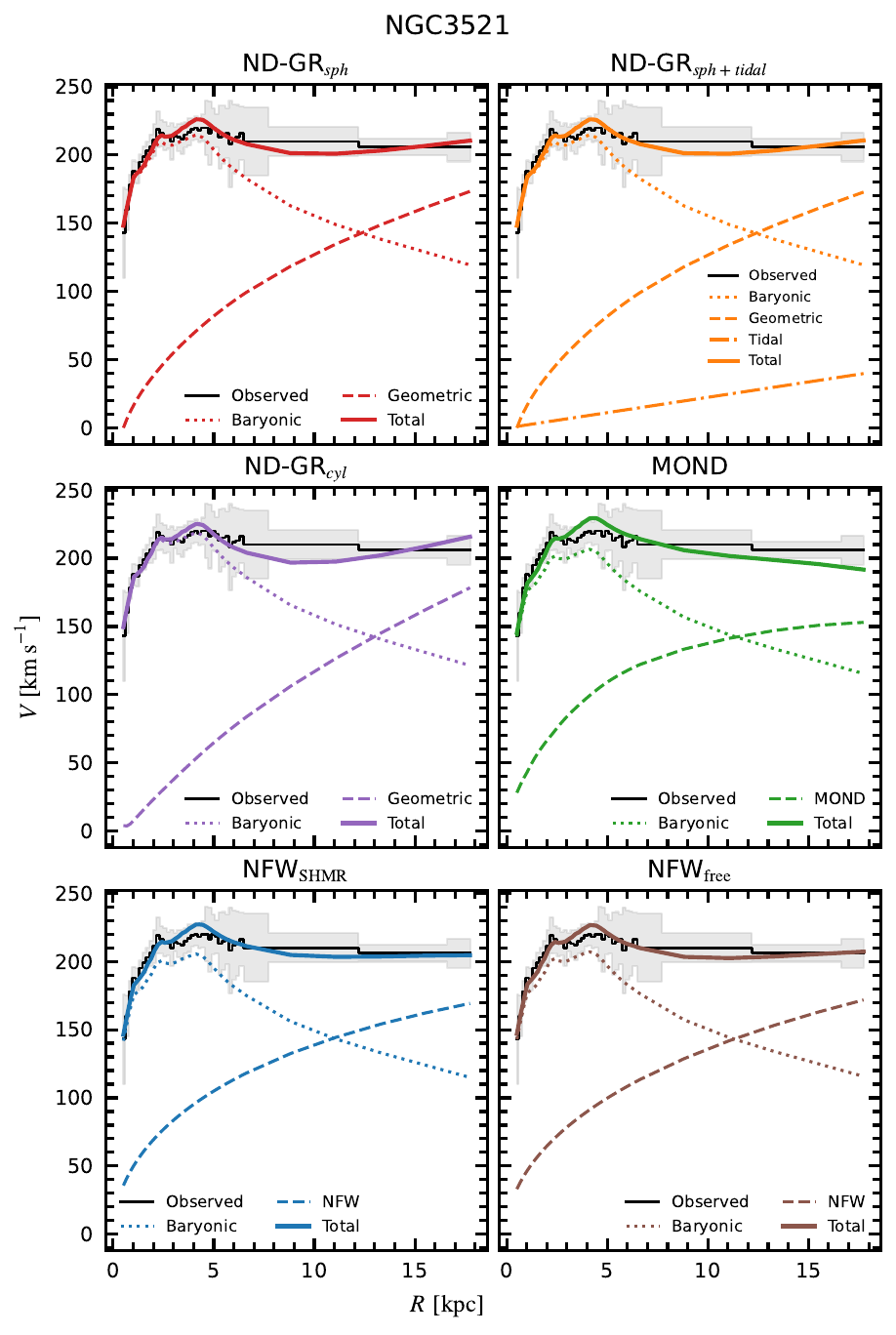}
    \caption{Same as Figure \ref{fig:exampleNGC3109} but for NGC3521 which highlights the (almost) flat rotation curves.}
    \label{fig:exampleNGC3521}
\end{figure}

Before discussing the models in detail, we illustrate their predictions for two extensively studied galaxies:
NGC 3109, an important test case for dark-matter halo profiles \cite{Carignan1985NGC3109,Carignan2013NGC3109},
and NGC 3521, whose rotation curve has been investigated since the pioneering measurements of Burbidge et al. and subsequently through extended H\,{\sc i} observations
\cite{Burbidge1964NGC3521,Casertano1991,deBlok2008}. The corresponding model comparisons are shown in Figs.~\ref{fig:exampleNGC3109} and
\ref{fig:exampleNGC3521}.

\subsection{Dark-matter comparison models: averaging and virialized haloes}
\label{sec:dm_halo_models}

In the standard dark-matter interpretation, the measured baryonic components
are supplemented by an approximately spherical dark matter halo. For simplicity, we will assume throughout this work a Navarro-Frenk-White (NFW) mass profile \citep[][]{NFW1997}. 

At the level of rotation-curve fitting, the halo contribution is obtained from
the Newtonian spherical relation
\begin{equation}
M_{\rm NFW}(<r)
=
4\pi\int_0^r \rho_{\rm NFW}(s)s^2\,\dd s,
\qquad
V_{\rm model}^2 = V_{\rm NFW}^2(r)
=
\frac{GM_{\rm NFW}(<r)}{r}.
\label{eq:halo_velocity_general}
\end{equation}
This is the weak-field limit of a relativistic description in which dark
matter supplies an additional stress-energy tensor. The halo profiles used in
practice are, however, most naturally understood through the cosmological
formation of gravitationally bound structures.

Collisionless \(N\)-body simulations evolve an initially inhomogeneous matter
distribution under its self-gravity. After an overdense region decouples from
the cosmological expansion, it turns around and collapses; phase mixing and
violent relaxation produce an approximately stationary, gravitationally bound
configuration. The resulting three-dimensional particle distribution is then
reduced to a one-dimensional radial profile by averaging over spherical
shells,
\begin{equation}
\left\langle\rho\right\rangle_{\Omega}(r)
=
\frac{1}{4\pi}
\int_{\mathbb S^2}
\rho(r,\Omega)\,\dd\Omega.
\label{eq:halo_shell_average}
\end{equation}
The NFW profile provides a phenomenological description of these
spherically averaged, approximately virialized particle distributions, rather
than sharp-edged solutions terminating at a prescribed radius
\cite{Navarro1997,Navarro2004Einasto}.
At turnaround, the expanding spherical overdensity
reaches its maximum physical radius $R_{\rm ta}$,
where its kinetic energy vanishes. For a uniform
sphere of conserved mass $M$ and physical radius $R$,
the Newtonian gravitational potential energy is
$W(R)=-3GM^2/(5R)$. Conservation of mechanical
energy between turnaround and virialization,
together with the virial relation
$2K_{\rm vir}+W_{\rm vir}=0$, gives
\begin{equation}
W_{\rm ta}=\frac12 W_{\rm vir},
\qquad
R_{\rm vir}=\frac{R_{\rm ta}}{2}.
\end{equation}
The collapsed object is consequently eight times denser than at turnaround,
while the background density decreases by a factor of four between turnaround
and the formal collapse time. Thus
\begin{equation}
\Delta_{\rm vir}
=
8\times4\times\Delta_{\rm ta}
=
18\pi^2
\simeq177.65.
\label{eq:eds_virial_overdensity}
\end{equation}
The commonly used replacement \(18\pi^2\rightarrow200\) is a standardized
spherical-overdensity convention \cite{BryanNorman1998,White2001}.
Accordingly, the halo radius $r_{200}$ and enclosed mass $M_{200}$
are defined through the mean density within $r_{200}$,
\begin{equation}
\bar\rho(<r_{200})
\equiv
\frac{3M_{200}}{4\pi r_{200}^3}
=
200\rho_{\rm crit},
\qquad
M_{200}
=
\frac{4\pi}{3}\,
200\rho_{\rm crit}r_{200}^3.
\label{eq:halo_spherical_overdensity}
\end{equation}
The radius $r_{200}$ therefore characterizes the spatial
extent within which the mean enclosed density reaches
$200\rho_{\rm crit}$. It provides a conventional scale
for specifying the mass and size of a collapsed halo.

The NFW DM halo profile \cite{Navarro1997} is
\begin{equation}
\rho_{\rm NFW}(r)
=
\frac{\rho_s}{x(1+x)^2},
\qquad
x\equiv\frac{r}{r_s},
\label{eq:nfw_density}
\end{equation}
where \(r_s\) and \(\rho_s\) are the scale radius and scale density. Direct
integration gives
\begin{equation}
M_{\rm NFW}(<r)
=
4\pi\rho_s r_s^3 f(x),
\qquad
f(x)
=
\ln(1+x)-\frac{x}{1+x}.
\label{eq:nfw_enclosed_mass}
\end{equation}
Because \(M_{\rm NFW}(<r)\) grows logarithmically as \(r\rightarrow\infty\),
the profile has no finite formal total mass.   
The conventional parametrization of the NFW profile is \cite{Navarro1997}
\begin{equation}
c_{200}\equiv\frac{r_{200}}{r_s},
\qquad
y\equiv\frac{r}{r_{200}},
\qquad
V_{200}^2\equiv\frac{GM_{200}}{r_{200}}.
\end{equation}
Normalizing the enclosed mass at \(r_{200}\) then gives
\begin{equation}
M_{\rm NFW}(<r)
=
M_{200}
\frac{f(c_{200}y)}{f(c_{200})},
\qquad
V_{\rm NFW}^2(r)
=
V_{200}^2
\frac{f(c_{200}y)}
     {y f(c_{200})}.
\label{eq:nfw_rotation_curve}
\end{equation}
The pairs \((\rho_s,r_s)\) and \((M_{200},c_{200})\) are equivalent
parametrizations. The NFW fit therefore has the physical parameter vector 
\begin{equation}
\boldsymbol{\theta}_{\rm NFW}
=
\{\Upsilon_d,\Upsilon_b,M_{200},c_{200}\},
\label{eq:nfw_parameter_vector}
\end{equation}
which is distinct for each galaxy.
In order to obtain NFW halo parameters consistent with expectations from $\Lambda$CDM, we follow the prescription of \cite[][]{Li:2020iib}, which has previously been applied to the SPARC galaxies. In particular, we adopt the stellar-to-halo mass relation (SHMR) of \cite[][]{Moster2013},
\begin{equation}
\frac{M_\star(M_{200})}{M_{200}} =
2 N \left[
\left(\frac{M_{200}}{M_1}\right)^{-\beta}
+
\left(\frac{M_{200}}{M_1}\right)^{\gamma}
\right]^{-1},
\end{equation}
to relate the stellar mass to the halo mass. We impose this relation as a prior, allowing for an intrinsic scatter of $0.15$ dex.
For each sampled value of $M_{200}$, we additionally impose the halo mass--concentration relation of \cite{2008MNRAS.391.1940M},
\begin{equation}
\log_{10} c_{200}(M_{200}) =
0.830 - 0.098\log_{10}\left(
\frac{M_{200}}{10^{12}h^{-1}M_\odot}
\right),
\end{equation}
following the implementation adopted by \cite{Li:2020iib} for NFW haloes. We allow for an intrinsic scatter of $0.11$ dex around the mean relation. Together, the SHMR and mass-concentration relations define our $\Lambda$CDM-motivated priors on the dark matter haloes of the SPARC galaxies. 

On top of this prior we also consider a more generic prior with $r_{\rm s} \sim \mathcal{U}(R_{\rm min}/30,R_{\rm max}\times 30))$ and $\log_{10} \rho_{\rm s} / (M_\odot /\rm kpc^3)  \sim \mathcal{U}(-3,8)$, independent of the galaxy's stellar mass. We use this model to see whether the evidence can increase for more/less massive and more/less concentrated haloes than expected for the adopted SHMR and concentration-mass relation.

\subsection{Modified Newtonian Dynamics}
\label{sec:mond_model}

Modified Newtonian Dynamics (MOND) attributes the mass discrepancy in
galaxies to a change in the relation between the baryonic gravitational field
and the physical acceleration, rather than to an additional material halo
\cite{Milgrom1983,FamaeyMcGaugh2012}. In this mode, we define
\begin{equation}
g_{\rm bar}(r)
=
\frac{V_{\rm bar}^2(r)}{r},
\qquad
g_{\rm MOND}(r)
=
\frac{V_{\rm MOND}^2(r)}{r},
\label{eq:mond_accelerations}
\end{equation}
where \(V_{\rm bar}\) is given by Eq.~\eqref{eq:dm_velocity_components}. The MOND relation can 
be written as
\begin{equation}
g_{\rm MOND}
=
\nu\!\left(\frac{g_{\rm bar}}{a_0}\right)g_{\rm bar},
\label{eq:mond_nu_general}
\end{equation}
where \(a_0\) is a universal acceleration scale of order
\(10^{-10}\,{\rm m\,s^{-2}}\). The interpolation function must satisfy
\begin{equation}
\nu(y)\longrightarrow
\begin{cases}
1, & y\gg1,\\[1mm]
y^{-1/2}, & y\ll1,
\end{cases}
\label{eq:mond_nu_limits}
\end{equation}
so that Newtonian dynamics is recovered at high acceleration, while
\begin{equation}
g_{\rm MOND}
\simeq
\sqrt{a_0g_{\rm bar}}
\label{eq:deep_mond_relation}
\end{equation}
in the deep-MOND regime.
For the SPARC comparison, we adopt the commonly used radial-acceleration
interpolation function \cite{McGaugh2016RAR},
\begin{equation}
\nu(y)
=
\frac{1}{1-\exp(-\sqrt{y})}.
\label{eq:mond_interpolation}
\end{equation}
The predicted rotation curve is therefore
\begin{equation}
\boxed{
V_{\rm MOND}^2(r)
=
\frac{V_{\rm bar}^2(r)}
{1-\exp\!\left[
-\sqrt{V_{\rm bar}^2(r)/(r a_0)}
\right]} .
}
\label{eq:mond_rotation_curve}
\end{equation}
This prescription acts on the total baryonic acceleration, so the observed
gas, disc and bulge geometries are already contained in \(V_{\rm bar}\); no
spherical dark component is added.

For an isolated finite baryonic mass \(M_{\rm bar}\), the deep-MOND limit
gives
\begin{equation}
V_{\rm MOND}^4
\longrightarrow
G M_{\rm bar}a_0,
\label{eq:mond_btfr}
\end{equation}
which produces an asymptotically flat rotation curve and the baryonic
Tully–Fisher scaling.
If \(a_0\) is fixed to its universal value, the galaxy-level parameter vector
is
\begin{equation}
\boldsymbol{\theta}_{\rm MOND}
=
\{\Upsilon_d,\Upsilon_b\},
\label{eq:mond_parameter_vector}
\end{equation}
If \(a_0\) is instead
inferred separately from each rotation curve, it must be included as an
additional model parameter. The baseline comparison used here is the
isolated-galaxy algebraic prescription; including a MOND external-field
effect would require an additional environmental assumption and parameter.

\subsection{Galactic rotation curves from non-Dirichlet GR}
\label{sec:gr_boundary_comparison}

In our formulation, a galaxy is described as a finite gravitational region enclosed by a family of neighboring timelike world tubes.  Their canonical geometry affects the galactic dynamics by the non-Dirichlet condition in Eq.~\eqref{eq:intro_non_dirichlet}. 
The reference-subtracted Brown--York momentum on each world tube is combined over
its spatial cuts to construct the effective geometrical source appearing in Eq.~\eqref{eq:effective_einstein_comparison}.  The reference is a flat, isometrically matched surface; consequently, the canonical energy depends on the total galactic gravitational potential, including the baryonic field \cite{BrownYork1993}.  Sections~\ref{sec:non_dirichlet_summary} and \ref{sec:weak_field_summary} develop the new variational principle of GR and the effective equations of motion in the weak field static limit. In this limit, we establish that the geometric contributions to the effective field equations become pressure-less, free from anisotropies, with the two  Bardeen potentials being equal in magnitude.

\subsubsection{Spherically symmetric case}

In the case of spherical symmetry, the modified Poisson equation that emerges is 
\begin{equation}
 \nabla^2\Phi_{\rm tot}
 =4\pi G\rho_{\rm bar}+\frac{\mathcal E(r)}{2r_{\rm cg}},
 \label{eq:boundary_poisson_comparison}
\end{equation}
where $r_{\rm cg}$ is the characteristic length associated with the
surface-to-volume normalization.  The scalar $\mathcal E$ has units of
inverse length and is determined by the cumulative Brown--York energy from
the coarse-grained family of timelike hypersurfaces.  Its radial relation to the total potential is
\begin{equation}
 \frac{d}{dr}\bigl[r^2\mathcal E(r)\bigr]
 =2r\Phi_{\rm tot}'(r).
 \label{eq:boundary_flow_comparison}
\end{equation}
Thus the geometry of the hypersurface family and the gravitational field
are determined together.
The total field $\Phi_{\rm tot}$ here is the sum of the measured baryonic contribution and
the additional geometrical potential
\begin{equation}
 \Phi_{\rm tot}=\Phi_{\rm bar}+\Phi_{\rm cg},\qquad
 Y(r)\equiv r^2\Phi_{\rm cg}'(r),
 \label{eq:Y_definition_comparison}
\end{equation}
with $V_{\rm bar}^2(r)=r\Phi_{\rm bar}'(r)$.  The equations above give the
radial equation
\begin{equation}
 \boxed{Y''(r)-\frac{Y(r)}{r_{\rm cg}r}
 =\frac{V_{\rm bar}^2(r)}{r_{\rm cg}}.}
 \label{eq:Y_master_comparison}
\end{equation}
Its solution consists of the baryon-sourced particular integral $Y_p$ and
two independent homogeneous geometrical modes in terms of modified Bessel functions 
\begin{align}
 Y(r)&=Y_p(r)+C_{\rm sph}\bigl[g_1(r)+qg_2(r)\bigr],
 \label{eq:Y_solution_comparison}\\
 g_1(r)&=x I_1(x),\qquad g_2(r)=x K_1(x),\qquad
 x=2\sqrt{\frac{r}{r_{\rm cg}}},
 \label{eq:bessel_modes_comparison}
\end{align}
where $I_1$ and $K_1$ are modified Bessel functions
\cite{Olver2010NIST}.  The galaxy-dependent $C_{\rm sph}$ determines the
amplitude, whereas $q$ determines the mixture of the two homogeneous modes. 
Using the Wronskian
$W[g_1,g_2]=-2/r_{\rm cg}$ and the source
$V_{\rm bar}^2/r_{\rm cg}$ in
Eq.~\eqref{eq:Y_master_comparison}, we can derive the particular solution as
\begin{equation}
\begin{aligned}
Y_p(r)=\frac12\Bigg[
g_1(r)\int_{r_0}^{r}
g_2(s)V_{\rm bar}^2(s)\,ds
-g_2(r)\int_{r_0}^{r}
g_1(s)V_{\rm bar}^2(s)\,ds
\Bigg].
\end{aligned}
\label{eq:sph_green_particular}
\end{equation}
Here $r_0$ is a reference radius, chosen to be
the first observed SPARC galaxy radius $r_{\min}$
in our numerical analysis. This choice gives
$Y_p(r_0)=Y_p'(r_0)=0$, while the homogeneous
modes determine the remaining integration data.

The parameters $r_{\rm cg}$, $C_{\rm sph}$ and $q$ of the
homogeneous solution can be related to the cosmological
formation history of a galaxy. As a first estimate, we
consider an initially overdense spherical matter region
that gradually decouples from the cosmic expansion,
reaches a maximum physical extent, and subsequently
undergoes gravitational collapse
\cite{GunnGott1972,BryanNorman1998,
Umeh2026BuildingBlock,Umeh2026ZoomIn}.
At turnaround, the outer matter surface reaches its
maximum areal radius $R_\Sigma$, where the expansion
of the matter congruence vanishes,
\begin{equation}
 \Theta_m\equiv\nabla_\mu u_m^\mu=0
 \quad\text{on }\Sigma_{\rm ta}.
 \label{eq:turnaround_comparison}
\end{equation}
Here $u_m^\mu$ is the matter four-velocity and
$\Sigma_{\rm ta}$ denotes the matter worldtube at
turnaround. For spherical dust collapse in an
Einstein--de Sitter background, the density contrast
and the ratio of the quadratic Brown--York energies are
\begin{equation}
 \Delta_{\rm ta}=\frac{\rho_{\rm in}}{\rho_{\rm bg}}
 =\frac{9\pi^2}{16},
 \qquad
 \mathcal F_{\rm ta}
 =\frac{E_{\rm BY,bg}^{(2)}}{E_{\rm BY,in}^{(2)}}
 =\Delta_{\rm ta}^{-2}
 =\left(\frac{4}{3\pi}\right)^4\simeq0.03245.
 \label{eq:turnaround_memory_comparison}
\end{equation}
Here $\rho_{\rm in}$ and $\rho_{\rm bg}$ denote the
interior and background matter densities at turnaround.
The energy ratio follows from
$E_{\rm BY}^{(2)}\propto M^2/R$, evaluated at the same
areal radius.

The area-to-volume normalization of the spherical
formation region, $4V_\Sigma/A_\Sigma=4R_\Sigma/3$,
weighted by $\mathcal F_{\rm ta}$, determines the
characteristic radial scale $r_{\rm cg}$.
Furthermore, matching the logarithmic slope of the
homogeneous modes to the formation-time behavior
$Y_{\rm form}\propto R^3$ determines their relative
amplitude $q$. To leading order in $R_\Sigma/r_{\rm cg}$,
these relations give
\begin{equation}
 r_{\rm cg}=\frac43\Delta_{\rm ta}^{2}R_\Sigma,
 \qquad
 q\simeq-\frac{4R_\Sigma}{3r_{\rm cg}}
 \simeq-\Delta_{\rm ta}^{-2}\simeq-0.03245.
 \label{eq:rstar_q_comparison}
\end{equation}
The overall amplitude $C_{\rm sph}$ is related to the
quadratic Brown--York energy of the initial matter
region and its subsequent evolution through collapse
and virialization. These relations provide
formation-motivated estimates under idealized spherical
collapse. Their detailed derivation, including the
finite-radius matching and amplitude normalization,
is presented in
Section~\ref{sec:matter_horizon_interpretation}
and Appendix~\ref{app:finite_radius_matching}.

The predicted circular speed is
\begin{equation}
 \boxed{V_{\rm c}^2(r)=V_{\rm bar}^2(r)+V_{\rm ND-GR}^2\,,\quad V_{\rm ND-GR}^2= \frac{Y(r)}{r}}
 \label{eq:gr_rotation_curve_comparison}
\end{equation}
With the spherical-collapse value of $q$, the baseline parameter set is
\begin{equation}
 \boldsymbol\theta_{\rm ND-GR}
 =\{\Upsilon_d,\Upsilon_b,r_{\rm cg},C_{\rm sph}\},
 \label{eq:gr_parameter_vector}
\end{equation}
Note that the parameter space \eqref{eq:gr_parameter_vector} is specific for each galaxy because every galaxy's size, baryonic content and initial conditions of its formation are different. 
The homogeneous
solution applies within the finite hypersurface domain; its exterior
continuation is specified in Appendix~\ref{app:finite_radius_matching}.
For galaxies requiring an environmental contribution, the leading
azimuthally averaged tidal correction adds $\alpha_{\rm tidal}r^2$ to
$V_{\rm ND-GR}^2$, with $\alpha_{\rm tidal}$ treated as one additional parameter
(Appendix~\ref{app:weak_field_boundary}).

\subsubsection{Cylindrical symmetric case}

Since SPARC galaxies are predominantly disc-dominated systems
\cite{Lelli2016}, we also consider a cylindrical realization
of the statistical geometry of timelike hypersurfaces,
adapted to the approximately axisymmetric structure of
galactic discs. We describe the finite galactic region
through a family of timelike hypersurfaces with cylindrical
spatial cuts and assume that the gravitational potentials
are independent of the azimuthal angle and the axial
coordinate $z$. In this stationary, axially uniform
approximation, the total gravitational potential and
the geometrical contribution are written as
\begin{equation}
 \Phi_{\rm tot}(R)=\Phi_{\rm bar}(R)+\Phi_{\rm cg}(R),
 \qquad
 U_{\rm cyl}(R)\equiv R\Phi_{\rm cg}'(R),
\end{equation}
where $R$ is the cylindrical radius measured from the
galactic symmetry axis, and a prime denotes differentiation
with respect to $R$. The quantity $U_{\rm cyl}(R)$ has
dimensions of squared velocity and represents the
additional geometrical contribution to the circular
velocity squared. Applying the cylindrical radial
reduction of the coarse-grained gravitational field
equations yields
\begin{equation}
 \boxed{
 U_{\rm cyl}''(R)
 -\frac{U_{\rm cyl}(R)}{L_{\rm ax}R}
 =\frac{V_{\rm bar}^2(R)}{L_{\rm ax}R}.
 }
 \label{eq:cyl_model_main}
\end{equation}
Here $L_{\rm ax}$ is the characteristic length associated
with the cylindrical surface-to-volume normalization,
which governs the radial behaviour of the geometrical
modes. The derivation from the Brown--York energy of
cylindrical timelike hypersurfaces is presented in
Section~\ref{sec:gal_cylindrical_geometry}.

The solution is
\begin{align}
 U_{\rm cyl}(R)&=U_{p,\rm cyl}(R)
   +C_{\rm cyl}\left[g_{1,\rm cyl}(R)+q_{\rm cyl}g_{2,\rm cyl}(R)\right],
 \label{eq:cyl_model_solution}\\
 g_{1,\rm cyl}(R)&=xI_1(x),\qquad
 g_{2,\rm cyl}(R)=xK_1(x),\qquad
 x=2\sqrt{\frac{R}{L_{\rm ax}}},
 \label{eq:cyl_model_modes}
\end{align}
where $U_{p,\rm cyl}$ is the baryon-sourced Green-function particular
solution and $I_1,K_1$ are modified Bessel functions
\cite{Olver2010NIST}. 
Using
$W[g_{1,\rm cyl},g_{2,\rm cyl}]=-2/L_{\rm ax}$
and the source $V_{\rm bar}^2/(L_{\rm ax}R)$,
this gives
\begin{equation}
\begin{aligned}
U_{p,\rm cyl}(R)=\frac12\Bigg[
g_{1,\rm cyl}(R)
\int_{R_0}^{R}
\frac{g_{2,\rm cyl}(s)V_{\rm bar}^2(s)}{s}\,ds
-g_{2,\rm cyl}(R)
\int_{R_0}^{R}
\frac{g_{1,\rm cyl}(s)V_{\rm bar}^2(s)}{s}\,ds
\Bigg].
\end{aligned}
\label{eq:cyl_green_particular}
\end{equation}
As in the spherical calculation, we choose
$R_0=R_{\min}$, the first observed SPARC radius.
The particular solution then satisfies
$U_{p,\rm cyl}(R_0)=U_{p,\rm cyl}'(R_0)=0$.
The homogeneous coefficients retain the
remaining integration data.

The predicted squared circular speed is therefore
\begin{equation}
V_{\rm c}^2(R)=V_{\rm bar}^2(R)+U_{p,\rm cyl}(R)+V_{\rm ND-GR, cyl}^2,\quad V_{\rm ND-GR, cyl}^2=C_{\rm cyl}\left[g_{1,\rm cyl}(R)+q_{\rm cyl}g_{2,\rm cyl}(R)\right]
 \label{eq:cyl_rotation_curve}
\end{equation}
The amplitude $C_{\rm cyl}$ has dimensions of velocity 
squared, whereas the spherical amplitude $C_{\rm sph}$ 
in Eq.~\eqref{eq:Y_solution_comparison} has dimensions 
of length times velocity squared. For the SPARC 
analysis, we parametrize the cylindrical length scale 
and amplitude relative to the observed galactic scales,
\begin{equation}
 L_{\rm ax}=R_{\rm last}L_{\rm rel},\qquad
 C_{\rm cyl}=V_{\rm obs}^2(R_{\rm last})C_{\rm rel},
 \label{eq:cyl_code_parameters}
\end{equation}
where $R_{\rm last}$ and $V_{\rm obs}(R_{\rm last})$
are the last observed radius and the corresponding
circular velocity of each galaxy. The dimensionless
parameters $L_{\rm rel}$ and $C_{\rm rel}$ therefore
characterize the radial scale and amplitude of the
homogeneous geometrical contribution, respectively.

The formation of galactic discs involves angular
momentum, anisotropic collapse and more general matter
distributions than those considered in spherical
collapse. The spherical turnaround matching in
Eq.~\eqref{eq:rstar_q_comparison} motivates a negative
relative amplitude of the homogeneous modes,
$q\simeq-0.03245$. We accordingly adopt a broader
prior $q_{\rm cyl}\in[-1,0]$ for the cylindrical
geometry. For $C_{\rm cyl}>0$, this choice ensures
\begin{equation}
 U_{h,\rm cyl}'(R)
 =\frac{2C_{\rm cyl}}{L_{\rm ax}}
 \left[I_0(x)-q_{\rm cyl}K_0(x)\right]>0,
 \label{eq:cyl_mode_monotonicity}
\end{equation}
where $U_{h,\rm cyl}$ is the homogeneous part of
Eq.~\eqref{eq:cyl_model_solution}. Here $I_0$ and $K_0$ are the modified Bessel functions
of the first and second kinds of order zero, respectively. Thus, the homogeneous geometrical contribution to the squared circular
velocity increases with radius.

The parameter space of the cylindrical ND-GR model is
\begin{equation}
 \boxed{
 \boldsymbol{\theta}_{\rm cyl}
 =\{\Upsilon_d,\Upsilon_b,q_{\rm cyl},
 C_{\rm rel},L_{\rm rel}\}.
 }
 \label{eq:cyl_parameter_vector}
\end{equation}
We adopt logarithmically uniform priors on $C_{\rm rel}$ and $L_{\rm rel}$ and a uniform prior on $q_{\rm cyl}$,
as summarized in Table~\ref{tab:Priors_GR}.
The three geometrical parameters are inferred for each galaxy, reflecting differences in their formation
history and spatial geometry. The cylindrical model
considered here contains no additional tidal parameter.
In Section~\ref{sec:gal_cylindrical_geometry}, we derive the cylindrical radial equation from the statistical
geometry of timelike hypersurfaces.

We have discussed so far the physical distinctions between the models in their treatment of the additional gravitational field.
Table~\ref{tab:galactic_model_comparison} summarizes the
corresponding sources, galactic parameters and formation
assumptions. A distinction between the ND-GR and NFW descriptions concerns the role of the stellar-to-halo mass relation (SHMR). In the cosmologically constrained NFW description, SHMR provides a statistical relation between the observed stellar mass and the mass of an additional dark matter
halo. In the present framework, the baryonic distribution enters directly into the geometrical radial field equation, while the homogeneous solutions encode the canonical geometry and formation data of the finite galactic region. Consequently, the gravitational contribution beyond the observed baryons
is determined without introducing a separate halo mass
or imposing a stellar-to-halo mass relation.

\section{Non-Dirichlet GR contributions to galactic rotation curves}

\label{sec:GRNDirich}

In this section, we develop the non-Dirichlet GR
construction underlying the galactic rotation-curve predictions. We first examine the canonical geometry of finite timelike hypersurfaces and its statistical
coarse-graining into an effective geometrical source. We then derive the stationary weak-field equations for spherical and cylindrical geometries and relate
the homogeneous solutions to the cosmological
formation history of galaxies through Brown--York quasilocal energy and finite-region matching. The detailed derivations are provided in the appendices, while the statistical comparison with SPARC observations is presented in Section~\ref{sec:SPARC_analysis}.

\subsection{Non-Dirichlet canonical geometry of a finite galactic region}
\label{sec:non_dirichlet_summary}

We consider a statistical family of finite timelike
hypersurfaces $\{\Sigma_\alpha\}$ embedded in the
galactic spacetime. Each hypersurface is generated
by the time evolution of a closed spatial
two-surface and is associated with a finite spacetime region $M_\alpha$. The Einstein--Hilbert variational principle can be formulated on any
such region, with the corresponding hypersurface canonical contribution retained under non-Dirichlet metric variations. We first examine the variation on a representative
region, denoted by $M$, with timelike hypersurface
$\Sigma$. The construction is subsequently extended
to the statistical family through covariant
coarse-graining of its canonical geometry.

The Einstein--Hilbert action, including minimally
coupled baryonic matter, is

\begin{equation}
 S[g,\psi]
 =\frac{1}{2\kappa}\int_M d^4x\sqrt{-g}\,R+S_m[g,\psi].
 \label{eq:EH_action_gal}
\end{equation}
Writing $e^\mu{}_a$ for the tangents to $\Sigma$ and $n^\mu$ for its
outward unit normal ($n^\mu n_\mu=1$), its intrinsic and extrinsic geometries
are
\begin{equation}
 h_{ab}=g_{\mu\nu}e^\mu{}_ae^\nu{}_b,\qquad
 K_{ab}=e^\mu{}_ae^\nu{}_b\nabla_\mu n_\nu,\qquad
 \Pi_{ab}=K_{ab}-Kh_{ab},\quad K=h^{ab}K_{ab}.
 \label{eq:gal_canonical_data}
\end{equation}
The complete metric variation separates into a spacetime term and the
hypersurface canonical variation \cite{BrownYork1993,Padmanabhan2014}:
\begin{align}
 \delta S
 &=\frac{1}{2\kappa}\int_M d^4x\sqrt{-g}\,
  (G_{\mu\nu}-\kappa T^{(m)}_{\mu\nu})\,\delta g^{\mu\nu}
  +\delta S_\Sigma,\label{eq:GRvar}\\
 \delta S_\Sigma
 &=-\frac{1}{\kappa}\int_\Sigma d^3y\,
   \delta\!\left(\sqrt{|h|}K\right)
   +\frac{1}{2\kappa}\int_\Sigma d^3y\sqrt{|h|}\,
   \Pi_{ab}\,\delta h^{ab}.
 \label{eq:EH_boundary_decomposition_inverse_metric}
\end{align}
We impose the non-Dirichlet condition
\eqref{eq:intro_non_dirichlet} on the selected family of finite timelike hypersurfaces. This eliminates the first term in
Eq.~\eqref{eq:EH_boundary_decomposition_inverse_metric}, while retaining the canonical contribution
$\Pi_{ab}\delta h^{ab}$ associated with variations of the induced geometry. In Gaussian normal coordinates, the non-Dirichlet
condition implies
$\partial_\lambda\delta\sqrt{|h|}=0$.
Thus, neighbouring timelike hypersurfaces share
the same induced volume-element variation along
their common normal direction, with fractional
variations scaling inversely with $\sqrt{|h|}$.
This geometrical correlation motivates the collective
treatment of their canonical contributions
(Appendix~\ref{app:boundary_to_bulk}). 
The canonical momentum of a finite timelike hypersurface also contains the extrinsic curvature associated with its embedding in flat spacetime. For example, a spherical surface has nonzero extrinsic curvature even in the absence of a gravitational field. To identify the gravitational contribution, we compare each hypersurface with an isometrically matched surface in Minkowski spacetime. The reference surface has the same induced metric and orientation of the normal, providing a common geometrical reference for the quasilocal energy and stress. Thus, for each timelike worldtube enclosing the galactic region, we
define the reference-subtracted canonical momentum
\begin{equation}
	P_{ab} \equiv \Pi_{ab}-\Pi^{\rm ref}_{ab},
	\qquad
	\tau^{\rm ren}_{ab}
	\equiv -\frac{1}{\kappa}P_{ab}.
	\label{eq:gal_residual_momentum}
\end{equation}

Here, $\Pi^{\rm ref}_{ab}$ is evaluated on an
isometrically matched hypersurface in flat spacetime,
with the same induced metric and orientation of the unit normal. A finite hypersurface has nonzero extrinsic curvature even in Minkowski spacetime, owing to its geometrical embedding. The reference
subtraction provides a natural normalization of the Brown--York quasilocal energy and stress by removing the flat-space embedding contribution. The residual canonical momentum $P_{ab}$ therefore characterizes the gravitational geometry of the finite region
relative to the Minkowski reference, including the contribution from baryonic matter. Its statistical coarse-graining provides the effective geometrical source entering the stationary radial field equations derived in Section~\ref{sec:weak_field_summary}.

A family of neighboring timelike worldtubes contributes to the macroscopic
metric through an area-to-volume map, denoted $\mathcal C_\ell$ (See \eqref{eq:gal_app_map}).  Its weights,
surface distribution and tensor transport are specified before taking the
stationary weak-field limit.  The effective geometrical tensor is
\begin{equation}
 T^{\rm cg}_{\mu\nu}(X)
 =-\frac{1}{\kappa}\mathcal C_\ell[P]_{\mu\nu}(X),
 \qquad
 T^{\rm cg}_{\mu\nu}\simeq
 -\frac{1}{\kappa\ell_{\rm cg}}
 \big\langle\widetilde P_{\mu\nu}\big\rangle
 \quad\text{(leading local limit)}.
 \label{eq:gal_statistical_source}
\end{equation}
Here $\widetilde P_{\mu\nu}$ is the canonical residual projected and
transported to a common tangent space, and $\ell_{\rm cg}$ is the effective
surface-to-volume conversion length.  The radial normalization is denoted
$r_{\rm cg}$ below; its precise convention is fixed by the weak-field source.
Combining the collective canonical variation with
the spacetime contribution in Eq.~\eqref{eq:GRvar},
we formulate the coarse-grained stationarity condition
\begin{equation}
 \mathcal W_{\rm eff}[\delta g]
 =\frac{1}{2\kappa}\int_M d^4x\sqrt{-g}\,
 \left[G_{\mu\nu}-\kappa\bigl(T^{(m)}_{\mu\nu}
 +T^{\rm cg}_{\mu\nu}\bigr)\right]\delta g^{\mu\nu}=0,
 \label{eq:totalEH}
\end{equation}
which yields Eq.~\eqref{eq:effective_einstein_comparison}
for independent macroscopic metric variations.
The variational consistency and conservation of the
stationary radial sector are established in
Appendix~\ref{app:boundary_to_bulk}.  We next evaluate the
energy and stress projections in the stationary radial geometry.

\subsection{Stationary geometry and galactic rotation curves}
\label{sec:weak_field_summary}

In this section, we discuss the computation of circular velocities of the galactic rotation curves with spherical and cylindrical geometry computed within the weak-field stationary approximation of the metric potentials.

\subsubsection{Spherical timelike hypersurfaces and the radial model}
We now establish the geometrical origin of the radial equations quoted in
Section~\ref{sec:gr_boundary_comparison}.  In the stationary spherical
reduction, the total weak-field metric is
\begin{equation}
 ds^2=-(1+2\Phi)dt^2+(1-2\Psi)(dr^2+r^2d\Omega^2),
 \qquad |\Phi|,|\Psi|\ll1,
 \label{eq:weak_metric_summary}
\end{equation}
Each worldtube $r=R$ has a
round spatial cut $S_R$, a unit timelike tangent $u^a$, and an angular
metric $q_{ab}$.  Using the reference-subtracted canonical momentum
of Eq.~\eqref{eq:gal_residual_momentum} (See Appendix.~\ref{app:weak_field_boundary}), its renormalized BY energy density
and tangential stress are
\begin{equation}
 \Sigma_{\rm BY}^{\rm ren}
 =\tau_{ab}^{\rm ren}u^au^b=\frac{2}{\kappa}\Psi',
 \qquad
 p_{\rm BY}^{\rm ren}
 =\frac12q^{ab}\tau_{ab}^{\rm ren}
 =\frac{1}{\kappa}(\Phi'-\Psi').
 \label{eq:BY_energy_pressure_summary}
\end{equation}
The first quantity is the
quasilocal Hamiltonian energy per unit area: integrating it over $S_R$
gives the Brown--York energy $E_{\rm BY}(R)=\int_{S_R}dA\,
\Sigma_{\rm BY}^{\rm ren}$.  The flat isometric reference removes the
extrinsic curvature of the corresponding sphere in Minkowski space.
The surviving energy measures the gravitational geometry of the finite
region \cite{BrownYork1993}.  
The two-dimensional tangential stress must be projected into the
three-dimensional spatial geometry before applying Einstein's
trace-free equation.  
We now determine the effective energy--momentum tensor
associated with the statistical coarse-graining of
the BY canonical geometry. For the stationary
hypersurface ensemble, the geometrical source in
Eq.~\eqref{eq:gal_statistical_source} can be decomposed as
\begin{equation}
 T^{\rm cg}_{\mu\nu}
 =\rho_{\rm cg}u_\mu u_\nu
 +p_{\rm cg}\gamma_{\mu\nu}
 +\pi^{\rm cg}_{\mu\nu},
 \qquad
 \gamma_{\mu\nu}=g_{\mu\nu}+u_\mu u_\nu,
 \label{eq:gal_cg_stress_decomp}
\end{equation}
where $\rho_{\rm cg}$, $p_{\rm cg}$ and
$\pi^{\rm cg}_{\mu\nu}$ are the effective energy
density, isotropic pressure and anisotropic stress,
respectively. These quantities arise from the
statistical averaging of the reference-subtracted
Brown--York energy and stress over the family of
timelike hypersurfaces.
For spherical cuts, the angular distribution of
the transported surface normals determines the
spatial stress. In the isotropically weighted
ensemble,
\begin{equation}
 \langle n_i n_j\rangle_\Omega
 =\frac13\gamma_{ij}.
 \label{eq:gal_normal_average}
\end{equation}
The angular average therefore produces an isotropic
spatial contribution. We consider the scalar sector
in which the tensor transport and coarse-graining
introduce no additional trace-free stress, so that
$\pi^{\rm cg}_{ij}=0$. The effective geometrical
source consequently takes the form
\begin{equation}
 T^{{\rm cg}\,\mu}{}_\nu
 =
 \operatorname{diag}
 (-\rho_{\rm cg},p_{\rm cg},p_{\rm cg},p_{\rm cg}).
 \label{eq:gal_cg_perfect_fluid}
\end{equation}

We can now examine the perturbed Einstein equations.
For the stationary weak-field metric
\eqref{eq:weak_metric_summary}, and neglecting the
spatial stresses of non-relativistic baryonic matter
at leading order, the $00$ equation, the trace-free
spatial equation and the spatial trace give
\begin{align}
 \nabla^2\Psi
 &=\frac{\kappa}{2}
   \left(\rho_{\rm bar}+\rho_{\rm cg}\right),
 \label{eq:gal_perturbed_00}\\
 \left(\partial_i\partial_j
 -\frac13\delta_{ij}\nabla^2\right)
 (\Psi-\Phi)
 &=\kappa\pi^{\rm cg}_{ij}=0,
 \label{eq:gal_perturbed_ij_TF}\\
 2\nabla^2(\Phi-\Psi)
 &=3\kappa p_{\rm cg}.
 \label{eq:gal_perturbed_ij_trace}
\end{align}
The trace-free equation determines the difference
between the gravitational potentials. For spherical
symmetry, Eq.~\eqref{eq:gal_perturbed_ij_TF} reduces to
\begin{equation}
 (\Psi-\Phi)''
 -\frac{1}{r}(\Psi-\Phi)'=0,
\end{equation}
with the general solution $\Psi-\Phi=A+Br^2$.
For the isolated galactic system, we match the
interior geometry at a finite radius $R_{\rm out}$
to a weak-field Schwarzschild exterior, as described in Appendix~\ref{app:finite_radius_matching}.
The exterior has $\Phi_{\rm out}=\Psi_{\rm out}$,
and smooth matching of the induced geometry and
extrinsic curvature requires continuity of the
gravitational slip and its radial derivative.
Consequently,
$(\Psi-\Phi)'|_{R_{\rm out}}=2BR_{\rm out}=0$,
which gives $B=0$. Continuity of the potentials
then fixes $A=0$. We therefore obtain
$\Phi=\Psi\equiv\Phi_{\rm tot}$.

\begin{equation}
\Phi=\Psi\equiv\Phi_{\rm tot}.
 \label{eq:gal_slip_zero}
\end{equation}
The spatial trace equation then gives
$p_{\rm cg}=0$. Consistently, the Brown--York
tangential stress in
Eq.~\eqref{eq:BY_energy_pressure_summary} vanishes,
whereas its quasilocal energy density remains
\begin{equation}
 \Sigma_{\rm BY}^{\rm ren}
 =\frac{2}{\kappa}\Phi_{\rm tot}'(r).
 \label{eq:gal_BY_energy_final}
\end{equation}

We next obtain the effective energy density from
the statistical averaging of this quasilocal
energy. For nested spherical cuts of area
$A(r)=4\pi r^2$, successive surfaces contribute
through the geometrical measure
$dA_{\rm nest}=8\pi s\,ds$. We define the cumulative
geometrical scalar $\mathcal E(r)$ by
\begin{equation}
 A(r)\mathcal E(r)-A(r_0)\mathcal E(r_0)
 =\frac12\int_{r_0}^{r}
 \kappa\Sigma_{\rm BY}^{\rm ren}(s)\,
 dA_{\rm nest}(s).
 \label{eq:gal_cumulative_energy}
\end{equation}
Here $\mathcal E$ has dimensions of inverse
length. The normalization factor $1/2$ follows
the convention adopted for the coarse-graining
length $r_{\rm cg}$. Substituting Eq.~\eqref{eq:gal_BY_energy_final}
and differentiating gives
Eq.~\eqref{eq:boundary_flow_comparison}.
Thus, in the stationary isotropic case, the
coarse-grained energy--momentum tensor becomes
\begin{equation}
 T^{{\rm cg}\,\mu}{}_\nu
 =\operatorname{diag}
 \left(
 -\frac{\mathcal E(r)}{\kappa r_{\rm cg}},
 0,0,0
 \right).
 \label{eq:gal_effective_EMT}
\end{equation}
Interestingly, the energy-momentum tensor \eqref{eq:gal_effective_EMT} is pressureless and acts as (geometric) cold dark matter. 
The collective geometry of the timelike
hypersurfaces therefore contributes an effective
pressureless gravitational source.

In Section~\ref{sec:matter_horizon_interpretation} we determine the formation-time data, selecting the homogeneous modes.  The finite-radius exterior matching and environmental tidal contribution are detailed in Appendices~\ref{app:weak_field_boundary} and \ref{app:finite_radius_matching}, respectively.

\subsubsection{Cylindrical timelike hypersurfaces and the radial model}
\label{sec:gal_cylindrical_geometry} 

We now derive the cylindrical radial equation introduced in
Eq.~\eqref{eq:cyl_model_main} and specify its implementation for SPARC
rotation curves.  Let $R$ denote the distance from the symmetry axis of a
galactic disc.  The relevant timelike hypersurfaces are the lateral
worldtubes $R=\mathrm{const.}$, parametrized by $(t,\varphi,z)$.  In the
stationary weak-field regime we use
\begin{equation}
 ds^2=-(1+2\Phi)dt^2+(1-2\Psi)
       (dR^2+R^2d\varphi^2+dz^2),\qquad |\Phi|,|\Psi|\ll1.
 \label{eq:gal_cyl_metric}
\end{equation}
We construct the one-dimensional model from the radial, axially uniform
sector $\Phi=\Phi(R)$, $\Psi=\Psi(R)$.  Its surface energy is evaluated
per unit length in the $z$ direction.  Thus no disc thickness or
cylinder height enters the fitted model.

\paragraph{Brown--York energy on a lateral surface.}
The outward unit normal is $n^\mu=(0,1+\Psi,0,0)$ and the static
observer has $u^\mu=(1-\Phi,0,0,0)$.  At first order in the potentials,
the mixed extrinsic curvatures of $R=\mathrm{const.}$ are
\begin{equation}
 K^t{}_t=\Phi',\qquad
 K^\varphi{}_{\varphi}=\frac{1+\Psi}{R}-\Psi',\qquad
 K^z{}_z=-\Psi',
 \label{eq:cyl_principal_curvatures}
\end{equation}
where a prime denotes $d/dR$.  For the isometrically matched flat
reference cylinder, the corresponding components are $0$,
$(1+\Psi)/R$, and $0$.  Consequently,
$\Delta K^a{}_b=\operatorname{diag}(\Phi',-\Psi',-\Psi')$ and
$\Delta K=\Phi'-2\Psi'$.  The reference-subtracted Brown--York tensor
of Eq.~\eqref{eq:gal_residual_momentum} then gives
\begin{equation}
 \Sigma_{\rm BY,cyl}^{\rm ren}
 =\tau_{ab}^{\rm ren}u^au^b=\frac{2}{\kappa}\Psi',
 \qquad
 p_\varphi^{\rm ren}=p_z^{\rm ren}
 =\frac{\Phi'-\Psi'}{\kappa}.
 \label{eq:cyl_BY_energy}
\end{equation}
The first projection is the quasilocal Hamiltonian energy density of
the lateral cut relative to the flat reference \cite{BrownYork1993}.
For the radial scalar sector we take the transported geometrical stress
to have vanishing three-dimensional trace-free part, giving
$\Phi=\Psi\equiv\Phi_{\rm tot}$.  Its tangential Brown--York pressures
then vanish while $\Sigma_{\rm BY,cyl}^{\rm ren}$ remains finite.
Azimuthal symmetry alone distinguishes the axial direction; the
stress condition specifies the scalar sector used below.

\paragraph{Statistical averaging per unit axial length.}
A cylindrical lateral cut has a circumference $a(R)=2\pi R$ per unit
axial length.  The increment associated with neighboring radii is
$da_{\rm nest}=2\pi\,dR$.  At linear order the areas use the
background geometry; their weak-field corrections would multiply the
already first-order surface energy.  We choose the following radial specialization
of the hypersurface averaging map in
Eq.~\eqref{eq:gal_statistical_source}:

\begin{equation}
a(R)\mathcal E_{\rm cyl}(R)
-a(R_0)\mathcal E_{\rm cyl}(R_0)
=\frac12\int_{R_0}^{R}
\kappa\Sigma_{\rm BY,cyl}^{\rm ren}(s)\,
da_{\rm nest}(s).
\label{eq:cyl_area_map}
\end{equation}

 The quantity
$\mathcal E_{\rm cyl}$ has dimensions of inverse length.  A useful
consequence of the definition is
\begin{equation}
 \frac{d}{dR}\bigl[R\mathcal E_{\rm cyl}(R)\bigr]
 =\Phi_{\rm tot}'(R).
 \label{eq:cyl_area_differential}
\end{equation}
The effective source in the reduced cylindrical sector is defined by
\begin{equation}
 \frac1R\frac{d}{dR}
   \left(R\Phi_{\rm cg}'\right)
 =\frac{\mathcal E_{\rm cyl}(R)}{L_{\rm ax}},
 \qquad L_{\rm ax}>0.
 \label{eq:cyl_axial_poisson}
\end{equation}
The cylindrical radial Laplacian supplies the operator on the left;
the nested-surface prescription supplies its geometrical source.
$L_{\rm ax}$ is the radial conversion length fitted in our analysis,
with the source normalization absorbed into its definition.  Define
\begin{equation}
 U_{\rm cyl}(R)\equiv R\Phi_{\rm cg}'(R),\qquad
 V_{\rm bar}^2(R)\equiv R\Phi_{\rm bar}'(R),\qquad
 \Phi_{\rm tot}=\Phi_{\rm bar}+\Phi_{\rm cg}.
 \label{eq:cyl_U_definition}
\end{equation}
Equation~\eqref{eq:cyl_axial_poisson} implies
$U_{\rm cyl}'=R\mathcal E_{\rm cyl}/L_{\rm ax}$.
Differentiating and using Eq.~\eqref{eq:cyl_area_differential},
\begin{equation}
 U_{\rm cyl}''(R)=\frac{\Phi_{\rm tot}'(R)}{L_{\rm ax}}
 =\frac{V_{\rm bar}^2(R)+U_{\rm cyl}(R)}{L_{\rm ax}R},
 \label{eq:cyl_first_integral}
\end{equation}
This reproduces the cylindrical radial equation
\eqref{eq:cyl_model_main}. Its homogeneous
Bessel modes and baryon-sourced particular
solution are given in
Eqs.~\eqref{eq:cyl_model_solution}--%
\eqref{eq:cyl_green_particular}.
For the SPARC analysis, we interpolate the
baryonic squared velocity linearly between
observed radii and evaluate the Green-function
integrals analytically over each radial interval.

\subsection{Formation geometry and Brown--York quasilocal energy}
\label{sec:matter_horizon_interpretation}

The stationary solution in Eq.~\eqref{eq:Y_solution_comparison} contains
homogeneous geometrical modes whose amplitudes are fixed by data associated
with the finite region from which a galaxy formed.  An initially expanding
overdensity develops an inward peculiar flow, reaches its maximum areal
radius, and subsequently collapses and virializes
\cite{GunnGott1972,BryanNorman1998,Umeh2026BuildingBlock,Umeh2026ZoomIn}.
The turnaround condition is given in Eq.~\eqref{eq:turnaround_comparison};
we denote the corresponding outer two-surface by $S_{\rm ta}$ and its
areal radius by $R_\Sigma$.  Its time history is the associated timelike
worldtube.  The matter-horizon description identifies this finite
formation region geometrically
\cite{EllisStoeger2009,Umeh2026ZoomIn,Umeh2026Edge}.

\paragraph{Quasilocal Hamiltonian energy:}
The Brown--York energy assigns gravitational Hamiltonian energy to a
closed spatial cut $S_R$ of a timelike worldtube, for a specified spatial
foliation and reference geometry \cite{BrownYork1993,Brown:1992br,Cote:2019tlj}:
\begin{equation}
 E_{\rm BY}(R)=\frac{1}{8\pi G}\int_{S_R}d^2y\,\sqrt{\sigma}\,(k_0-k).
 \label{eq:BY_energy_normal_derivative}
\end{equation}
Here $\sigma_{AB}$ is the cut's intrinsic two-metric, $k$ is its
mean curvature within the spatial slice, and $k_0$ is the curvature of
an isometrically embedded sphere in flat space.  This integral measures
the gravitational geometry of an entire finite region.  It is the
Hamiltonian counterpart of the canonical surface energy density
calculated in Section~\ref{sec:weak_field_summary}.

For a spherical untrapped region, with an areal-radius-adapted
foliation, the Misner--Sharp mass $M_{\rm MS}$ provides an invariant
measure of compactness, $\mathcal C=2GM_{\rm MS}/R$.  Equation
\eqref{eq:BY_energy_normal_derivative} then becomes
\begin{equation}
 E_{\rm BY}(R)=\frac{R}{G}\bigl(1-\sqrt{1-\mathcal C}\bigr)
 =M_{\rm MS}+\frac{GM_{\rm MS}^2}{2R}
 +O\!\left(\frac{G^2M_{\rm MS}^3}{R^2}\right).
 \label{eq:BY_energy_compactness}
\end{equation}
The leading mass contribution is assigned to the baryonic particular
solution $Y_p$; the quadratic contribution $E_{\rm BY}^{(2)}=GM_{\rm MS}^2/(2R)$
supplies the nonlinear formation datum for the homogeneous modes.
The curvature calculation and choice of foliation are given in
Appendix~\ref{app:finite_radius_matching}.

For the overdense region and the background evaluated at the same
turnaround time and areal radius, $E_{\rm BY}^{(2)}\propto M_{\rm MS}^2$.
Their ratio is the fraction $\mathcal F_{\rm ta}=\Delta_{\rm ta}^{-2}$
in Eq.~\eqref{eq:turnaround_memory_comparison}.  The spherical dust
collapse value of $\Delta_{\rm ta}$ and the formation-time conversion
of this fraction into $r_{\rm cg}$ are already summarized in
Eqs.~\eqref{eq:turnaround_memory_comparison} and
\eqref{eq:rstar_q_comparison}.  Physically, $R_\Sigma$ specifies the
formation surface; $r_{\rm cg}$ sets the scale of the stationary radial
modes.  The area-to-volume prescription behind this relation is
derived in Appendix~\ref{app:finite_radius_matching}.

\paragraph{Selection of the stationary modes:}
In areal-radius coordinates, the exterior FLRW lapse at fixed
formation time contains $-H_{\rm ta}^2R^2$.  Its radial profile gives
$Y_{\rm form}=R^2\Phi'_{\rm form}\propto R^3$.  We transfer this
logarithmic slope to the late-time homogeneous solution through the
formation matching condition
\begin{equation}
 \left.\frac{R Y_h'(R)}{Y_h(R)}\right|_{R_\Sigma}=3.
 \label{eq:turnaround_slope_3}
\end{equation}
The matching is specified along neighbouring formation surfaces with
a common time normalization.  Applied to the two Bessel modes of
Eq.~\eqref{eq:bessel_modes_comparison}, it gives the small-$R_\Sigma/r_{\rm cg}$
branch ratio $q$ quoted in Eq.~\eqref{eq:rstar_q_comparison}.
Appendix~\ref{app:finite_radius_matching} gives the exact finite-radius
relation and its leading-order approximation.

\paragraph{Normalization of the homogeneous contribution:}
The amplitude $C_{\rm sph}$ follows from the magnitude of the nonlinear
quasilocal energy carried by the proto-galactic region.  For a uniform
formation sphere of baryonic mass $M_{b,L}$, the same nested-surface
average used in Section~\ref{sec:weak_field_summary} defines a fiducial
normalization.  Its derivation in Appendix~\ref{subsec:Cgal-turnaround}
gives
\begin{equation}
 C_{\rm sph}=\xi C_{\rm sph}^{\rm BY},\qquad
 C_{\rm sph}^{\rm BY}=
 \frac{G^2M_{b,L}^2}
 {10\,r_{\rm cg}R_\Sigma\,h_q'(R_\Sigma)},
 \qquad h_q(r)=g_1(r)+qg_2(r),
 \label{eq:Cgal_BY_transfer}
\end{equation}
where $c=1$ and $\xi$ parametrizes the evolution of this amplitude
through collapse and virialization.  The observed baryonic distribution
fixes $Y_p$, whereas the formation geometry specifies the homogeneous
contribution of Eq.~\eqref{eq:Y_solution_comparison}.  Their sum enters
the measured rotation curve through Eq.~\eqref{eq:gr_rotation_curve_comparison}.
Tidal and finite-radius exterior corrections are treated in
Appendices~\ref{app:weak_field_boundary} and
\ref{app:finite_radius_matching}, respectively.

\section{Testing non-Dirichlet GR effects with SPARC Galaxies Data}

\label{sec:SPARC_analysis}

\subsection{SPARC rotation curve data as a probe for gravity}

We now apply the solutions derived above to galaxy rotation curves from the Spitzer Photometry and Accurate Rotation Curves (SPARC) database \cite{Lelli2016}. SPARC contains 175 galaxies with \(3.6\,\mu{\rm m}\) Spitzer surface photometry and extended rotation curves compiled from HI and, in some cases, H\(\alpha\) observations. 165 galaxies of this sample are publicly available on \texttt{Zenodo}, excluding 10 galaxies that have fewer than 6 data points.\footnote{\href{https://zenodo.org/records/16284118}{https://zenodo.org/records/16284118} } The sample spans a broad range in morphology, luminosity, surface brightness, size, gas content and rotation velocity. For each galaxy, the database provides the observed rotation velocity \(V_{\rm obs}\) and its uncertainty \(\sigma_{V_{\rm obs}}\) at radii \(R\), together with the individual squared velocity contributions from gas \(V_{\rm gas}^2\), disc \(V_{\rm disc}^2\), and bulge \(V_{\rm bulge}^2\) when present.

We treat the disc and bulge mass-to-light ratios, \(\Upsilon_{\rm d}\) and \(\Upsilon_{\rm b}\), as nuisance parameters and infer the posterior distributions of the parameters of the GR, MOND and Dark matter models considered here. The inferred mass-to-light ratios need not coincide among the three models, since their underlying physical assumptions differ significantly.

\subsection{Bayesian inference and model comparison}
We evaluate six different models, $\mathcal{M}\in$ \{ \Mond, \NFWfree, \NFWSHMR, \GRsph, \GRtidal, \GRcyl\} for each galaxy. We assume a Gaussian likelihood,
\begin{equation}
\ln \mathcal{L}(V_{\rm obs}|\theta_{\mathcal{M}},\mathcal{M})
=
-\frac{1}{2}
\sum_R
\frac{
\left[
V_{\rm obs}(R)
-
V_{\mathcal{M}}(R,\theta_{\mathcal{M}})
\right]^2
}{
\sigma^2_{V_{\rm obs}}(R)
}
+\mathrm{const.},
\end{equation}
where $\theta_{\mathcal{M}}$ denotes the set of free parameters associated with model $\mathcal{M}$. The priors adopted for the different models are summarized in Tables ~\ref{tab:Priors_GR} and  ~\ref{tab:Priors_NFW_MOND}.

\begin{table}[!htbp]
\centering
\footnotesize
\setlength{\tabcolsep}{4pt}
\renewcommand{\arraystretch}{1.07}
\setlength{\extrarowheight}{1pt}

\begin{tabular}{
 >{\raggedright\arraybackslash\bfseries}
 p{\dimexpr0.25\linewidth-2\tabcolsep\relax}
 >{\raggedright\arraybackslash}
 p{\dimexpr0.31\linewidth-2\tabcolsep\relax}
 >{\centering\arraybackslash}
 p{\dimexpr0.14\linewidth-2\tabcolsep\relax}
 >{\centering\arraybackslash}
 p{\dimexpr0.17\linewidth-2\tabcolsep\relax}
 >{\centering\arraybackslash}
 p{\dimexpr0.13\linewidth-2\tabcolsep\relax}}

\toprule
\rowcolor[gray]{0.88}
Parameter
& \textbf{Physical meaning}
& \textbf{\GRsph}
& \textbf{\GRtidal}
& \textbf{\GRcyl} \\
\midrule

\multicolumn{5}{l}{\normalfont\itshape
Baryonic parameters} \\

\rowcolor[gray]{0.95}
$\Upsilon_{\rm bulge}$
& Stellar mass-to-light ratio of the bulge
& \multicolumn{3}{c}{$\mathcal{U}(0,10)$} \\

$\Upsilon_{\rm disc}$
& Stellar mass-to-light ratio of the disc
& \multicolumn{3}{c}{$\mathcal{U}(0,10)$} \\

\midrule
\multicolumn{5}{l}{\normalfont\itshape
Spherical geometrical parameters} \\

\rowcolor[gray]{0.95}
$\log_{10}(r_{\rm cg}/R_{\rm max})$
& Relative coarse-graining length of spherical
  timelike hypersurfaces, governing the
  surface-to-volume conversion
& \multicolumn{2}{c}{$\mathcal{U}(-1,1)$}
& -- \\

$\log_{10} C_{\rm sph}$
& Amplitude of the spherical homogeneous
  geometrical modes, associated with the
  quasilocal energy at galaxy formation
& \multicolumn{2}{c}{
  Appendix~\ref{subsec:Cgal-turnaround}}
& -- \\

\rowcolor[gray]{0.95}
$\alpha_{\rm tidal}
 \dfrac{R_{\rm max}}{V_{\rm obs}(R_{\rm max})}$
& Normalized strength of the environmental
  tidal contribution
& --
& $\mathcal{U}(-1,1)$
& -- \\

\midrule
\multicolumn{5}{l}{\normalfont\itshape
Cylindrical geometrical parameters} \\

\rowcolor[gray]{0.95}
$\log_{10} L_{\rm rel}$
& Relative coarse-graining length,
  $L_{\rm rel}=L_{\rm ax}/R_{\rm max}$
& --
& --
& $\mathcal{U}(0,1)$ \\

$\log_{10} C_{\rm rel}$
& Relative amplitude of the cylindrical
  homogeneous geometrical modes,
  $C_{\rm rel}=C_{\rm cyl}/V_{\rm obs}^2(R_{\rm max})$
& --
& --
& $\mathcal{U}(-3,3)$ \\

\rowcolor[gray]{0.95}
$q_{\rm cyl}$
& Relative amplitude of the two independent
  cylindrical Bessel modes, encoding
  geometrical formation data
& --
& --
& $\mathcal{U}(-1,0)$ \\

\bottomrule
\end{tabular}

\caption{
Physical interpretation and prior distributions
of the parameters of the three ND-GR models considered
in this work. Here $\mathcal{U}(a,b)$ denotes a uniform
distribution over the interval $[a,b]$, and $R_{\rm max}$
is the last observed rotation-curve radius.
For the spherical models, the relative amplitude of the
homogeneous modes is fixed to $q\simeq-0.03245$,
motivated by spherical turnaround
(Section~\ref{sec:matter_horizon_interpretation}).
The cylindrical parameters are defined in
Section~\ref{sec:gr_boundary_comparison}.
}
\label{tab:Priors_GR}
\end{table}

\begin{table}[!htbp]
\centering
\footnotesize
\setlength{\tabcolsep}{4pt}
\renewcommand{\arraystretch}{1.07}
\setlength{\extrarowheight}{1pt}

\begin{tabular}{
 >{\raggedright\arraybackslash\bfseries}
 p{\dimexpr0.25\linewidth-2\tabcolsep\relax}
 >{\raggedright\arraybackslash}
 p{\dimexpr0.30\linewidth-2\tabcolsep\relax}
 >{\centering\arraybackslash}
 p{\dimexpr0.15\linewidth-2\tabcolsep\relax}
 >{\centering\arraybackslash}
 p{\dimexpr0.20\linewidth-2\tabcolsep\relax}
 >{\centering\arraybackslash}
 p{\dimexpr0.10\linewidth-2\tabcolsep\relax}}

\toprule
\rowcolor[gray]{0.88}
Parameter
& \textbf{Physical meaning}
& \textbf{\NFWSHMR}
& \textbf{\NFWfree}
& \textbf{MOND} \\
\midrule

\multicolumn{5}{l}{\normalfont\itshape
Baryonic parameters} \\

\rowcolor[gray]{0.95}
$\Upsilon_{\rm bulge}$
& Stellar mass-to-light ratio of the bulge
& \multicolumn{3}{c}{$\mathcal{U}(0,10)$} \\

$\Upsilon_{\rm disc}$
& Stellar mass-to-light ratio of the disc
& \multicolumn{3}{c}{$\mathcal{U}(0,10)$} \\

\midrule
\multicolumn{5}{l}{\normalfont\itshape
Cosmologically constrained NFW halo parameters} \\

\rowcolor[gray]{0.95}
$\log_{10}\left(\frac{M_{200}}{M_\odot}\right)$
& Halo mass enclosed within the radius
  $r_{200}$, where the mean density is
  $200\rho_{\rm crit}$
& $\mathcal{U}(9,15)$
& --
& -- \\

$\log_{10}\left(\frac{M_\star}{M_\odot}\right)$
& Total stellar mass, related to the halo
  mass through the stellar-to-halo mass relation
& Sec.~\ref{sec:dm_halo_models}
& --
& -- \\

\rowcolor[gray]{0.95}
$\log_{10}c_{200}$
& Halo concentration,
  $c_{200}=r_{200}/r_s$, constrained by
  the cosmological mass--concentration relation
& Sec.~\ref{sec:dm_halo_models}
& --
& -- \\

\midrule
\multicolumn{5}{l}{\normalfont\itshape
Unconstrained NFW halo parameters} \\

\rowcolor[gray]{0.95}
$\log_{10}\left(\rho_s
 \frac{\rm kpc^3}{M_\odot}\right)$
& Characteristic density of the NFW
  dark matter halo
& --
& $\mathcal{U}(-3,8)$
& -- \\

$r_s$
& Characteristic NFW scale radius at which
  the logarithmic density slope equals $-2$
& --
& $\mathcal{U}\left(
  \frac{R_{\rm min}}{30},30R_{\rm max}\right)$
& -- \\

\bottomrule
\end{tabular}

\caption{
Physical interpretation and prior distributions
of the parameters of the NFW and MOND models considered
in this work. The cosmologically constrained NFW model
incorporates the stellar-to-halo mass and
mass--concentration relations, whereas the free NFW model
treats the characteristic halo density and scale radius
as independent parameters
(Section~\ref{sec:dm_halo_models}).
For MOND, the characteristic acceleration scale $a_0$
is fixed (Section~\ref{sec:mond_model}).
Here $\mathcal{U}(a,b)$ denotes a uniform distribution
over the interval $[a,b]$.
}
\label{tab:Priors_NFW_MOND}
\end{table}

All models are implemented in \texttt{JAX} \cite[][]{jax2018github}. We sample the posterior probability distributions and estimate Bayesian Evidences using the nested sampling  of \texttt{JAXNS} \citep[][]{2020arXiv201215286A} implemented to be compatible with \texttt{NumPyro}  models \cite{phan2019composable,2021MNRAS.508.3589K}. For each galaxy and model, we use 1000 live points and generate 2000 posterior samples for 4 runs in total. The number of live points controls the
resolution of the nested-sampling exploration. Larger values
generally provide a more thorough exploration of the
parameter space and improve the precision of the results,
at the expense of increased computational cost.

We identify convergence of the posterior samples by considering the reduced $\hat R$ statistics, which measures the consistency between
independent Markov Chain Monte Carlo (MCMC) chains.
Values close to unity (ideally $\hat{R} < 1.01$) indicate
good agreement between chains, whereas larger values
may indicate convergence issues.
We require values smaller than 1.04 as expected for converged posteriors. We rerun those that did not converge again for double the samples and live points. For 22 galaxies, at least one model posterior fails to meet the $\hat{R}$ convergence criterion. They are not included in our analysis (but reported on in the Appendix \ref{app:overview_models}). 
In the following, we therefore consider only 143 SPARC galaxies.

We consider two summary statistics, the normalized $\chi^2$, which provides the goodness of fit, and the Bayesian evidence $Z$, which allows for model comparison when considering their ratios. While the goodness of fit quantifies how closely a model reproduces the observations relative to their uncertainties, model preference assesses the relative support for competing models given the data.

\paragraph{Normalized $\chi^2$:} For each posterior sample, we compute the normalized $\chi^2$,
\begin{equation}
\chi^2_{\rm avg}
=
\frac{1}{N_R}
\sum_R
\frac{
\left[
V_{\rm obs}(R)
-
V_{\mathcal{M}}(R,\theta_{\mathcal{M}})
\right]^2
}{
\sigma^2_{V_{\rm obs}}(R)
},
\end{equation}
where $N_R$ is the number of observed radial points. We then report its mean over the posterior samples $\langle\chi^2\rangle_{\rm post}$. 
The posterior mean of this statistic is defined as
\begin{equation}
\begin{aligned}
\left\langle \chi^2_{\rm avg} \right\rangle_{\rm post}
&=
\int d\theta_{\mathcal M}\,
\chi^2_{\rm avg}(\theta_{\mathcal M})\,
\mathcal P(\theta_{\mathcal M}\mid V_{\rm obs},\mathcal M)
\\
&\simeq
\frac{1}{N_{\rm post}}
\sum_{j=1}^{N_{\rm post}}
\chi^2_{\rm avg}(\theta_{\mathcal M}^{(j)}),
\end{aligned}
\label{eq:chi2_posterior_mean}
\end{equation}
where $\mathcal P(\theta_{\mathcal M}\mid V_{\rm obs},\mathcal M)$
is the normalized posterior probability distribution,
$\theta_{\mathcal M}^{(j)}$ denotes the $j$-th posterior
sample, and $N_{\rm post}$ is the total number of
posterior samples. The latter posterior averaging is important since nested sampling does not provide us with just one set of parameters, but many samples thereof.
This statistic provides a simple measure of how closely a model reproduces the observed rotation curve relative to the observational uncertainties. Assuming unbiased observational errors with correctly estimated variances, values of $\langle\chi^2_{\rm avg}\rangle_{\rm post}$ near unity provide a natural reference for a good fit, whereas values much larger than unity indicate substantial discrepancies between the model and the observations. Values substantially below unity may indicate that the observational uncertainties are too conservative or that the model is sufficiently flexible to overfit the data. 
In order to avoid outlier galaxies to dominate our conclusions, we will consider the median of the overall distribution as the main population summary statistic.

\paragraph{Bayesian Evidence $Z$:} Nested sampling also provides the Bayesian evidence for each galaxy and model,
\begin{equation}
Z(d|\mathcal{M})
=
\int
d\theta_{\mathcal{M}}\,
\mathcal{L}(V_{\rm obs}|\theta_{\mathcal{M}},\mathcal{M})
\mathcal{P}(\theta_{\mathcal{M}}|\mathcal{M}),
\end{equation}
where $\mathcal{P}(\theta_{\mathcal{M}}|\mathcal{M})$ is the prior probability distribution of the model parameters. Unlike a goodness-of-fit statistic evaluated at a particular region of parameter space, the Bayesian evidence averages the likelihood over the full prior volume and therefore naturally accounts for both goodness of fit and model complexity, i.e., it takes into account Occam's razor. The ratio of  Bayesian evidences for two model ${Z_{\mathcal{M}_1}}/ Z_{\mathcal{M}_2}$ gives the Bayes factor, which directly quantifies their relative support from the data. Equivalently, differences in log-evidence, $\Delta \log Z$, can be used to rank the models, with larger values corresponding to greater support. In the following sections, we present and discuss the results of these comparisons. In principle, the sum of the log evidences over all SPARC galaxies provides a measure of the combined evidence for each model across the sample. However, as with the goodness-of-fit statistic, we wish to avoid conclusions being dominated by a small number of galaxies. We therefore adopt the median of the per-galaxy log evidences as our principal population-level summary statistic.

\subsection{Representative galaxy fits in the GR model}
\label{sec:representative_galaxies}

We now illustrate the predictions of the non-Dirichlet
GR framework using representative rotation curves from
the SPARC database. We begin with two historically
important galaxies whose observed kinematics have
provided stringent tests of dark matter halo models
and alternative gravitational descriptions. We then
extend the comparison to galaxies spanning a broad
range of morphologies, masses, and radial structures.
The figures compare spherical GR, spherical GR with
tidal effects, and cylindrical GR with NFW+SHMR and
MOND, highlighting the additional gravitational
contribution arising from the statistical geometry
of finite timelike hypersurfaces. A systematic
assessment of goodness of fit and Bayesian evidence
for 143 SPARC galaxies follows in
Section~\ref{sec:SPARC_analysis}.

\subsubsection{Two benchmark galaxies: NGC 3109 and D631-7}
\label{sec:benchmark_galaxies}

We first consider two galaxies, NGC 3109 and D631-7,
whose rotation curves provide particularly interesting
tests of galactic gravitational dynamics.

NGC 3109 is a nearby Magellanic-type galaxy whose mass
distribution has been investigated since the early
studies of galactic dark matter
\cite{Carignan1985NGC3109}. Its slowly rising rotation
curve has remained challenging for cuspy NFW haloes,
with subsequent high-resolution HI observations
favouring cored density profiles. Difficulties in
reproducing its kinematics within MOND have also
been reported \cite{Carignan2013NGC3109,Randriamampandry2014}.
Remarkably, our \GRtidal~ and \GRcyl~ solutions reproduce
its rotation curve with
$\langle\chi^2_{\rm avg}\rangle_{\rm post}\simeq1.05$
and $1.29$, respectively, compared with $13.12$
for \NFWSHMR, $8.18$ for \NFWfree~ and $5.36$ for MOND.
The Bayesian evidence strongly favours ND-GR over
all three alternative models.

The irregular galaxy D631-7 provides a complementary
example in which the cylindrical geometry is particularly
successful. The \GRcyl~ solution reproduces its rotation
curve with
$\langle\chi^2_{\rm avg}\rangle_{\rm post}\simeq0.78$,
compared with $8.65$, $3.72$ and $13.74$ for
\NFWSHMR, \NFWfree~ and MOND, respectively.
The corresponding logarithmic Bayes factors favoring
\GRcyl~ are approximately $66.6$, $22.7$, and $97.0$.

\begin{figure}[!htbp]
    \centering
    \includegraphics[width=0.49\linewidth]{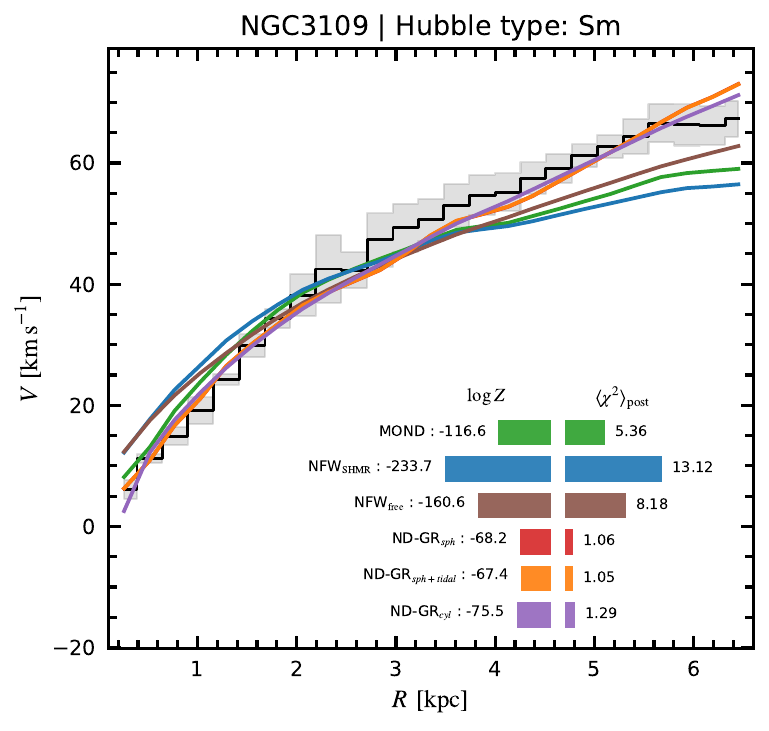}
    \hfill
    \includegraphics[width=0.49\linewidth]{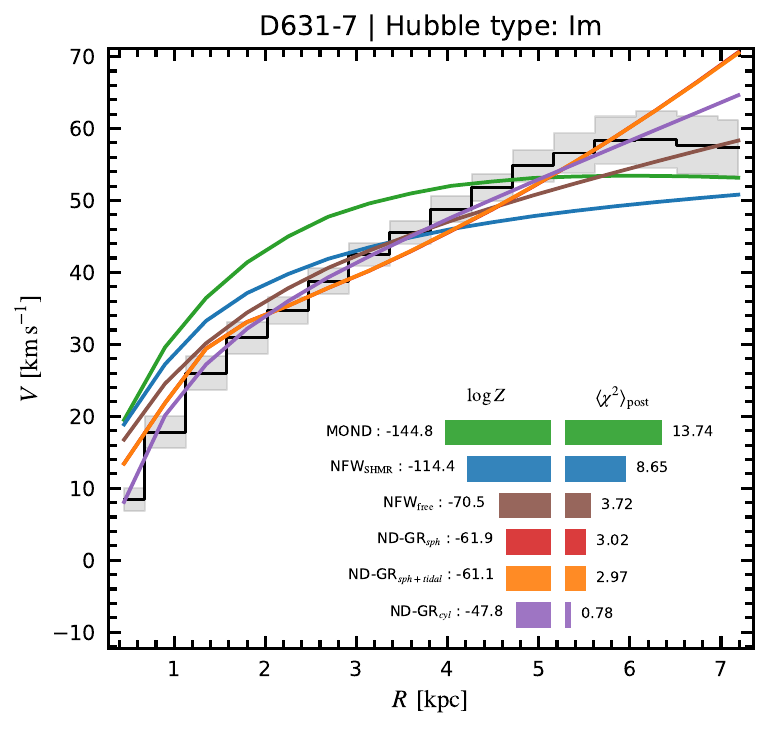}

    \caption{
   Rotation curves of the benchmark galaxies NGC3109
(Sm; 25 data points) and D631-7 (Im; 16 data points).
The observed rotation curves (black stepped lines,
with shaded $1\sigma$ uncertainties) are compared
with the median posterior predictions from
\Mond~(green), \NFWSHMR~(blue),
\NFWfree~(brown), \GRsph~(red),
\GRtidal~(orange), and \GRcyl~(purple).
The inset bar charts show the logarithmic Bayesian
evidence $\ln Z$ (left) and the posterior-averaged
normalized chi-squared statistic
$\overline{\chi^2}\equiv
\langle\chi^2_{\rm avg}\rangle_{\rm post}$ (right).
    }
    \label{fig:rotation_benchmarks}
\end{figure}

The examples in Fig.~\ref{fig:rotation_benchmarks}
illustrate the ability of the spherical and cylindrical
ND-GR solutions to reproduce the rotation curves of
low-mass galaxies, including systems that are
particularly challenging for the NFW and MOND
descriptions considered here.

\subsubsection{SPARC morphologies and non-Dirichlet GR}

We now examine how the ND-GR solutions describe
galaxy rotation curves across different morphological
classes. Figure~\ref{fig:rotation_morphology} presents
12 representative SPARC galaxies, covering the
morphological sequence from lenticular and early-type
spirals to late-type and irregular galaxies.
These are NGC4138 (\textbf{S0}), UGC06614 (\textbf{Sa}),
UGC11914 (\textbf{Sab}), NGC4157 (\textbf{Sb}),
NGC3521 (\textbf{Sbc}), NGC3726 (\textbf{Sc}),
NGC4183 (\textbf{Scd}), F568-3 (\textbf{Sd}),
UGC05750 (\textbf{Sdm}), F583-1 (\textbf{Sm}),
CamB (\textbf{Im}), and UGCA281 (\textbf{BCD}).
The S0 class represents lenticular galaxies with
well-developed stellar discs but little prominent
spiral structure, while Sa and Sab galaxies are
early-type spirals with relatively prominent bulges.
From Sb through Sd, the spiral structure becomes
progressively more open and the bulge generally
less prominent. The Sdm and Sm classes exhibit
weaker and more irregular spiral structures,
while Im galaxies have irregular stellar
distributions. The blue compact dwarf (BCD)
class represents compact, low-mass systems
with active star formation.

The selected galaxies also exhibit different
radial behaviours. NGC4138 (S0) has a declining
rotation curve over the observed radial range,
whereas UGC06614 (Sa) exhibits an extended rotation
curve with an inner decline followed by a gradual
rise and flattening.
UGC11914 (Sab) and NGC4157 (Sb) have relatively
high rotation velocities, with approximately
flat outer profiles. NGC3521 (Sbc) and NGC3726 (Sc)
show more pronounced radial variations, while
the late-type galaxies generally have more
gradually rising rotation curves.
These differences provide useful tests of
the spherical and cylindrical ND-GR solutions.

The comparison demonstrates that cylindrical ND-GR
can reproduce a broad range of rotation-curve
shapes. For UGC11914 (Sab), it achieves
$\langle\chi^2_{\rm avg}\rangle_{\rm post}\simeq0.31$,
compared with $0.84$, $0.86$ and $3.03$ for
\NFWSHMR, \NFWfree~ and MOND, respectively.
Similarly, NGC3726 (Sc) is described by cylindrical
ND-GR with
$\langle\chi^2_{\rm avg}\rangle_{\rm post}\simeq1.15$,
compared with $2.17$, $1.83$ and $3.05$ for
\NFWSHMR, \NFWfree~ and MOND, respectively.
For the late-type galaxy F568-3 (Sd), cylindrical
ND-GR gives
$\langle\chi^2_{\rm avg}\rangle_{\rm post}\simeq0.71$,
while the corresponding values for \NFWSHMR,
\NFWfree~ and MOND are $3.66$, $3.01$ and $2.60$.
These results are particularly interesting
because conventional cuspy halo profiles
can encounter difficulties in describing
the rotation curves of dwarf and late-type
galaxies \cite{Li:2020iib,Naik2019SPARC}.
More general halo descriptions, including
DARKexp, have also been investigated to
account for the diversity of observed
rotation-curve shapes \cite{Williams:2025bjv}.

The results also show differences between
the geometrical configurations. For NGC3521
(Sbc), all the models reproduce the
observations with relatively small residuals,
while spherical and cylindrical GR give
$\langle\chi^2_{\rm avg}\rangle_{\rm post}$
values close to $0.3$. For NGC4183 (Scd),
spherical and cylindrical GR achieve
similar values of approximately $0.33$,
comparable to those of both NFW models.
For UGC05750 (Sdm) and F583-1 (Sm),
cylindrical GR achieves values of $0.45$
and $0.57$, respectively, with higher
Bayesian evidence than both NFW models and MOND.
Interestingly, for the irregular galaxy CamB (Im),
the spherical GR configurations achieve
$\langle\chi^2_{\rm avg}\rangle_{\rm post}\simeq0.26$,
compared with $3.93$, $3.41$ and $36.12$ for
\NFWSHMR, \NFWfree~ and MOND, respectively.
For UGCA281 (BCD), all three ND-GR configurations
achieve values close to $0.55$, while MOND
provides the best fit with a value of $0.32$.

The early-type galaxies illustrate that
the quality of the fit also varies between
systems. For NGC4138 (S0), all models
provide reasonable descriptions, with
$\langle\chi^2_{\rm avg}\rangle_{\rm post}$
ranging approximately from $1$ to $1.6$.
For UGC06614 (Sa), the three ND-GR
configurations achieve values between
$0.92$ and $1.16$, compared with $0.48$,
$0.42$ and $0.76$ for \NFWSHMR,
\NFWfree~ and MOND, respectively.
Thus, the ND-GR solutions provide reasonable
descriptions of both early-type galaxies,
although the comparison models achieve
smaller residuals.

Interestingly, ND-GR achieves the highest
Bayesian evidence among the six models
considered for eight of the twelve galaxies
illustrated in Figure~\ref{fig:rotation_morphology},
with the cylindrical configuration preferred
in five galaxies and the spherical-plus-tidal
configuration in three. Furthermore, at least
one ND-GR configuration achieves
$\langle\chi^2_{\rm avg}\rangle_{\rm post}<1.4$
for each of the twelve morphological examples.
The two statistics provide complementary
information about the models under the
adopted likelihoods and priors.
The figure compares the median posterior
rotation curves with the measured velocities
and their uncertainties, while the inset
bar charts report the logarithmic Bayesian
evidences and posterior-averaged $\chi^2$
values. The examples demonstrate that
the statistical geometry of timelike
hypersurfaces can account for diverse
galactic rotation curves across all twelve
morphological classes, highlighting the
complementary role of spherical and
cylindrical geometries.
The complete set of fitted SPARC rotation
curves is presented in
Fig.~\ref{fig:all_models_overview}
and its continuation in the appendix.

\begin{figure}[!htbp]
 \centering
 
   \includegraphics[width=0.49\linewidth]{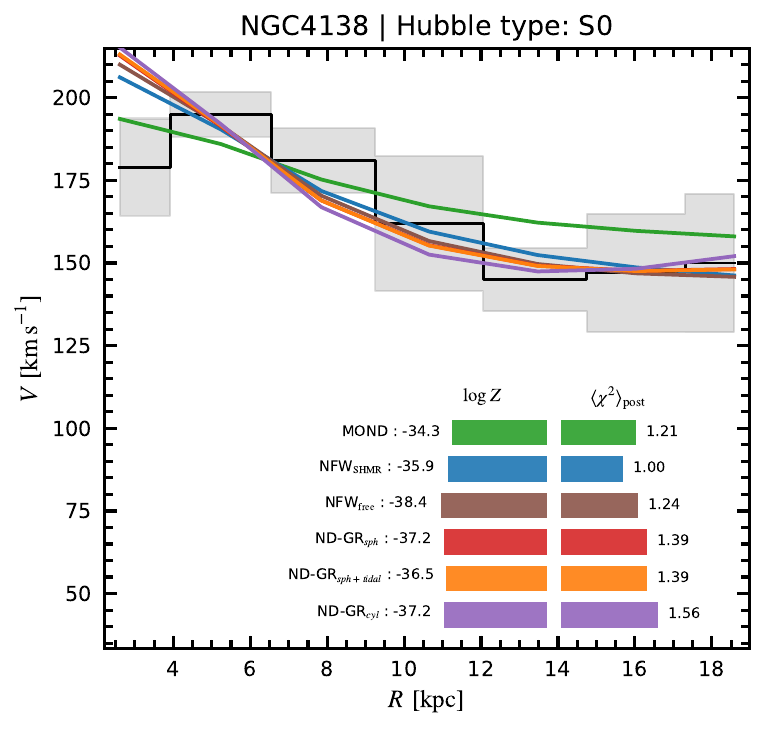}%
    \hfill
    \includegraphics[width=0.49\linewidth]{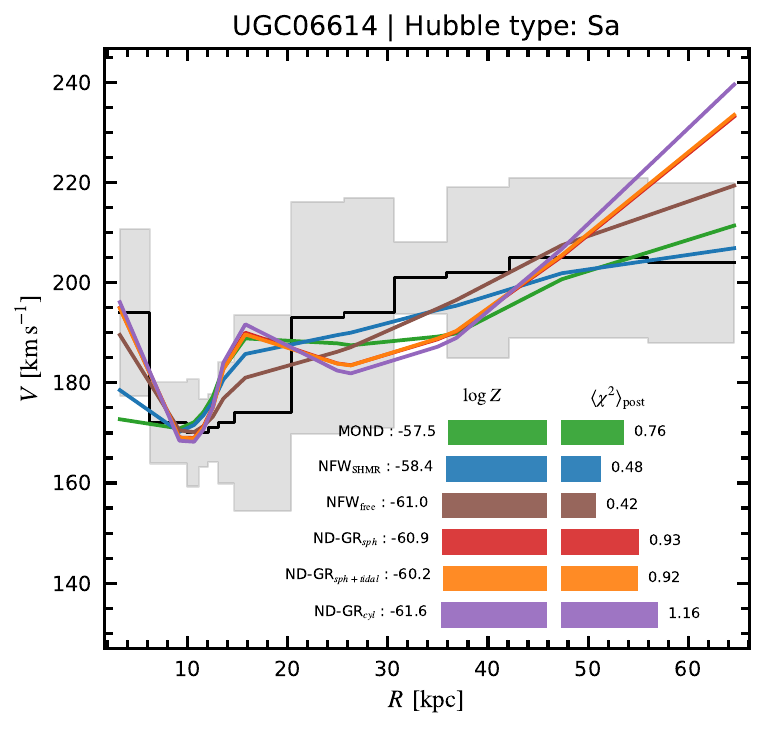} 
    \\

     \includegraphics[width=0.49\linewidth]{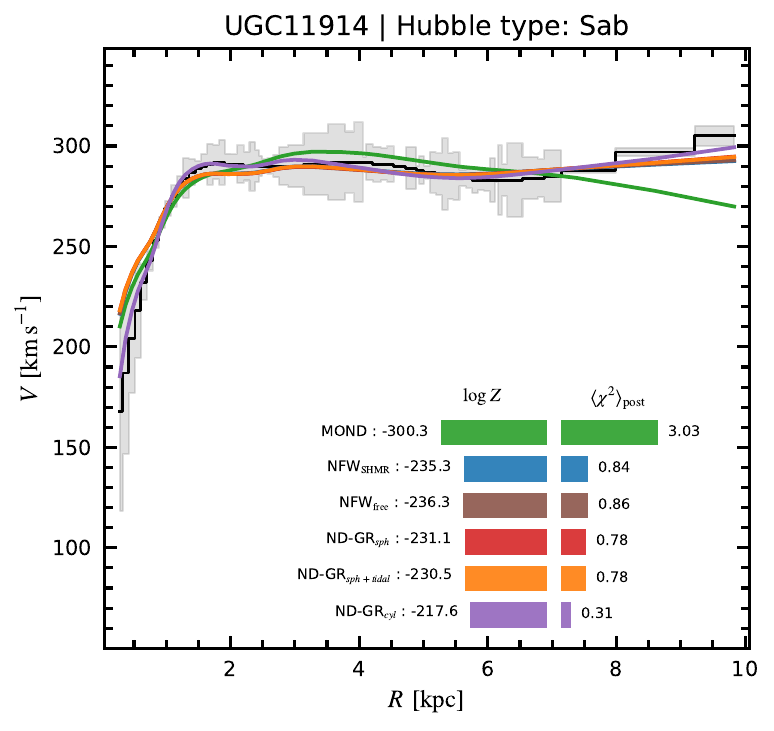}%
    \hfill
\includegraphics[width=0.49\linewidth]{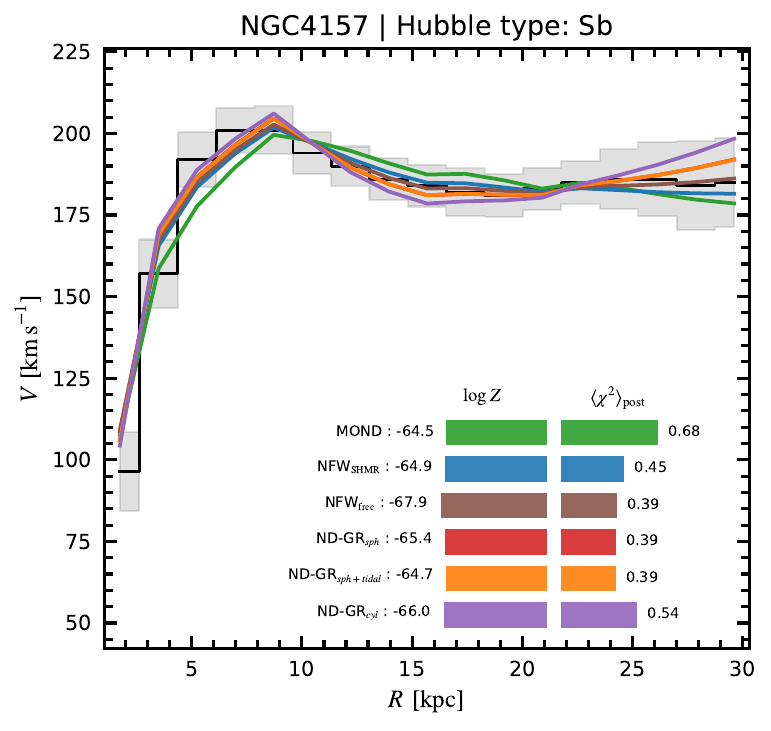} \\

\includegraphics[width=0.49\linewidth]{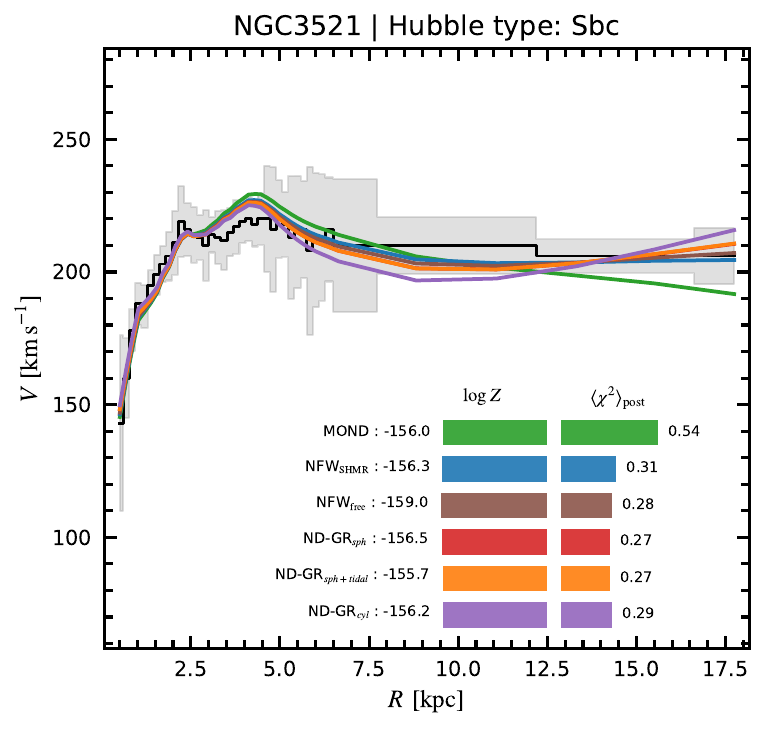} %
    \hfill
\includegraphics[width=0.49\linewidth]{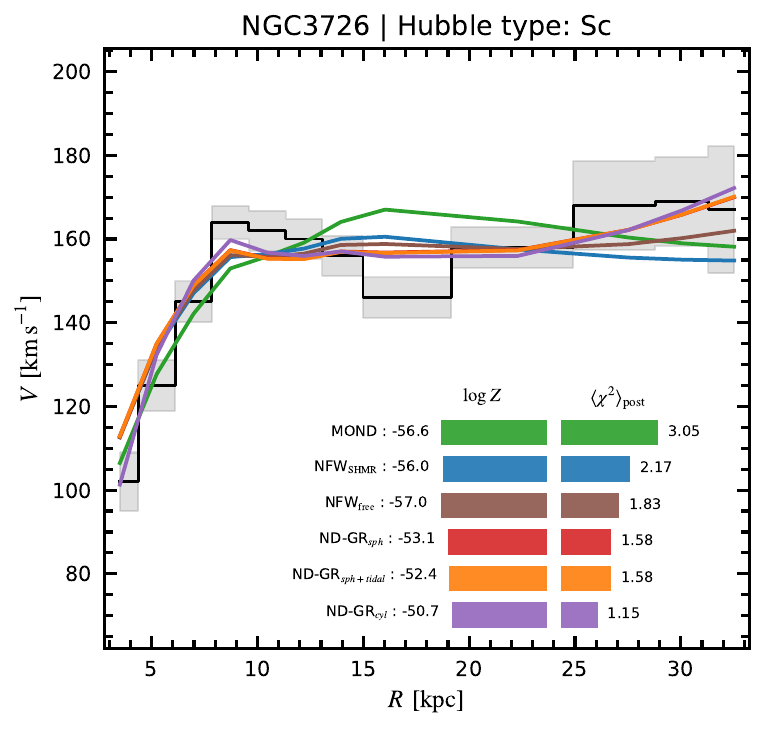}\\

    \caption{
    Same as Figure \ref{fig:rotation_benchmarks}, but for all the morphologies that are present in the SPARC sample. }
    \label{fig:rotation_morphology}
\end{figure}

\begin{figure}[!htbp]
 \centering
 \addtocounter{figure}{-1} 
    \includegraphics[width=0.49\linewidth]{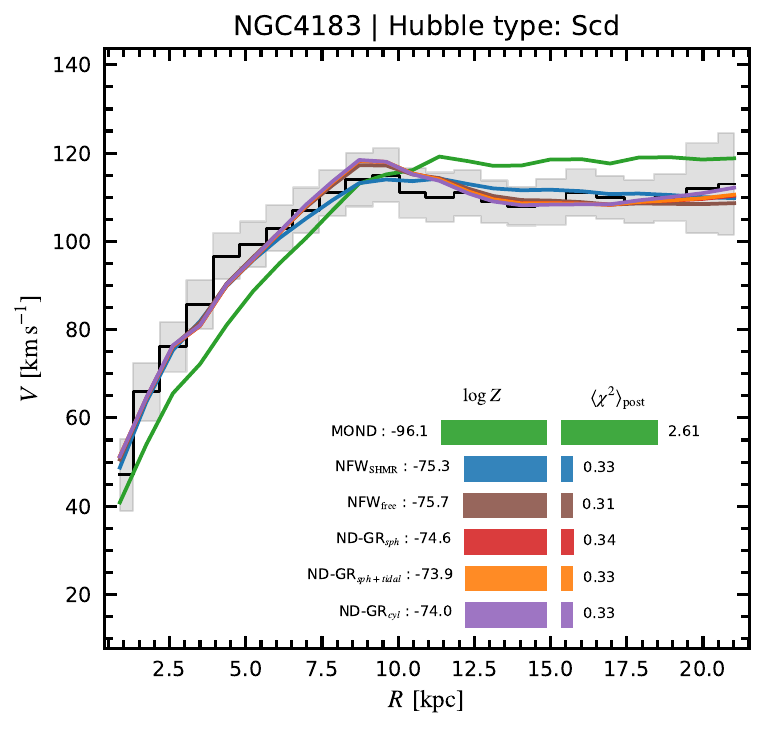}%
    \hfill
    \includegraphics[width=0.49\linewidth]{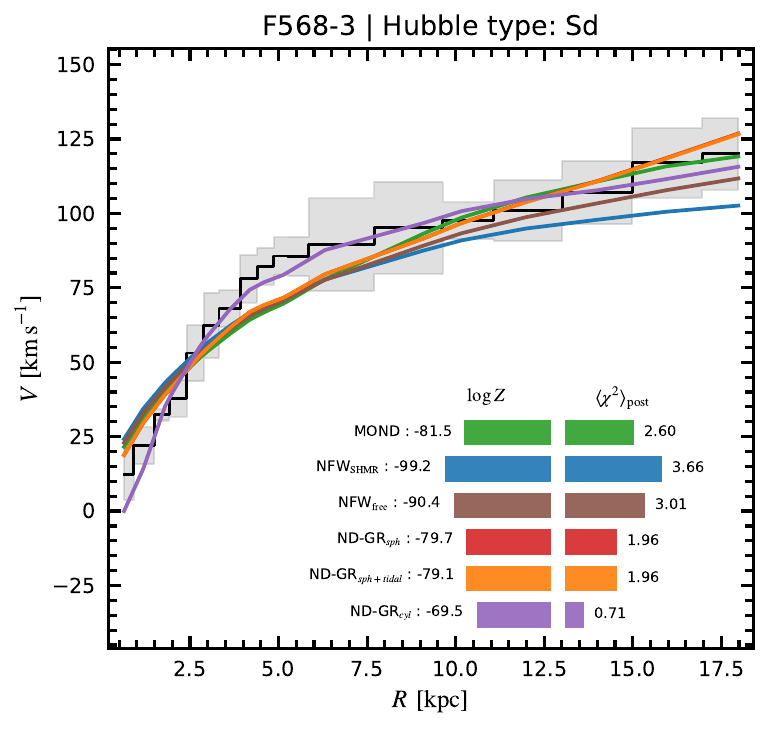}
 \\

    \includegraphics[width=0.49\linewidth]{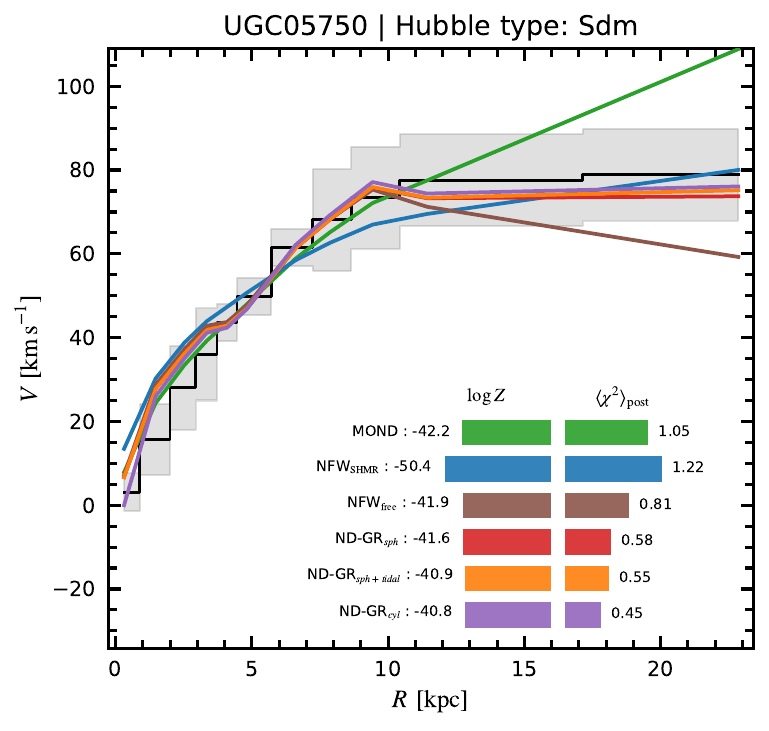} %
    \hfill
\includegraphics[width=0.49\linewidth]{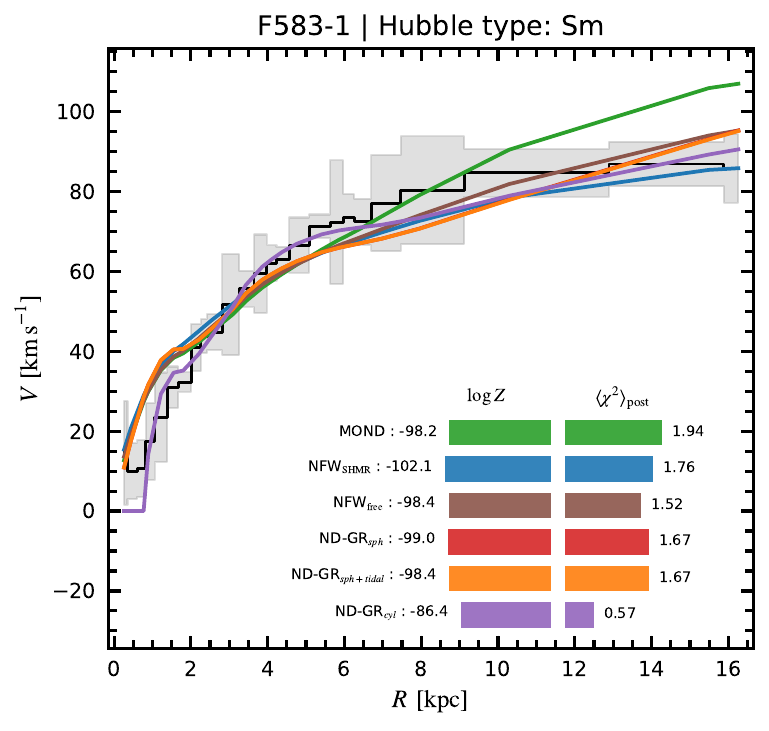}\\

    \includegraphics[width=0.49\linewidth]{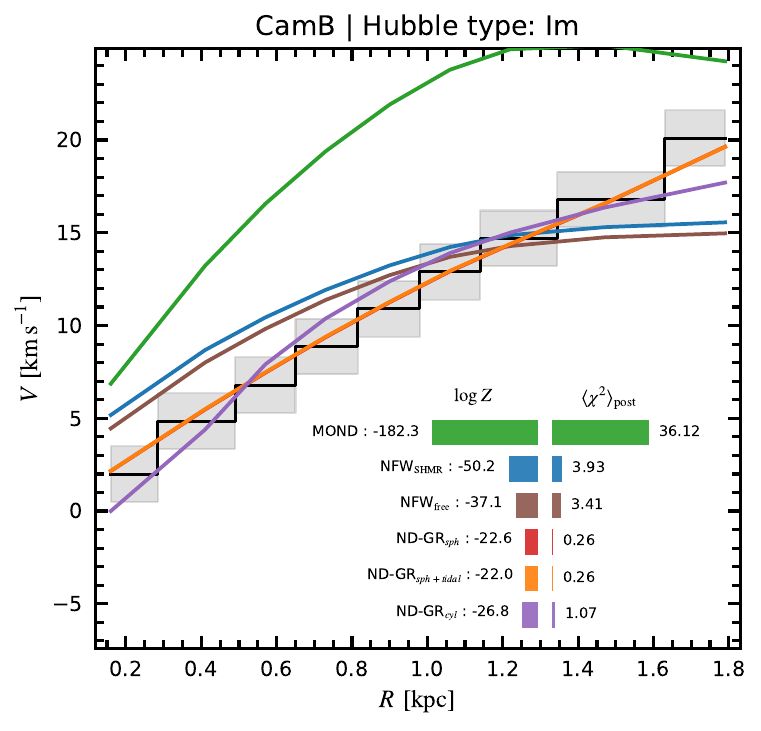} %
    \hfill
\includegraphics[width=0.49\linewidth]{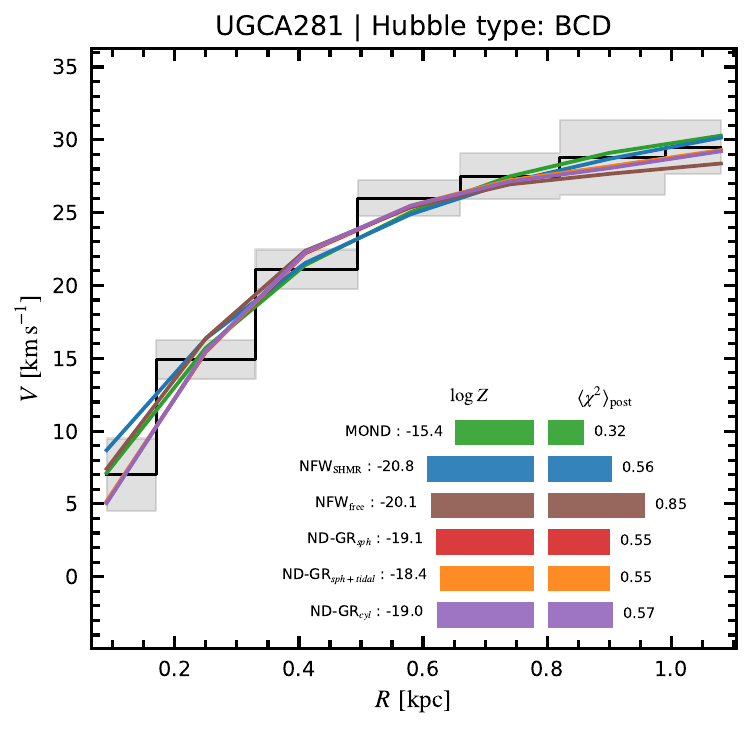} \\

    \caption{
    Continued. }
\end{figure}

\subsection{Goodness of Fit with non-Dirichlet GR}

\begin{table}[!htbp]
\centering
\footnotesize
\setlength{\tabcolsep}{6pt}
\renewcommand{\arraystretch}{1.2}
\begin{tabular}{lcccccc}
\toprule
\rowcolor[gray]{0.88}
& & & \multicolumn{4}{c}{\textbf{Number of galaxies}} \\
\rowcolor[gray]{0.88}
\textbf{Model}
& \textbf{Median}
& \textbf{Mean}
& $\overline{\chi^2}<1$
& $\overline{\chi^2}<2$
& $\overline{\chi^2}<3$
& $\overline{\chi^2}<5$ \\
\midrule
\rowcolor[gray]{0.95}
\GRsph
& 1.386 & 3.734 & 59 & 89 & 105 & 126 \\
\GRtidal
& 1.389 & 3.548 & 59 & 91 & 106 & 126 \\
\rowcolor[gray]{0.95}
\GRcyl
& 1.031 & 2.725 & 69 & 105 & 119 & 130 \\
MOND
& 2.418 & 7.673 & 31 & 62 & 85 & 103 \\
\rowcolor[gray]{0.95}
\NFWSHMR
& 1.242 & 2.077 & 58 & 101 & 115 & 133 \\
\NFWfree
& 1.012 & 1.654 & 71 & 114 & 124 & 135 \\
\midrule
\rowcolor[gray]{0.95}
Any ND-GR
& -- & -- & 74 & 108 & 121 & 132 \\
\bottomrule
\end{tabular}
\caption{
Goodness-of-fit statistics for the common sample of
143 SPARC galaxies satisfying the posterior convergence
criterion for all six models.
We report the median and mean of the posterior-averaged
normalized chi-squared statistic
$\overline{\chi^2}\equiv
\langle\chi^2_{\rm avg}\rangle_{\rm post}$
across the galaxy population, together with the number
of galaxies satisfying each goodness-of-fit threshold.
The final row counts galaxies for which at least one
of the three ND-GR configurations satisfies the
corresponding threshold, counting each galaxy only once.
}
\label{tab:chi2_population_summary}
\end{table}

\begin{figure}[t]
    \centering
    \includegraphics[width=0.9\linewidth]{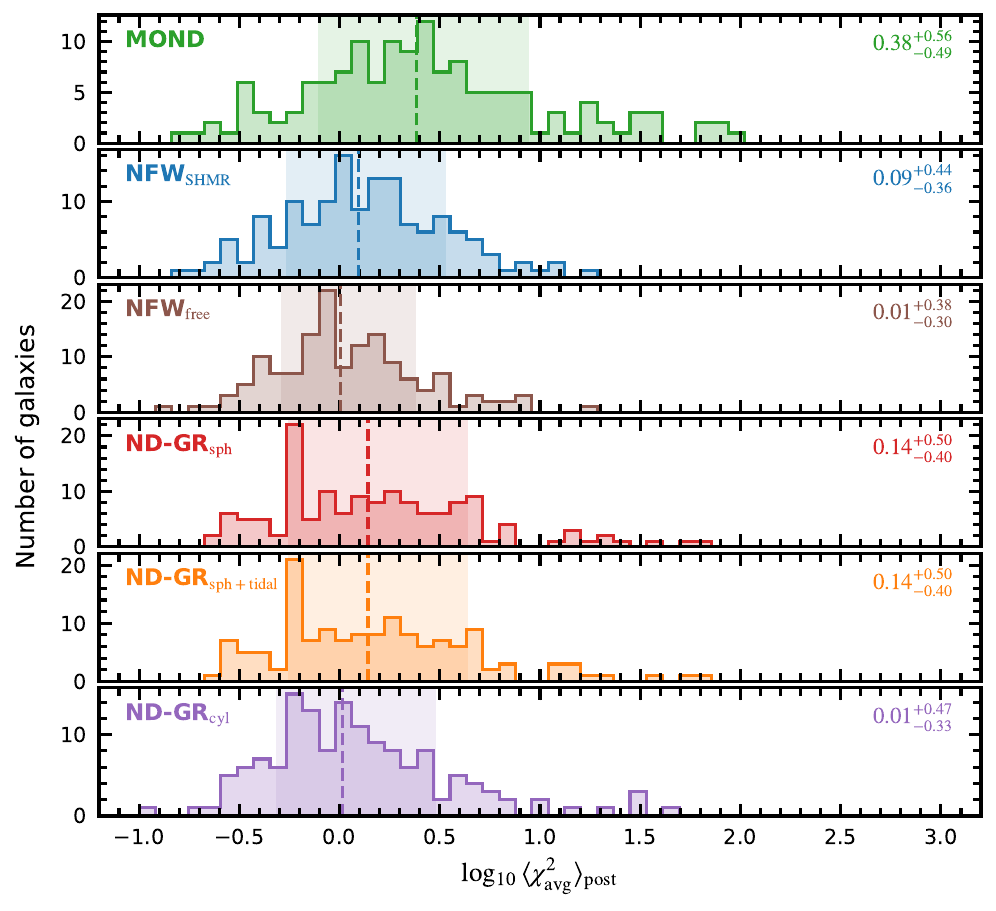}
    \caption{Histograms showing the distributions of $\log_{10} \langle \chi^2 \rangle_{\rm post}$ across all SPARC galaxies in our sample, separately for each model considered. The vertical dashed lines indicate the median values, while the shaded regions encompass the central 68\% of each distribution. The models exhibit broadly comparable goodness of fit, although the substantial spread indicates considerable galaxy-to-galaxy variation, with each model yielding poor fits for a subset of galaxies.}
    \label{fig:Chi2 fits histogram}
\end{figure}

We first assess the quality of the rotation-curve fits
for the 143 SPARC galaxies satisfying the posterior
convergence criterion.
Figure~\ref{fig:Chi2 fits histogram} presents the
distributions of $\log_{10}\overline{\chi^2}$,
where $\overline{\chi^2}\equiv
\langle\chi^2_{\rm avg}\rangle_{\rm post}$,
while Table~\ref{tab:chi2_population_summary}
summarizes the goodness-of-fit statistics for all six
models considered in this work.
Among the ND-GR configurations, the cylindrical
geometry achieves the lowest median
$\overline{\chi^2}\simeq1.03$, comparable to those
of \NFWSHMR~ ($1.24$) and \NFWfree~ ($1.01$),
and considerably smaller than that of MOND ($2.42$).
The individual values for all galaxies and models
are reported in Table~\ref{tab:chi2_table}.

Interestingly, considering the spherical,
spherical-plus-tidal and cylindrical ND-GR configurations
collectively, we find that at least one of these
geometrical solutions reproduces the observed rotation
curves with $\overline{\chi^2}<3$ in 121 galaxies
($84.6\%$) and $\overline{\chi^2}<5$ in 132 galaxies
($92.3\%$). These results highlight the complementary
role of different hypersurface geometries in accounting
for the galactic mass discrepancy.
The larger population means relative to the medians
reflect the presence of a subset of galaxies with
substantially poorer fits, for which the NFW models
generally perform better than the present ND-GR
configurations.

For the NFW models, our $\chi^2$ values are of a
similar order of magnitude to those reported in
previous SPARC analyses
\cite{Li:2018rnd,GuptaSamaras2026}.
The cylindrical ND-GR fits also achieve a range of
fit qualities comparable to the published DARKexp
results of \cite{Williams:2025bjv}, although
differences in the fitting procedures and the
definition of the goodness-of-fit statistic prevent
a strictly direct comparison.

To place the goodness of fit of ND-GR in the broader
context of dark matter halo models, we further compare
our results with the DC14 and Einasto fits reported in
Ref.~\cite{Li2020SPARCHalos}, with both flat and
$\Lambda$CDM-motivated priors.
The comparison is performed for a common subset of
135 SPARC galaxies\footnote{Eight galaxies are excluded from this
comparison because the Einasto catalogue reports
non-finite reduced $\chi^2$ values for them.} for which finite goodness-of-fit
statistics are available for all the models
(Table~\ref{tab:NDGR_DC14_Einasto}).
While our analysis uses the posterior-averaged
normalized $\chi^2$, Ref.~\cite{Li2020SPARCHalos}
reports the reduced $\chi^2$ associated with the
best-fit parameters. The two analyses also differ
in their treatment of galactic distances,
inclinations and stellar mass-to-light ratios.
The comparison therefore provides an indication
of the relative quality of the rotation-curve
fits obtained under different inference prescriptions.

Interestingly, the cylindrical ND-GR model achieves
a median $\chi^2\simeq1.13$, compared with $1.35$
and $1.42$ for the cosmologically constrained DC14
and Einasto halo models, respectively.
The corresponding values for the halo models with
flat priors are $0.77$ and $0.66$.
Considering the three ND-GR configurations collectively,
we obtain $\chi^2<2$ for 100 galaxies and $\chi^2<5$
for 124 galaxies, compared with 109 and 127 galaxies
for DC14 with flat priors and 111 and 127 galaxies
for Einasto with flat priors, respectively.
These results indicate that the goodness of fit
achieved through the statistical geometry of timelike
hypersurfaces is broadly comparable to that obtained
with more general dark matter halo profiles.
A Bayesian evidence comparison under a common
likelihood and prior prescription would further
quantify the relative statistical support for
these descriptions.

\begin{table}[!htbp]
\centering
\footnotesize
\setlength{\tabcolsep}{5pt}
\renewcommand{\arraystretch}{1.2}
\begin{tabular}{lcccccc}
\toprule
\rowcolor[gray]{0.88}
& & & \multicolumn{4}{c}{\textbf{Number of galaxies}} \\
\rowcolor[gray]{0.88}
\textbf{Model}
& \textbf{Median}
& \textbf{Mean}
& $\chi^2<1$
& $\chi^2<2$
& $\chi^2<3$
& $\chi^2<5$ \\
\midrule

\multicolumn{7}{l}{\textit{ND-GR: posterior-averaged
normalized $\chi^2$}} \\

\rowcolor[gray]{0.95}
\GRsph
& 1.580 & 3.899 & 54 & 81 & 97 & 118 \\
\GRtidal
& 1.541 & 3.702 & 54 & 83 & 98 & 118 \\
\rowcolor[gray]{0.95}
\GRcyl
& 1.126 & 2.829 & 63 & 97 & 111 & 122 \\
Any ND-GR
& -- & -- & 68 & 100 & 113 & 124 \\
\midrule
\multicolumn{7}{l}{\textit{Dark matter haloes: reduced $\chi^2$}  }\\
\rowcolor[gray]{0.95} 
\NFWfree & 1.387 & 2.274 & 56 & 85 & 103 & 117 \\
 \NFWSHMR &  1.452 & 2.520 & 46 & 88 & 102 & 118 \\
\rowcolor[gray]{0.95} \Mond &  2.790 & 8.755 & 28 & 53 & 73 & 95 \\
\midrule
\multicolumn{7}{l}{\textit{ND-GR: reduced $\chi^2$}} \\
\rowcolor[gray]{0.95} \GRsph &1.809 & 4.625 & 49 & 75 & 88 & 111 \\
 \GRtidal & 1.894 & 4.806 & 46 & 71 & 87 & 108 \\
\rowcolor[gray]{0.95}  \GRcyl & 1.031 & 3.191 & 67 & 92 & 107 & 116 \\
Any ND-GR & -- & -- & 88 & 114 & 123 & 128 \\
\midrule
\multicolumn{7}{l}{\textit{Dark matter haloes:
reduced $\chi^2$ from Ref.~\cite{Li2020SPARCHalos}} } \\

\rowcolor[gray]{0.95}
DC14 (flat)
& 0.770 & 1.439 & 81 & 109 & 120 & 127 \\
DC14 ($\Lambda$CDM)
& 1.350 & 2.063 & 56 & 88 & 107 & 123 \\
\rowcolor[gray]{0.95}
Einasto (flat)
& 0.660 & 1.310 & 85 & 111 & 120 & 127 \\
Einasto ($\Lambda$CDM)
& 1.420 & 2.313 & 49 & 86 & 101 & 117 \\

\bottomrule
\end{tabular}
\caption{
Comparison of the ND-GR goodness-of-fit statistics with
the DC14 and Einasto halo fits of
Ref.~\cite{Li2020SPARCHalos}, with flat and
$\Lambda$CDM-motivated priors. For this we use the common sample of 135 SPARC galaxies.
For ND-GR, $\chi^2$ denotes the posterior-averaged
normalized statistic defined in Eq.~\eqref{eq:chi2_posterior_mean}, whereas
for DC14 and Einasto it denotes the reduced $\chi^2$
reported in Ref.~\cite{Li2020SPARCHalos}.
Eight galaxies with non-finite reduced $\chi^2$
in the Einasto catalogue are excluded from this
comparison. The maximum posterior sample parameters are used to determine the reduced $\chi^2$ estimates.
The row labelled ``Any ND-GR'' counts galaxies for
which at least one of the three geometrical
configurations satisfies the corresponding threshold.
}
\label{tab:NDGR_DC14_Einasto}
\end{table}

\subsection{Model comparison with Bayesian evidence}

\begin{table}[!htbp]
\centering
\footnotesize
\setlength{\tabcolsep}{5pt}
\renewcommand{\arraystretch}{1.15}
\begin{tabular}{lccccc}
\toprule
\rowcolor[gray]{0.88}
\textbf{Model preference by Bayesian evidences}
& $\overline{\chi^2}<1$
& $\overline{\chi^2}<2$
& $\overline{\chi^2}<3$
& $\overline{\chi^2}<5$
& \textbf{All} \\
\midrule
Galaxies considered (any ND-GR)
& 74 & 108 & 121 & 132 & 143 \\
\midrule
\multicolumn{6}{l}{\itshape ND-GR versus \NFWSHMR} \\
\rowcolor[gray]{0.95}
ND-GR preferred
& 51 & 71 & 78 & 84 & 84 \\
Competitive
& 18 & 26 & 26 & 26 & 26 \\
\rowcolor[gray]{0.95}
\NFWSHMR\ preferred
& 5 & 11 & 17 & 22 & 33 \\
ND-GR preferred or competitive
& \textbf{69} & \textbf{97} & \textbf{104}
& \textbf{110} & \textbf{110} \\
\midrule
\multicolumn{6}{l}{\itshape ND-GR versus \NFWfree} \\
\rowcolor[gray]{0.95}
ND-GR preferred
& 46 & 59 & 61 & 64 & 64 \\
Competitive
& 25 & 39 & 42 & 43 & 43 \\
\rowcolor[gray]{0.95}
\NFWfree\ preferred
& 3 & 10 & 18 & 25 & 36 \\
ND-GR preferred or competitive
& \textbf{71} & \textbf{98} & \textbf{103}
& \textbf{107} & \textbf{107} \\
\midrule
\multicolumn{6}{l}{\itshape ND-GR versus MOND} \\
\rowcolor[gray]{0.95}
ND-GR preferred
& 36 & 56 & 62 & 70 & 72 \\
Competitive
& 12 & 19 & 19 & 19 & 20 \\
\rowcolor[gray]{0.95}
MOND preferred
& 26 & 33 & 40 & 43 & 51 \\
ND-GR preferred or competitive
& \textbf{48} & \textbf{75} & \textbf{81}
& \textbf{89} & \textbf{92} \\
\bottomrule
\end{tabular}
\caption{
Bayesian evidence comparison of ND-GR with
\NFWSHMR, \NFWfree and MOND for different
goodness-of-fit thresholds. For each galaxy,
we consider the ND-GR configuration with the
highest Bayesian evidence among those satisfying
the corresponding threshold on
$\overline{\chi^2}\equiv
\langle\chi^2_{\rm avg}\rangle_{\rm post}$.
Defining the Bayes factor
$B=Z_{\text{ND-GR}}/Z_{\rm alternative}$,
we classify ND-GR as preferred for $B>5$,
competitive for $1/5\leq B\leq5$, and the
alternative model as preferred for $B<1/5$.
The final column presents the comparison
over all 143 galaxies without a goodness-of-fit
restriction.
}
\label{tab:evidence_chi2_population}
\end{table}

\begin{table}[!htbp]
\centering
\footnotesize
\setlength{\tabcolsep}{6pt}
\renewcommand{\arraystretch}{1.15}
\begin{tabular}{llccc}
\toprule
\rowcolor[gray]{0.88}
\textbf{Model A}
& \textbf{Model B}
& \textbf{A preferred}
& \textbf{Competitive}
& \textbf{B preferred} \\
\midrule
\multicolumn{5}{l}{\itshape Internal ND-GR comparisons} \\
\rowcolor[gray]{0.95}
\GRcyl & \GRsph
& 47 & 66 & 30 \\
\GRcyl & \GRtidal
& 43 & 65 & 35 \\
\rowcolor[gray]{0.95}
\GRtidal & \GRsph
& 16 & 127 & 0 \\
\midrule
\multicolumn{5}{l}{\itshape Cylindrical ND-GR comparisons} \\
\rowcolor[gray]{0.95}
\GRcyl & \NFWSHMR
& 77 & 31 & 35 \\
\GRcyl & \NFWfree
& 53 & 41 & 49 \\
\rowcolor[gray]{0.95}
\GRcyl & MOND
& 68 & 17 & 58 \\
\midrule
\multicolumn{5}{l}{\itshape Spherical ND-GR with tidal effects} \\
\rowcolor[gray]{0.95}
\GRtidal & \NFWSHMR
& 67 & 27 & 49 \\
\GRtidal & \NFWfree
& 50 & 45 & 48 \\
\rowcolor[gray]{0.95}
\GRtidal & MOND
& 64 & 23 & 56 \\
\midrule
\bottomrule
\end{tabular}
\caption{
Pairwise Bayesian evidence comparisons between the three
ND-GR configurations and between each individual ND-GR
configuration and the two NFW halo models and MOND.
All comparisons are performed over the common sample of
143 SPARC galaxies without imposing goodness-of-fit thresholds.
Defining the Bayes factor $B_{\rm AB}=Z_{\rm A}/Z_{\rm B}$,
we report the number of galaxies for which model A
is preferred ($B_{\rm AB}>5$), the two models are
statistically competitive ($1/5\leq B_{\rm AB}\leq5$),
or model B is preferred ($B_{\rm AB}<1/5$).
}
\label{tab:NDGR_internal_evidence}
\end{table}

\begin{figure}
    \centering
    \includegraphics[width=0.9\linewidth]{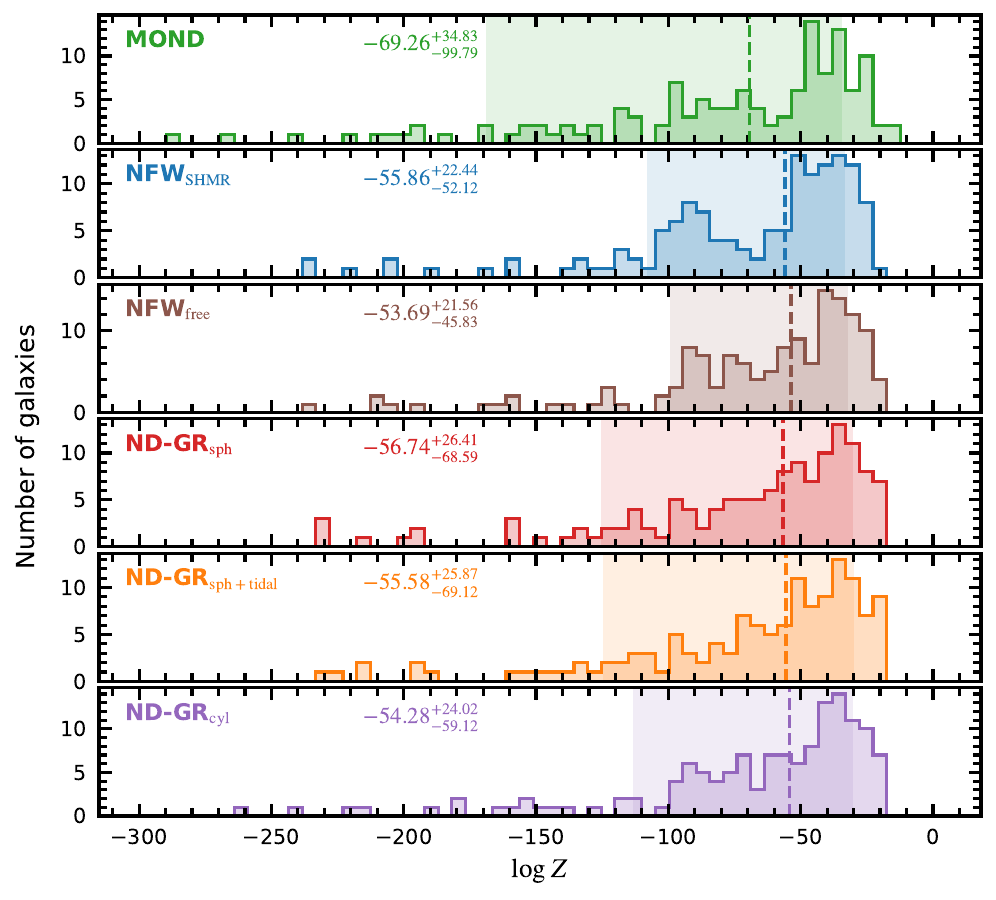}
   \caption{Histograms showing the distributions of the
log-evidence $\log \mathcal{Z}$ across the SPARC
galaxies in our sample, separately for each model
considered. The vertical dashed lines indicate the
median values, while the shaded regions encompass
the central 68\% of each distribution.
The NFW and ND-GR configurations achieve broadly
comparable median Bayesian evidences, with cylindrical
ND-GR achieving the highest median among the three
ND-GR configurations. MOND exhibits the lowest median
Bayesian evidence.}
    \label{fig:evidences_histogram}
\end{figure}

Figure~\ref{fig:evidences_histogram} shows the
distributions of logarithmic Bayesian evidences
across the 143 SPARC galaxies for all six models
considered in this work. MOND yields the lowest
median evidence, while the NFW and ND-GR models
achieve broadly comparable values. Among the three
ND-GR configurations, the cylindrical geometry
achieves the highest median Bayesian evidence.
This is consistent with the predominantly
disc-dominated nature of the SPARC galaxies.
The individual Bayesian evidences for all galaxies
and models are reported in Table~\ref{tab:evidences}.

In Table~\ref{tab:evidence_chi2_population}, we
combine the goodness-of-fit statistics with Bayesian
model comparison by considering different thresholds
on the posterior-averaged normalized $\chi^2$.
For each galaxy, we select the ND-GR configuration
with the highest Bayesian evidence among those
satisfying the corresponding goodness-of-fit threshold.
Interestingly, among the 108 galaxies for which
at least one ND-GR configuration achieves
$\overline{\chi^2}<2$, ND-GR is preferred or
statistically competitive with \NFWSHMR,
\NFWfree~ and MOND in 97 ($89.8\%$),
98 ($90.7\%$) and 75 ($69.4\%$) galaxies,
respectively. Even without imposing a goodness-of-fit
threshold, ND-GR remains preferred or competitive
with each of the three comparison models for
the majority of the 143 galaxies.
These results demonstrate that the ND-GR solutions
can achieve both good descriptions of the observed
rotation curves and competitive Bayesian evidences
under the adopted likelihoods and priors.

\begin{figure}
   
   \includegraphics[width=0.49\linewidth]{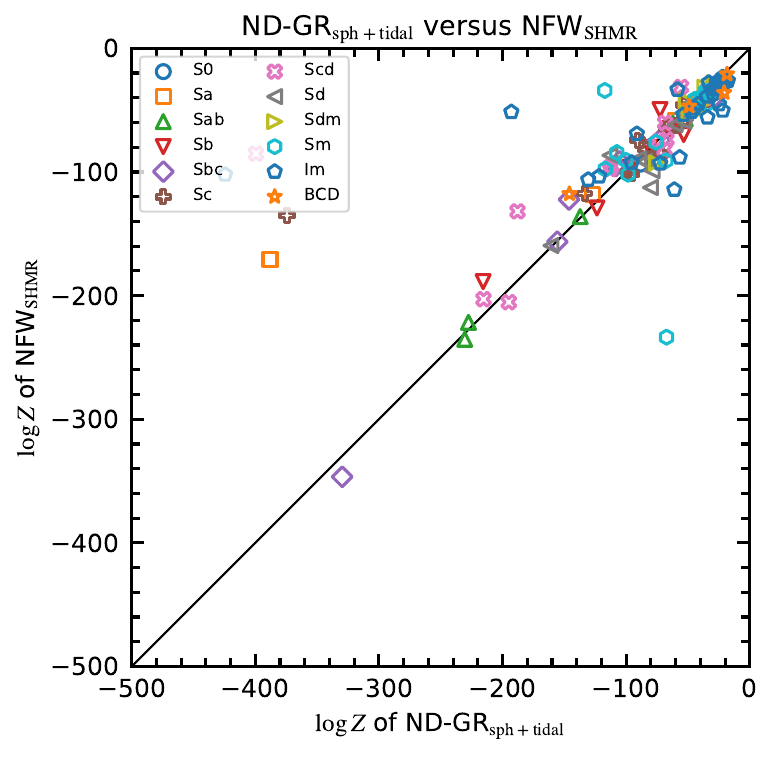}
    \includegraphics[width=0.49\linewidth]{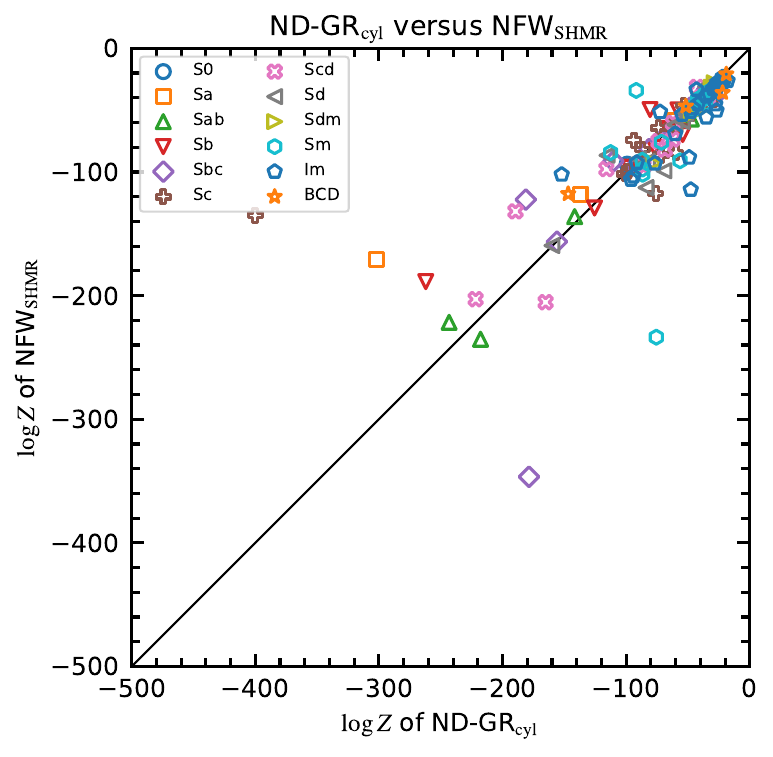} \\ 
   \includegraphics[width=0.49\linewidth]{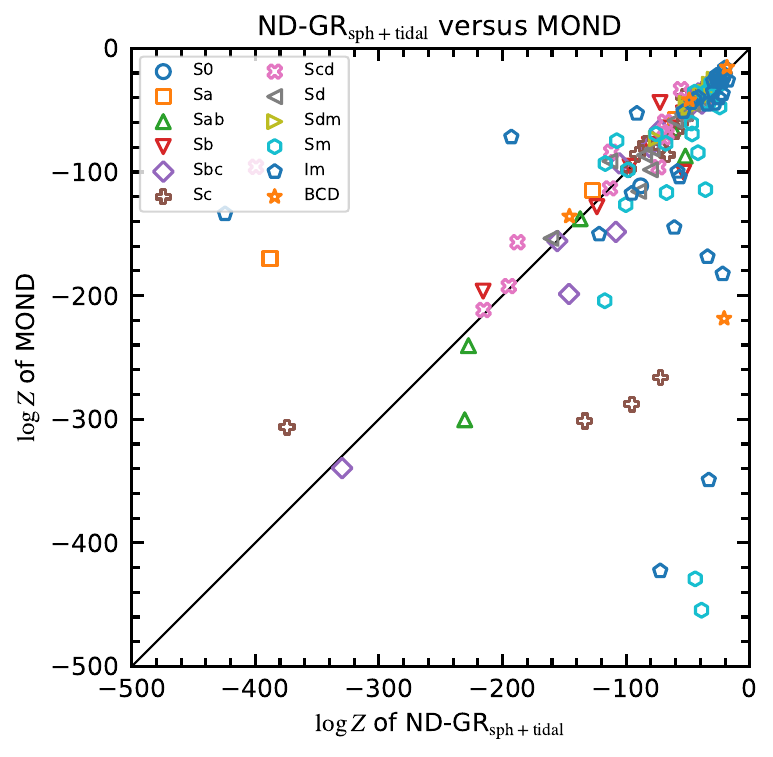}
    \includegraphics[width=0.49\linewidth]{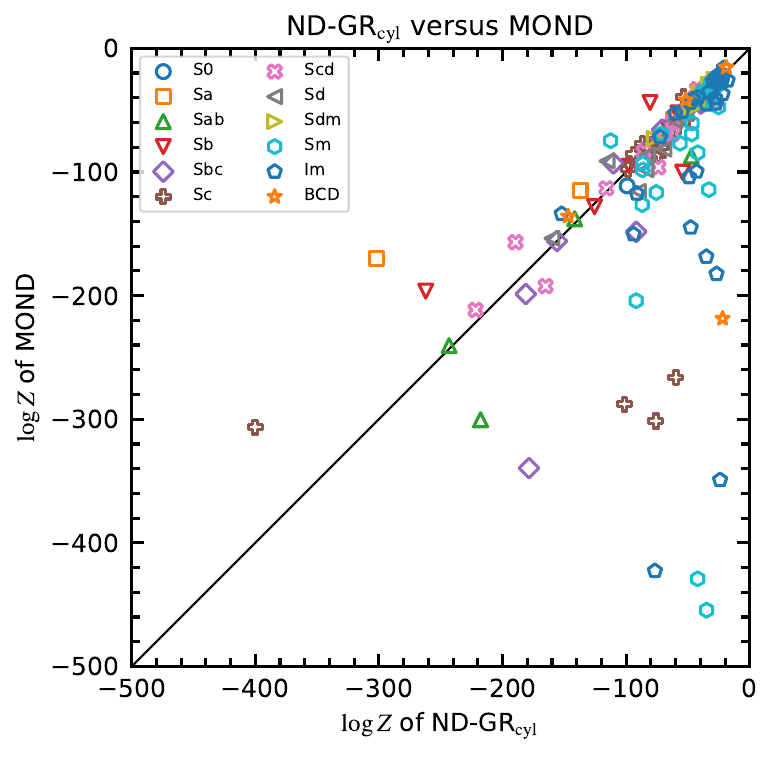} 
\caption{Scatter plots comparing the log-evidences
of individual SPARC galaxies for \GRtidal~ and
\GRcyl~ against \NFWSHMR~ and MOND.
Marker styles indicate galaxy morphology, revealing
no clear morphology-dependent trends in the model
comparisons. Points along the diagonal correspond
to equal Bayesian evidence for the two models
being compared.}
\label{fig:evidence_scatter_comparison}
\end{figure}

Figure~\ref{fig:evidence_scatter_comparison}
presents galaxy-by-galaxy comparisons of
\GRtidal~ and \GRcyl~ \\ against \NFWSHMR~
and MOND. 
The markers distinguish the twelve
galaxy morphologies in the SPARC sample.
No clear systematic dependence on morphology
is apparent from these comparisons.
The inclusion of tidal effects generally produces
modest changes in the Bayesian evidence relative
to the isolated spherical configuration, although
their contribution can be significant for individual
galaxies. Together, these results highlight the
complementary role of spherical and cylindrical
hypersurface geometries in accounting for the
observed galactic mass discrepancy (See Table.~\ref{tab:NDGR_internal_evidence} for summary).

\subsection{The population level posterior model parameters in GR}

\begin{figure}
\centering
\includegraphics[width=0.49\linewidth]{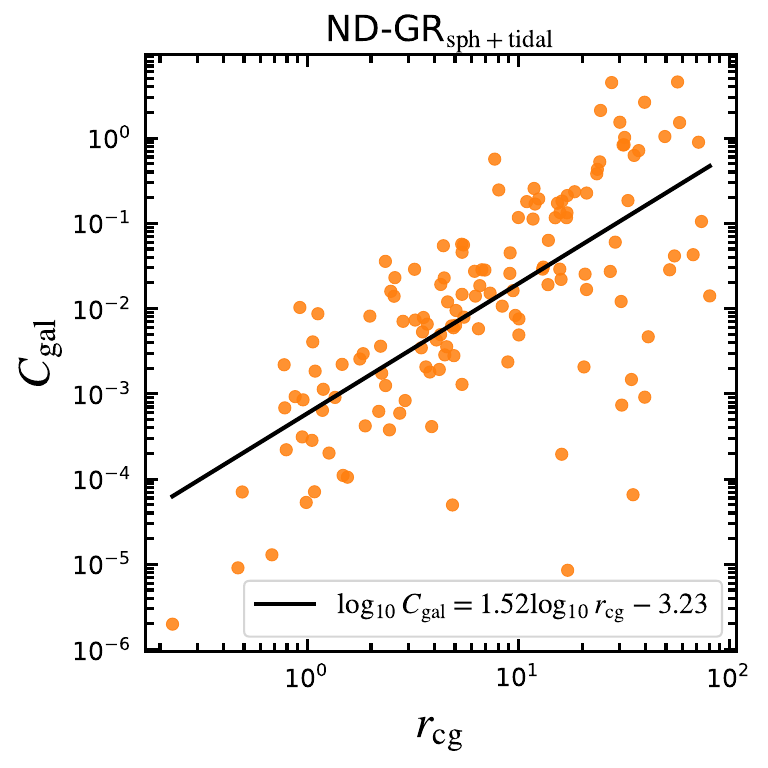}
\includegraphics[width=0.49\linewidth]{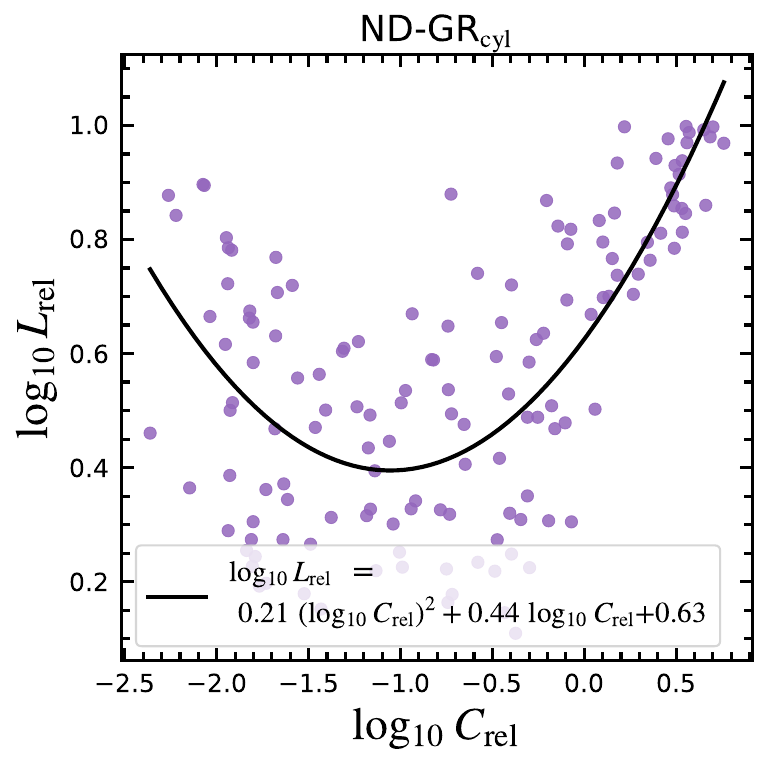} 
  
\caption{The posterior means of the main novel ND-GR parameters exhibit systematic trends, suggesting potential relationships between the inferred parameter values. In particular, $\log_{10}C_{\rm sph}$ and $\log_{10} r_{\rm cg}$ follow an approximately linear relation with some scatter in the \GRsph~ model, whereas $\log_{10}L_{\rm rel}$ and $\log_{10}C_{\rm rel}$ display a roughly parabolic trend in the \GRcyl~ model.}
 \label{fig:parameter_trends_gr}
\end{figure}

Figure~\ref{fig:parameter_trends_gr} shows the
population-level distributions of the inferred
geometrical parameters in \GRtidal~ and \GRcyl.
For \GRtidal, the coarse-graining radius
$r_{\rm cg}$ and the amplitude $C_{\rm sph}$
exhibit an approximately linear correlation
in logarithmic space, with considerable scatter.
Similarly, $\log_{10}C_{\rm rel}$ and
$\log_{10}L_{\rm rel}$ display an approximately
quadratic relation in \GRcyl.
These correlations suggest that the characteristic
length scales and amplitudes of the geometrical
contributions may be related through the physical
properties and formation histories of galaxies.
A substantially larger galaxy sample, such as
the forthcoming BIG-SPARC database, would help
establish the statistical significance and physical
origin of these relations
\cite{Lelli2016,Haubner2026BIGSPARC}.

\begin{figure}
\centering
\includegraphics[width=0.49\linewidth]{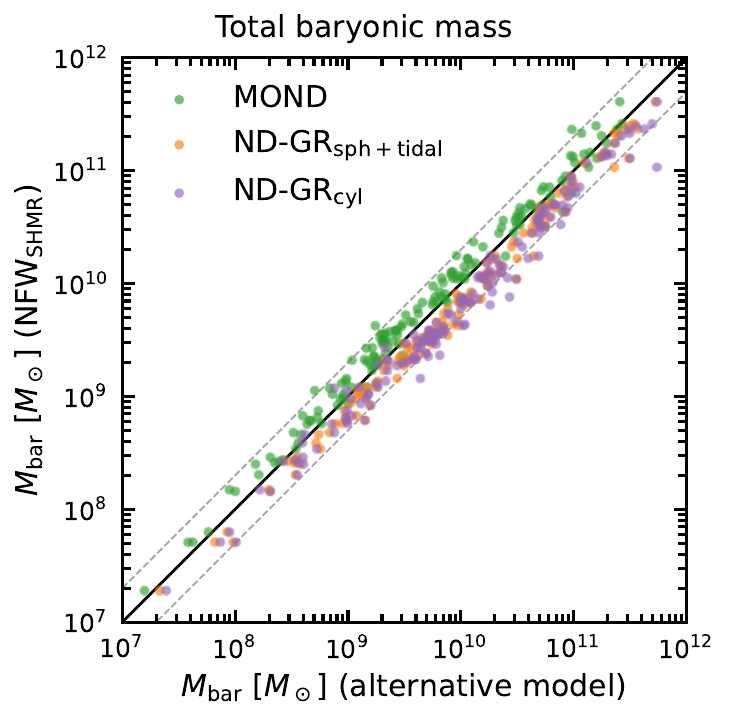}
\includegraphics[width=0.49\linewidth]{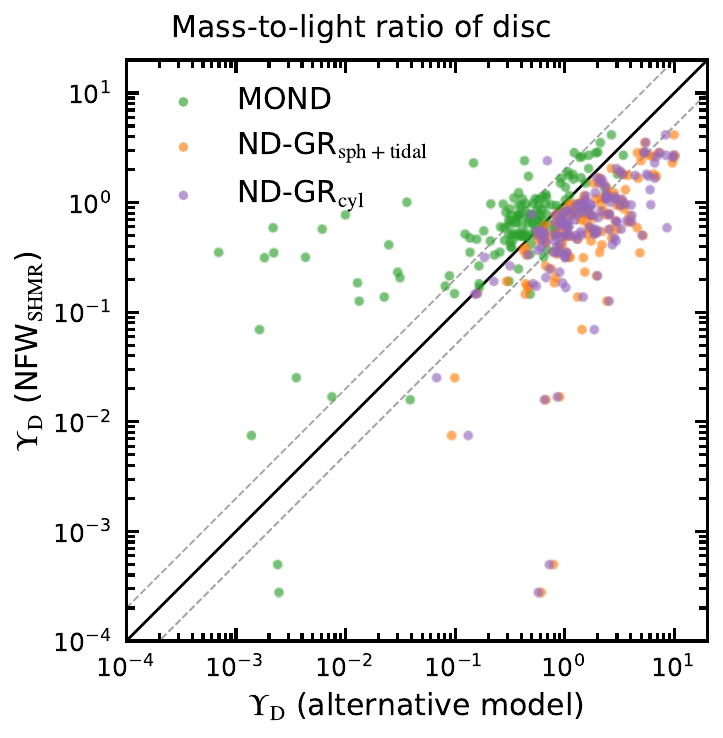}

\caption{Comparison of the inferred total baryonic masses (left) and disc mass-to-light ratios (right) for the 143 galaxies in our sample.
The values inferred under MOND (green), \GRtidal~ (orange),
and \GRcyl~ (purple) are compared with those inferred under
$\mathrm{NFW}_{\rm SHMR}$.
Each point represents the posterior mean for a given galaxy and model.
The solid black line indicates equality, while the dashed lines
mark deviations by a factor of two.}   \label{fig:mbar_m2l}
\end{figure}

In Fig.~\ref{fig:mbar_m2l}, we further compare
the inferred baryonic masses and stellar disc
mass-to-light ratios across \Mond, \GRtidal,
\GRcyl, and \NFWSHMR.
Relative to \NFWSHMR, MOND generally favours
lower values of both quantities, whereas the
ND-GR models tend to favour higher values.
These systematic differences reflect the distinct
ways in which the gravitational contribution
beyond the observed baryons is determined in
each model. They may also have implications for
other galactic scaling relations, such as the
baryonic Tully--Fisher relation (bTFR)
\citep[][]{2019MNRAS.484.3267L}, which we leave
for future investigation.

\begin{figure}
    \centering
    \includegraphics[width=1\linewidth]{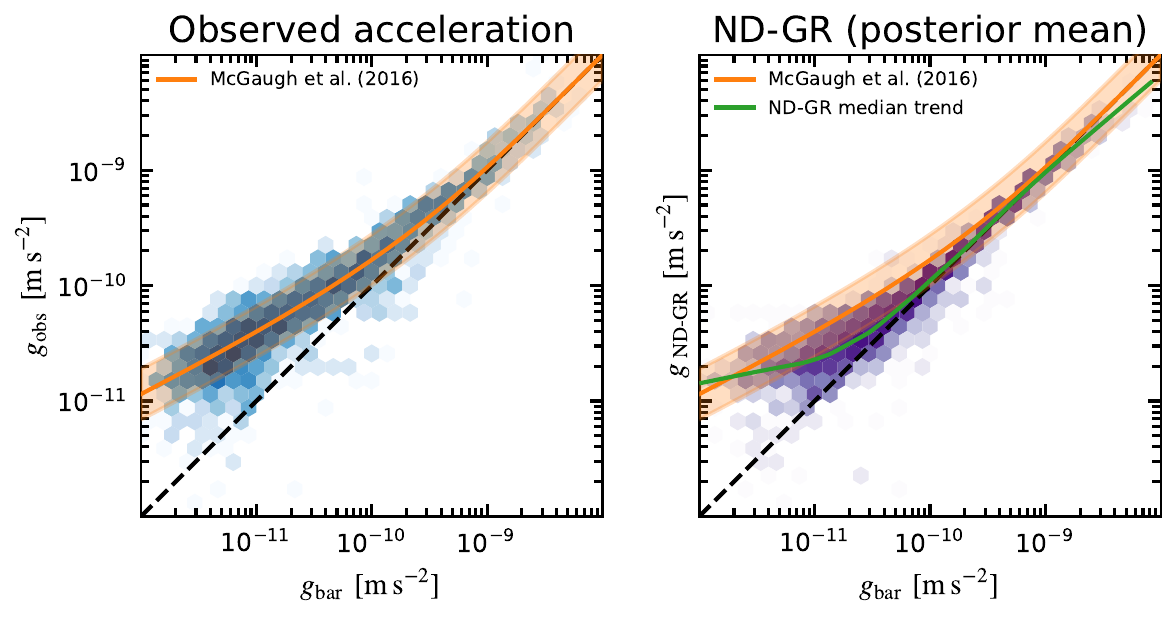}
\caption{
Radial acceleration relation for 143 SPARC galaxies.
\textit{Left:} Observed centripetal accelerations, $g_{\rm obs}=V_{\rm obs}^2/R$, plotted against baryonic accelerations computed using fixed stellar mass-to-light ratios $\Upsilon_d=0.5$ and $\Upsilon_b=0.7$ at $3.6\,\mu{\rm m}$, following the convention of \cite{McGaugh2016RAR}.
\textit{Right:} Accelerations predicted by the cylindrical ND-GR model, evaluated at the observed radii as $g_{\text{ND-GR}}=\langle V_{\text{ND-GR}}^2/R\rangle_{\rm post}$, plotted against baryonic accelerations calculated using galaxy-specific stellar mass-to-light ratios inferred from the ND-GR posterior distributions.
In both panels, the hexagonal bins represent the density of acceleration measurements, with darker shades indicating higher counts.
The solid orange curve shows the empirical relation of \cite{McGaugh2016RAR},
$g_{\rm RAR}=g_{\rm bar}/[1-\exp(-\sqrt{g_{\rm bar}/g_\dagger})]$,
where $g_\dagger=1.2\times10^{-10}\,{\rm m\,s^{-2}}$.
The shaded orange region indicates a $\pm0.22$ dex interval around this relation (equal to two times the proposed scatter of the relation).
The solid green curve in the right panel represents the ND-GR trend obtained using locally weighted scatterplot smoothing (LOWESS), applied directly to the individual posterior-mean acceleration points in logarithmic space with a smoothing fraction of $0.20$.
The dashed diagonal indicates the Newtonian relation $g=g_{\rm bar}$.
}
    \label{fig:RAR}
\end{figure}

We further examine the radial acceleration relation
(RAR) across the SPARC galaxies in our sample.
For each measured radius, we construct the observed
acceleration $g_{\rm obs}=V_{\rm obs}^2/R$ and the
corresponding baryonic acceleration
$g_{\rm bar}=V_{\rm bar}^2/R$.
In the left panel of Fig.~\ref{fig:RAR}, we adopt fixed
stellar mass-to-light ratios $\Upsilon_d=0.5$ and
$\Upsilon_b=0.7$, following the empirical RAR construction
of McGaugh et al.~\cite{McGaugh2016RAR}.
However, stellar population studies indicate that the
mass-to-light ratios at $3.6\,\mu{\rm m}$ vary with galaxy
colour, star formation history, metallicity and the
relative contributions of the disc and bulge
\cite{Schombert2019ML,Schombert2022ML}.
In the right panel, we therefore use the galaxy-specific
stellar mass-to-light ratios inferred from the cylindrical
ND-GR fits and compute the gravitational acceleration
from the posterior mean,
$g_{\rm ND-GR}=\langle V_{\rm c,ND-GR}^2/R\rangle_{\rm post}$..
Remarkably, the cylindrical ND-GR solutions reproduce
the broad acceleration correlation exhibited by the
observations, including the systematic enhancement
of the total gravitational acceleration over the
baryonic contribution at low accelerations, without
imposing a universal acceleration relation.
The remaining scatter and departures from the empirical
reference curve reflect the diversity of the individual
galactic solutions and the inferred stellar mass-to-light
ratios. This comparison provides a population-level
representation of the fitted rotation curves within
the ND-GR geometrical framework.
The emergence of the radial acceleration relation from
an underlying gravitational description has also been
investigated in the context of covariant emergent gravity
\cite{Hossenfelder2017Emergent,HossenfelderMistele2018RAR}.
Its redshift dependence may provide an additional
observational discriminator between different physical
explanations of the galactic mass discrepancy.

The population-level acceleration correlation shown in
Fig.~\ref{fig:RAR} motivates a further investigation
of its geometrical origin. In our framework, the
gravitational acceleration depends on the baryonic
mass distribution and the geometrical contributions
associated with finite timelike hypersurfaces.
An interesting possibility is that the empirical
radial acceleration relation emerges statistically
from an ensemble of galaxies with different baryonic
distributions, geometrical length scales, and matching
parameters. This can be examined directly from the
modified Poisson equation, beginning with the exact
spherical solutions for uniform baryonic distributions
and subsequently extending the analysis to general
galactic geometries. A statistical treatment of these
solutions may reveal whether a characteristic
acceleration scale and the observed dispersion
arise naturally from the geometrical construction.
We leave a systematic investigation of this
possibility for future work.

\subsection{Limitations of this study and outlook}

The goodness-of-fit and Bayesian evidence comparisons
in Tables~\ref{tab:chi2_population_summary}
and \ref{tab:evidence_chi2_population}
demonstrate the applicability of ND-GR across a
diverse population of galaxies, while identifying
individual systems for which the NFW or MOND
descriptions perform better.
Figure~\ref{fig:all_models_overview} presents the
posterior rotation-curve fits for the individual
SPARC galaxies, providing a more detailed view of
the relative performance of the six models.

The SPARC database assigns three quality flags to the
observed rotation curves: $Q=1$ for high-quality kinematic
data, $Q=2$ for data with minor asymmetries or lower
observational quality, and $Q=3$ for galaxies exhibiting
major asymmetries, significant non-circular motions, or
offsets between the stellar and gas distributions
\cite{Lelli2016SPARC}.
A comparison of the model performances within these
three quality classes would help establish whether the
poorly fitted galaxies are associated with observational
limitations or with the gravitational models themselves. It would also be interesting to examine the dependence
of posterior convergence and model preference on
these observational quality classes, particularly
for galaxies with significant kinematic asymmetries
or a limited number of measured radial points.
More precise measurements of galactic distances,
inclinations, stellar mass distributions, and gas
kinematics would further improve the analysis.
In particular, uncertainties in the inclination
and distance can affect several measured radial points
simultaneously. Recent work has also demonstrated the
importance of correlations between neighboring
rotation-curve measurements for the inferred mass
models and their statistical comparison
\cite{Chase2026Correlations}.
A future analysis incorporating these observational
uncertainties and their correlations would provide
a more stringent comparison of the competing models.
In the present analysis, the stellar mass-to-light ratios
$\Upsilon_d$ and $\Upsilon_b$ are inferred independently
for each galaxy under broad priors common to all
gravitational models.
Incorporating galaxy-specific photometric constraints
informed by stellar population modelling
\cite{Schombert2019ML,Schombert2022ML}
would enable a more physically informed Bayesian
comparison of the gravitational models.
This would also help quantify the contribution of
stellar population diversity to the intrinsic scatter
of the radial acceleration relation and the baryonic
Tully--Fisher relation.

Further observational tests can be carried out with
the MIGHTEE-H\,{\sc i} and LADUMA surveys, which
provide resolved rotation curves and improved
baryonic mass distributions for galaxies extending
to $z\simeq0.09$
\cite{Ponomareva2026MIGHTEE,
Varasteanu2026MIGHTEELADUMA}.
The forthcoming BIG-SPARC database and future
observations with the Square Kilometre Array (SKA)
will substantially extend the statistical reach
of galactic rotation-curve analyses
\cite{Haubner2026BIGSPARC,Blyth2015SKA}.
These observations will enable more stringent tests
of the radial acceleration relation, the baryonic
Tully--Fisher relation, their intrinsic scatter,
and the dependence of the ND-GR geometrical
parameters on galaxy morphology, environment
and redshift.

Most importantly, the growing gravitational lensing
datasets from Euclid and the Legacy Survey of Space
and Time (LSST) of the Vera C. Rubin Observatory
will provide stringent and independent tests of
the ND-GR framework
\cite{Euclid2025Overview,Euclid2026ECLIPSE,
Ivezic2019LSST}.
Since the ND-GR construction yields both weak-field
metric potentials, with $\Phi=\Psi$ in the stationary
pressureless geometrical sector considered here,
gravitational lensing offers a direct test of whether
the statistical geometry of timelike hypersurfaces
consistently accounts for both the orbital dynamics
of matter and the deflection of light.
The ND-GR solutions considered here are obtained for spherical
and cylindrical geometries. Real galaxies have more
complicated gravitational structures, including bars,
spiral arms, warped discs, and non-axisymmetric matter
distributions. Extending the statistical geometry of
timelike hypersurfaces beyond spherical and cylindrical
symmetries would allow us to investigate how the
additional gravitational contribution depends on
the three-dimensional geometry of a galaxy.
The environmental tidal contribution included in
the spherical model is also phenomenological,
represented by a leading correction
$\Delta V_{\rm tide}^2=\alpha_{\rm tidal}r^2$.
A more direct calculation requires information about
the surrounding gravitational environment, including
the masses, distances, and spatial distributions
of neighbouring galaxies and groups.
Existing nearby-galaxy catalogues provide environmental
information and tidal indices that could be used
for this purpose \cite{Karachentsev2013Nearby}.
Such observations would help establish whether
the inferred tidal contributions are consistent
with the actual gravitational environments of
individual SPARC galaxies.

Another important aspect concerns the finite extent
of the galactic hypersurface region. The solutions
derived here describe the gravitational field within
a finite region, whose exterior continuation is
determined by matching the gravitational geometry
at a radius $R_{\rm out}$. In the present analysis,
we assume that the last observed rotation-curve
radius satisfies $R_{\rm last}\ll R_{\rm out}$,
so that the SPARC measurements probe the interior
solution. This approximation provides a successful
description of many observed rotation curves,
although the existing data do not independently
determine $R_{\rm out}$. More extended rotation
curves could probe the transition towards the
exterior gravitational field and thereby constrain
the matching radius. The physical significance of this matching radius
is investigated in our companion Milky Way study
\cite{KumarEnziBacon2026MW}, where the observed
decline of the outer rotation curve allows us to
constrain $R_{\rm out}$ and examine the transition
from the interior geometrical solution to a
Keplerian exterior.
Deep and spatially resolved
H\,{\sc i} observations would be particularly useful.
The forthcoming BIG-SPARC database, designed to
provide more uniformly analyzed rotation curves
and baryonic mass models for a much larger galaxy
sample, offers an important opportunity for
testing these predictions
\cite{Haubner2026BIGSPARC}.

The NFW profile used here provides a simplified
description of dark matter haloes and does not
explicitly include their evolution under baryonic
processes such as stellar feedback, supernovae,
active galactic nuclei, mergers, and gas accretion
\cite{PontzenGovernato2012,Schaye2015}.
More general halo profiles, including Einasto
and feedback-modified density distributions,
may provide improved descriptions of individual
galaxies \cite{Navarro2010,Katz2017}.
Other physically motivated alternatives include
self-interacting and superfluid dark matter.
In particular, superfluid dark matter has been
confronted with the rotation curves of the Milky Way
and SPARC galaxies
\cite{HossenfelderMistele2020,Mistele2022SFDM},
as well as strong and weak gravitational lensing
observations
\cite{HossenfelderMistele2019Lensing,Mistele2023Lensing}.
Similarly, the MOND prescription adopted here
does not include all possible dynamical effects,
particularly those associated with the external
gravitational field
\cite{FamaeyMcGaugh2012,Chae2020}.
Recent comparisons of different dark matter models
and MOND using SPARC rotation curves and weak
lensing observations have highlighted degeneracies
between their predictions, particularly when
accounting for uncertainties in galactic distances
and inclinations \cite{Smith2026DMMOND}.
Extending the Bayesian comparison of ND-GR to these
models, together with independent gravitational
lensing measurements, constitutes a natural next
step in testing the physical origin of the galactic
mass discrepancy.

The theoretical construction can also be developed
beyond the stationary weak-field approximation.
Previous investigations of relativistic galaxy
models have highlighted the importance of the
global gravitational geometry, regularity, and
the physical interpretation of circular motion
\cite{BalasinGrumiller2008,CostaNatario2024}.
For the present framework, a more complete treatment
would connect the finite-region variational
principle to the evolving geometry of galaxy
formation and determine the corresponding
hypersurface data through collapse and
virialization. Cosmological simulations,
which commonly employ periodic computational
domains \cite{Springel2005}, provide a
possible setting for investigating this connection.

Finally, the numerical evaluation of the ND-GR
solutions employs a relatively modest integration
resolution to analyse the full galaxy sample.
Preliminary tests for a subset of rotation curves
indicate that the numerical integration error in
the particular solution of \GRsph~ is below one
percent of the observational error bars.
For \GRcyl, the corresponding numerical error
is generally even smaller.
Higher-resolution convergence tests are needed
to quantify the numerical uncertainties in the
predicted rotation curves, inferred parameters,
and Bayesian evidences. Together with improved
observations, more general geometrical solutions,
and independent tests using gravitational lensing
and galaxy-cluster dynamics, these developments
will help establish the observational scope
of the non-Dirichlet variational principle of GR.

\section{Conclusions}

After the first successes of GR with Solar System tests
and gravitational lensing, galactic dynamics presented
a major challenge to our understanding of gravity,
particularly following Vera Rubin and Kent Ford's
observations of galactic rotation curves in 1968,
which revealed departures from the expected Keplerian
fall-off at large distances.
The galactic rotation curves and subsequent developments
in cosmology motivated the inclusion of dark sectors
on the right-hand side of the Einstein field equations.
Thus, cold dark matter (CDM) became an essential
component of the standard description of gravitational
dynamics on galactic and cosmological scales.
Another widely studied framework for explaining
rotation-curve observations was proposed by Mordehai
Milgrom in 1983: Modified Newtonian Dynamics (MOND),
which motivates a modification of gravitational dynamics
at low accelerations.

In this paper, we invoke a new aspect of GR that
brings additional geometrical contributions to the
gravitational dynamics of finite gravitational systems
such as galaxies through a non-Dirichlet variational
principle. The new gravitational source that accounts
for galactic rotation curves emerges from the statistical
geometry of finite timelike hypersurfaces coarse-grained
over galactic scales. This construction retains the
Einstein--Hilbert action while allowing variations of
the induced geometry of timelike hypersurfaces under
the condition $\delta(\sqrt{|h|}K)=0$.
As summarized in Table~\ref{tab:dirichlet_ndgr_comparison},
the distinction between standard GR with CDM and ND-GR
lies in the variational principle and the physical
origin of the additional gravitational source.
The same construction has also been developed in the
cosmological context, where the statistical geometry
of timelike hypersurfaces provides a pressureless
gravitational contribution that accounts for clustering
in the CMB angular power spectra \cite{Kumar2026}.

The dark matter paradigm describes the additional
gravitational field of galaxies through halo models,
the most widely studied being the spherically symmetric
Navarro--Frenk--White (NFW) profile inferred from
numerical simulations of dark matter clustering,
collapse and virialization.
We test the implications of non-Dirichlet GR for
galactic rotation curves against NFW halo models
with and without cosmologically motivated
stellar-to-halo mass ratio (SHMR) and
mass--concentration relations, as well as MOND.
Table~\ref{tab:galactic_model_comparison} summarizes
the physical distinctions between these descriptions.

In the context of ND-GR, the cosmological formation
of galaxies from overdensities that gradually decouple
from the Hubble expansion motivates the non-Dirichlet
variations and the statistical coarse-graining of
timelike hypersurfaces over galactic scales.
Without resorting to the details of nonlinear collapse,
which is beyond the scope of this paper, we obtain
formation-motivated estimates for the geometrical
parameters from turnaround conditions, Brown--York
quasilocal energy and characteristic galactic length scales.
The inferred ND-GR parameters of individual galaxies
may therefore provide information about their formation
and subsequent gravitational evolution.

We analyze a common sample of 143 SPARC galaxies
satisfying the posterior convergence criterion for
all six models, using the same observational baryonic
inputs to compute rotation curves in spherical ND-GR,
spherical ND-GR with environmental tidal effects,
and cylindrical ND-GR. We compare these predictions
with cosmologically constrained and unconstrained
NFW halo models and MOND through posterior-averaged
normalized $\chi^2$ statistics and Bayesian evidence.

As summarized in Table~\ref{tab:chi2_population_summary},
the cylindrical ND-GR model achieves a median
$\overline{\chi^2}\simeq1.03$, comparable to those
of \NFWSHMR~ ($1.24$) and \NFWfree~ ($1.01$),
and considerably smaller than that of MOND ($2.42$).
Considering the three ND-GR configurations collectively,
at least one geometrical solution achieves
$\overline{\chi^2}<2$ in 108 galaxies,
$\overline{\chi^2}<3$ in 121 galaxies ($84.6\%$),
and $\overline{\chi^2}<5$ in 132 galaxies ($92.3\%$). The comparison with the published DC14 and Einasto
halo fits in Table~\ref{tab:NDGR_DC14_Einasto}
further demonstrates that ND-GR achieves a goodness
of fit broadly comparable to that of more general
dark matter halo profiles. In particular, cylindrical
ND-GR achieves a smaller median goodness-of-fit
statistic than both DC14 and Einasto with
$\Lambda$CDM-motivated priors, while their
unconstrained counterparts yield smaller values.
A Bayesian comparison under a common statistical
framework would be an interesting extension of
the present analysis.

Remarkably, among the 108 galaxies satisfying
$\overline{\chi^2}<2$ for at least one ND-GR
configuration, ND-GR is preferred or statistically
competitive in Bayesian evidence with \NFWSHMR,
\NFWfree~ and MOND in 97, 98 and 75 galaxies,
respectively, corresponding to $89.8\%$, $90.7\%$
and $69.4\%$ of this subsample.
The Bayesian comparisons for different goodness-of-fit
thresholds are summarized in
Table~\ref{tab:evidence_chi2_population}, while
Table~\ref{tab:NDGR_internal_evidence} presents direct
pairwise comparisons of the individual ND-GR models
across the full galaxy sample.
The individual goodness-of-fit statistics and Bayesian
evidences are reported in Tables~\ref{tab:chi2_table}
and \ref{tab:evidences}, while
Figs.~\ref{fig:Chi2 fits histogram},
\ref{fig:evidences_histogram}, and
\ref{fig:evidence_scatter_comparison} illustrate
the population-level statistical comparisons.
Furthermore, for the 121 out of 143 galaxies
($84.6\%$) satisfying $\overline{\chi^2}<3$
for at least one ND-GR configuration, the cumulative
logarithmic Bayes factors favor both \GRtidal\
and \GRcyl\ over \NFWSHMR\ and MOND, reaching
values of order $10^2$--$10^3$
(Table~\ref{tab:evidences}).
The cumulative evidence preference for \NFWSHMR\
over the full sample is predominantly driven by a small
subset of galaxies, as discussed in
Appendix~\ref{app:overview_models}.

Furthermore, the ND-GR solutions reproduce diverse
rotation curves across all twelve morphological classes
present in SPARC (Fig.~\ref{fig:rotation_morphology})
and the broad behavior of the observed radial
acceleration relation (Fig.~\ref{fig:RAR}).
These results demonstrate that the statistical
geometry of finite timelike hypersurfaces provides
a quantitatively successful description of the
additional gravitational support observed across
a diverse population of galaxies. In our companion Milky Way study
\cite{KumarEnziBacon2026MW}, accounting for radial
observational correlations, we find comparable Bayesian
evidence for ND-GR and unconstrained Einasto haloes,
with a log Bayes factor of approximately $8.2$ favoring
ND-GR when the SHMR prior is imposed.
The finite-radius matching of the ND-GR solution
naturally accommodates the approximately Keplerian
decline inferred from Gaia observations.

These results open a new direction for understanding
galactic gravitational dynamics through the geometry
of General Relativity itself. The statistical performance of the cylindrical
ND-GR solution, together with the success of the
spherical configurations in individual galaxies,
highlights the physical importance of the spatial
geometry of the hypersurface ensemble.
In particular, the overall improvement in goodness
of fit obtained with cylindrical geometry is
consistent with the predominantly disc-dominated
nature of the SPARC galaxy population. Extending the calculation to more
general axisymmetric, ellipsoidal, and environmentally
perturbed geometries will help determine how the
additional gravitational contribution depends on
galaxy morphology, formation history, and local
environment. 
Further observational tests can be carried out with
the MIGHTEE-H\,{\sc i} and LADUMA surveys, which
provide resolved rotation curves and improved
baryonic mass distributions for galaxies extending
to $z\simeq0.09$
\cite{Ponomareva2026MIGHTEE,
Varasteanu2026MIGHTEELADUMA}.
These observations offer an opportunity to test further whether ND-GR can consistently reproduce the
radial acceleration relation and baryonic Tully--Fisher relation, including their observed
scatter and the effects of survey selection. Independent gravitational observables provide
essential tests of this interpretation. Gravitational
lensing probes the spacetime metric directly and
can establish whether the same geometrical contribution
accounts consistently for both the orbital dynamics
of matter and the deflection of light. The internal
dynamics of galaxy clusters, including X-ray and
Sunyaev--Zel'dovich measurements of the intracluster
gas, offer complementary tests of the gravitational
field on substantially larger scales. At cosmological scales, the statistical geometry of
timelike hypersurfaces provides a common geometrical
framework for investigating gravitational clustering
in the cosmic microwave background \cite{Kumar2026},
the growth of large-scale structure and the formation
of gravitationally bound systems.
An important aspect of this framework is that the
additional gravitational source on galactic and
cosmological scales originates from the same
non-Dirichlet variational principle of GR.

The broader significance of the present framework
will be determined by its ability to describe these
independent observations through a consistent
geometrical construction. Our analysis of galactic
rotation curves provides a concrete observational
motivation for pursuing this programme.
It opens the possibility that the gravitational
phenomena traditionally attributed to dark matter
may emerge from the statistical geometry of
spacetime itself, within the Einstein--Hilbert
formulation of General Relativity.

\label{sec:discussion}

\section*{Acknowledgements}
WJRE acknowledges the support by the Italian Ministry of University and Research (grant FIS2023-01611, CUP C53C25000300001). 
Numerical computations were done on the Sciama High Performance Compute
(HPC) cluster which is supported by the  Institute for Cosmology and Gravitation (ICG), the South East Physics Network (SEPNet) and the University of Portsmouth. 
For the purpose of open access, the authors have applied a Creative Commons Attribution (CC BY) licence to any Author Accepted Manuscript version arising.
We thank E. Gaztanaga, H. Desmond, O. Umeh for useful discussions and comments on the earlier versions of the manuscript. 

\section*{Data Availability}

Supporting research data are available on reasonable request from the corresponding author.

\bibliographystyle{utphys.bst}
\bibliography{references.bib}

\appendix

\section{Normal variations and the geometrical averaging map}
\label{app:boundary_to_bulk}

Section~\ref{sec:non_dirichlet_summary} defines the canonical momentum,
reference subtraction and effective field equations. We derive here the
normal-variation condition and the covariant map from individual worldtubes
to the geometrical source.

\subsection{Normal variation of the hypersurface geometry}

Choose Gaussian normal coordinates $\lambda$ near a timelike worldtube,
with the outward normal pointing towards increasing $\lambda$:
\begin{equation}
 ds^2=d\lambda^2+h_{ab}(\lambda,y)\,dy^a dy^b,
 \qquad K_{ab}=\tfrac12\partial_\lambda h_{ab}.
 \label{eq:gal_app_gaussian}
\end{equation}
At fixed embedding, define
$\chi=\delta\ln\sqrt{|h|}=\tfrac12h^{ab}\delta h_{ab}$.
Since $K=\partial_\lambda\ln\sqrt{|h|}$, we obtain
\begin{equation}
 \delta K=\partial_\lambda\chi
 =\frac12h^{ab}\partial_\lambda\delta h_{ab}
  -K^{ab}\delta h_{ab}.
 \label{eq:gal_app_deltaK}
\end{equation}
The non-Dirichlet condition in Eq.~\eqref{eq:intro_non_dirichlet} gives
\begin{equation}
 \left.(\partial_\lambda\chi+K\chi)\right|_\Sigma=0,
 \qquad
 \left.\frac12h^{ab}\partial_\lambda\delta h_{ab}\right|_\Sigma
 =\left.\left(K^{ab}-\frac12Kh^{ab}\right)
   \delta h_{ab}\right|_\Sigma.
 \label{eq:gal_app_normal_trace}
\end{equation}
Equivalently, since $\sqrt{|h|}K=\partial_\lambda\sqrt{|h|}$,
the non-Dirichlet condition imposed on neighboring
hypersurfaces gives
\begin{equation}
 \partial_\lambda\delta\sqrt{|h|}=0,
 \qquad
 \delta\sqrt{|h(\lambda,y)|}=F(y).
 \label{eq:gal_normal_transport}
\end{equation}
Thus, in Gaussian normal coordinates, the induced
volume-element variations of neighboring timelike
hypersurfaces are correlated along the normal direction.
Their canonical contributions are retained collectively
in the statistical coarse-graining described below.

\subsection{Spatial cuts, transport and area-to-volume averaging}
\label{sec:gal_app_spatial_cuts}

Choose the spatial hypersurfaces $\mathcal S_t$ associated with the
stationary galactic observers. A closed two-surface followed through time
sweeps out a timelike worldtube $\Sigma_\alpha$. To evaluate the
macroscopic field at a spacetime point $X=(t_X,\mathbf{x})$, we take the
spatial cut of each worldtube at the same time:
\begin{equation}
 S_\alpha(t_X)=\Sigma_\alpha\cap\mathcal S_{t_X}.
 \label{eq:gal_app_spatial_cut}
\end{equation}
For nested spherical worldtubes $r=R_\alpha$, the cuts are
concentric two-spheres. The field point $X$ is at a chosen galactocentric
radius $r_X$; $Y\in S_\alpha(t_X)$ ranges over the angular positions on
each sphere, while $\alpha$ selects the enclosing surface. Thus the
``common point'' $X$ is the evaluation point of the macroscopic
geometry. The average at $t_X$ is taken over these two-dimensional
cuts, rather than over the full time histories of the worldtubes.

The tensors $P_{ab}(Y)$ belong to different tangent spaces at the
surface points $Y$. We first convert their worldtube indices to
spacetime indices using
$e_{\rho'}{}^a=g_{\rho'\sigma'}e^{\sigma'}{}_b h^{ba}$ and then
parallel-transport them to the tangent space at $X$:
\begin{equation}
 \widetilde P_{\mu\nu}(X\leftarrow Y)
 =\mathcal G_\mu{}^{\rho'}(X,Y)
  \mathcal G_\nu{}^{\sigma'}(X,Y)
  e_{\rho'}{}^a(Y)e_{\sigma'}{}^b(Y)P_{ab}(Y).
 \label{eq:gal_app_transport}
\end{equation}
Here primed indices refer to $Y$ and unprimed indices to $X$.
The propagator $\mathcal G(X,Y)$ is specified along a spatial path on
$\mathcal S_{t_X}$, with the path prescription included in the averaging
construction. This transport permits a covariant sum of the canonical
data carried at different surface points.

The area-to-volume map of Eq.~\eqref{eq:gal_statistical_source} is
\begin{equation}
 \mathcal C_\ell[P]_{\mu\nu}(X)
 =\int d\mu_{\rm gal}(\alpha;X)
   \int_{S_\alpha(t_X)}dA_\alpha(Y)\,
   W_\ell(X,Y)\,\widetilde P_{\mu\nu}(X\leftarrow Y).
 \label{eq:gal_app_map}
\end{equation}
For a locally foliated family of timelike hypersurfaces,
the Gaussian normal volume element satisfies
$\sqrt{-g}\,d^4x=\sqrt{|h|}\,d^3y\,d\lambda$.
The collective reference-subtracted canonical variation
with statistical weight $w(\lambda)$ therefore becomes
\begin{align}
 \mathcal W_{\rm cg}[\delta g]
 &=\frac{1}{2\kappa}\int d\lambda\,w(\lambda)
   \int_{\Sigma_\lambda}d^3y\sqrt{|h|}\,
   P_{ab}\delta h^{ab}
 \nonumber\\
 &=\frac{1}{2\kappa}\int_M d^4x\sqrt{-g}\,
   w(\lambda)e_\mu{}^ae_\nu{}^bP_{ab}\delta g^{\mu\nu}.
 \label{eq:gal_surface_volume_variation}
\end{align}
Equation~\eqref{eq:gal_app_map} generalizes this
conversion through statistical weighting and tensor
transport. The effective conversion length is
defined by
\begin{equation}
 \frac{1}{\ell_{\rm cg}(X)}
 =\int d\mu_{\rm gal}(\alpha;X)
   \int_{S_\alpha(t_X)}dA_\alpha(Y)\,W_\ell(X,Y)
 \equiv\frac{A_{\rm eff}}{V_{\rm eff}}.
\end{equation}
For a volume-normalized kernel, $[W_\ell]=L^{-3}$,
giving $[\ell_{\rm cg}]=L$. The non-Dirichlet condition
retains the canonical variation, while the statistical
distribution of hypersurfaces determines its
area-to-volume normalization.

\subsection{Variational consistency and conservation}

An effective metric-action representation of the
collective geometrical variation requires the
functional integrability condition
\begin{equation}
 \frac{\delta[\sqrt{-g(x)}T^{\rm cg}_{\mu\nu}(x)]}
 {\delta g^{\rho\sigma}(y)}
 =
 \frac{\delta[\sqrt{-g(y)}T^{\rm cg}_{\rho\sigma}(y)]}
 {\delta g^{\mu\nu}(x)}.
 \label{eq:gal_app_integrability}
\end{equation}
The stationary radial equations employed in this work
admit explicit variational representations:
\begin{align}
 \mathcal I_{\rm sph}[Y]
 &=\int dr\left[
 \frac12(Y')^2+\frac{Y^2}{2r_{\rm cg}r}
 +\frac{V_{\rm bar}^2Y}{r_{\rm cg}}\right],\\
 \mathcal I_{\rm cyl}[U_{\rm cyl}]
 &=\int dR\left[
 \frac12(U_{\rm cyl}')^2
 +\frac{U_{\rm cyl}^2}{2L_{\rm ax}R}
 +\frac{V_{\rm bar}^2U_{\rm cyl}}{L_{\rm ax}R}\right].
\end{align}
Their stationary variations, with fixed endpoint data,
recover Eqs.~\eqref{eq:Y_master_comparison} and
\eqref{eq:cyl_model_main}, respectively. Both radial
operators are self-adjoint.
Furthermore, in the stationary weak-field sector,
$T^{{\rm cg}\,\mu}{}_\nu
=\operatorname{diag}(-\rho_{\rm cg},0,0,0)$,
with $\partial_t\rho_{\rm cg}=0$.
Since both $T^{\rm cg}_{\mu\nu}$ and the perturbed
connection are first order in the metric perturbations,
\begin{equation}
 \nabla_\mu T^{{\rm cg}\,\mu}{}_\nu
 =0+\mathcal O(\epsilon^2),
 \label{eq:gal_app_ward}
\end{equation}
where $\epsilon$ denotes the weak-field expansion
parameter. The geometrical source is therefore
conserved to the perturbative order considered here.

\section{Stationary hypersurface geometry and the radial averaging}
\label{app:weak_field_boundary}

This appendix supplies the extrinsic-curvature calculation underlying
Section~\ref{sec:weak_field_summary}, followed by the geometrical
conditions for the scalar radial sector and the leading environmental
term.  The weak-field potentials and Brown--York projections are
already defined in Eqs.~\eqref{eq:weak_metric_summary} and
\eqref{eq:BY_energy_pressure_summary}.

\subsection{Extrinsic curvature and the isometric reference}
For the worldtube $r=R$, the induced geometry, static observer and
outward normal, to first order in the potentials, are
\begin{equation}
 \begin{gathered}
 h_{ab}dy^ady^b=-(1+2\Phi)dt^2+(1-2\Psi)R^2d\Omega^2,\\
 u^\mu=(1-\Phi,0,0,0),\qquad n^\mu=(0,1+\Psi,0,0).
 \end{gathered}
 \label{eq:induced_B_appB}
\end{equation}
The radial and angular projections of the extrinsic curvature are
\begin{equation}
 K_\parallel\equiv K_{ab}u^au^b=-\Phi',\qquad
 K_\perp\equiv\tfrac12q^{AB}K_{AB}
 =\frac1R+\frac\Psi R-\Psi',\qquad K_{AB}=K_\perp q_{AB}.
 \label{eq:Kperp_appB}
\end{equation}
The spatial cut has areal radius $\mathcal R=R(1-\Psi)$.
Its flat isometric reference sphere has
$K_\perp^{\rm ref}=1/\mathcal R=1/R+\Psi/R$ and
$K_\parallel^{\rm ref}=0$.  Therefore the normal curvature differences
entering Eq.~\eqref{eq:gal_residual_momentum} are
\begin{equation}
 \Delta K_\parallel=-\Phi',\qquad \Delta K_\perp=-\Psi'.
 \label{eq:deltaK_appB}
\end{equation}
Since $h_{ab}=-u_au_b+q_{ab}$ and
$K=-K_\parallel+2K_\perp$, the canonical residual is
\begin{equation}
 P_{ab}=2\Delta K_\perp u_au_b
 +\bigl(\Delta K_\parallel-\Delta K_\perp\bigr)q_{ab}.
 \label{eq:Pi_decomp_appB}
\end{equation}
Its projections give the surface energy and tangential stress in
Eq.~\eqref{eq:BY_energy_pressure_summary}; the angular trace-free
component vanishes for each round cut.

\subsection{Spatial stress and the radial gravitational field}

We now clarify how the Brown--York stress of individual
spherical cuts contributes to the effective
energy--momentum tensor, and how the statistical
area-to-volume averaging leads to the radial
gravitational field equation.
The reference-subtracted canonical momentum in
Eq.~\eqref{eq:Pi_decomp_appB} contains a timelike
energy component and a stress acting along the two
tangential directions of each spherical cut.
In the three-dimensional spatial geometry, these
directions are specified by the projector
$q_{ij}=\gamma_{ij}-n_i n_j$, where $n_i$ is the
unit spatial normal.
Although the Brown--York tangential stress is
isotropic on each spherical cut, its contribution
to the three-dimensional spatial stress depends
on the orientation of the surface normal.
The statistical averaging over the hypersurface
ensemble must therefore account for the angular
distribution of these normals.
For the isotropically weighted family of spherical
cuts considered in Section~\ref{sec:weak_field_summary},
the angular average satisfies
\begin{equation}
 \left\langle
 p_{\rm BY}^{\rm ren}n_i n_j
 \right\rangle
 =\frac13
 \left\langle p_{\rm BY}^{\rm ren}\right\rangle
 \gamma_{ij},
 \qquad
 \left\langle\pi^{\rm extra}_{ij}\right\rangle^{\rm TF}=0.
 \label{eq:gal_isotropic_weight_B}
\end{equation}
The first relation follows because the Brown--York
pressure is constant over each spherical cut and
the angular distribution of its normals is isotropic.
The second condition specifies the scalar sector
in which tensor transport and coarse-graining
produce no additional trace-free spatial stress.
Consequently, the averaged tangential contribution
is proportional to $\gamma_{ij}$, with its isotropic
part equal to two-thirds of the averaged
Brown--York pressure. The effective anisotropic
stress therefore vanishes. The trace-free and
trace parts of the perturbed spatial Einstein
equations, Eqs.~\eqref{eq:gal_perturbed_ij_TF}
and \eqref{eq:gal_perturbed_ij_trace}, then
establish the vanishing gravitational slip and
pressure under the matching conditions adopted
in Section~\ref{sec:weak_field_summary}.
The resulting geometrical energy--momentum tensor
is given in Eq.~\eqref{eq:gal_effective_EMT}.

We next consider the effective energy density.
The Brown--York energy is initially associated
with the two-dimensional spatial cuts of the
timelike hypersurfaces. To obtain its contribution
to the macroscopic gravitational field, we combine
the energy carried by neighboring cuts using the
radial specialization of the covariant map
\eqref{eq:gal_app_map}.

For concentric spherical cuts, the geometrical
weight is determined by the change in their
surface area, $dA_{\rm nest}=8\pi r\,dr$.
This differs from the area element $dA$ appearing
in the Brown--York Hamiltonian energy
\eqref{eq:BY_energy_normal_derivative}, which
is integrated over a single cut.
Thus, the cumulative prescription
\eqref{eq:gal_cumulative_energy} incorporates
the contributions of successive cuts into
the scalar $\mathcal E(r)$. Substituting the
Brown--York energy density from
Eq.~\eqref{eq:BY_energy_pressure_summary},
with $\Phi=\Psi$, and differentiating the
cumulative relation gives
Eq.~\eqref{eq:boundary_flow_comparison}.
Thus, $\mathcal E(r)$ is determined by the
radial variation of the total gravitational
potential, including the baryonic contribution.

The characteristic length $r_{\rm cg}$
provides the surface-to-volume normalization,
converting the accumulated quasilocal energy
into the effective geometrical energy density
appearing in Eq.~\eqref{eq:gal_effective_EMT}.
The resulting source enters the modified
Poisson equation
\eqref{eq:boundary_poisson_comparison}.

Using the potential decomposition
\eqref{eq:Y_definition_comparison}, the
geometrical part of the Poisson equation
gives the intermediate relation
\begin{equation}
 Y'(r)
 =\frac{r^2\mathcal E(r)}{2r_{\rm cg}}
 =Y'(r_0)
 +\frac{1}{r_{\rm cg}}
 \int_{r_0}^{r}s\,\Phi_{\rm tot}'(s)\,ds.
 \label{eq:gal_Yprime_summary}
\end{equation}
Here $Y'(r_0)$ is determined by the
geometrical initial data at the reference
radius. The integral relates the accumulated
Brown--York energy to the total gravitational
field over the family of spherical cuts.
Differentiating this relation and using
$r\Phi_{\rm tot}'=V_{\rm bar}^2+Y/r$
recovers the radial equation
\eqref{eq:Y_master_comparison}.
The baryonic potential determines the source
of its particular solution, while the
homogeneous solutions contain the additional
geometrical data of the finite galactic region.

\subsection{Environmental tidal field}
In a freely falling frame centered on the galaxy, expand the slowly
varying external potential as
\begin{equation}
 \Phi_{\rm ext}(\mathbf x)=\Phi_0+a_ix^i
 +\tfrac12 E_{ij}x^ix^j+O(|\mathbf x|^3),\qquad
 E_{ij}=\left.\partial_i\partial_j\Phi_{\rm ext}\right|_{\mathbf0}.
 \label{eq:gal_tidal_tensor}
\end{equation}
A constant changes the potential zero, while the linear term is
removed by the freely falling frame.  Azimuthal averaging in the
stellar disc then gives
\begin{equation}
 \Delta V_{\rm tide}^2(r)=\alpha_{\rm tidal}r^2,\qquad
 \alpha_{\rm tidal}=\tfrac12(E_{xx}+E_{yy}).
 \label{eq:tide_monopole}
\end{equation}
The signed tidal contribution is added to the circular-speed
prediction \eqref{eq:gr_rotation_curve_comparison} when the galactic
environment is included in the fit.

\section{Formation-time matching and the exterior geometry}
\label{app:finite_radius_matching}

In Section~\ref{sec:matter_horizon_interpretation} we introduced the
Brown--York Hamiltonian energy and its role in selecting the
homogeneous galactic modes.  This appendix gives the spherical
collapse calculation, finite-radius mode matching, amplitude
normalization, and exterior completion.

\subsection{Spherical energy and the turnaround fraction}
Write a spherical metric as
$ds^2=\gamma_{AB}(x)dx^Adx^B+R^2(x)d\Omega^2$, where $R(x)$ is
the areal radius. The Misner--Sharp mass is
\begin{equation}
 M_{\rm MS}=\frac{R}{2G}
    \bigl[1-\nabla_\mu R\nabla^\mu R\bigr].
 \label{eq:MS_mass_formation}
\end{equation}
For a round spatial cut on the areal-radius-adapted foliation, where
the unit radial normal is parallel to $\nabla_\mu R$, its mean
curvature is $k=2\sqrt{1-2GM_{\rm MS}/R}/R$.  The reference value
$k_0=2/R$ establishes Eq.~\eqref{eq:BY_energy_compactness} from the
Hamiltonian definition \eqref{eq:BY_energy_normal_derivative}.
The foliation specifies the observers measuring this quasilocal
energy during the formation epoch.

For the homogeneous dust overdensity, the closed-FLRW parametric
solution is
\begin{equation}
 a_-(\eta)=A(1-\cos\eta),\qquad
 \tau(\eta)=A(\eta-\sin\eta).
 \label{eq:closed_parametric}
\end{equation}
Turnaround occurs at $\eta=\pi$, with $a_{\rm ta}=2A$ and
$\tau_{\rm ta}=\pi A$.  The interior Friedmann equation and the
Einstein--de Sitter background give
\begin{equation}
 \rho_{\rm in,ta}=\frac{3}{32\pi GA^2},\qquad
 \rho_{\rm bg,ta}=\frac{1}{6\pi^3GA^2}.
 \label{eq:turnaround_densities_C}
\end{equation}
The ratio reproduces $\Delta_{\rm ta}$ in
Eq.~\eqref{eq:turnaround_memory_comparison}.  For equal areal
radius, the quadratic term of Eq.~\eqref{eq:BY_energy_compactness}
scales as $M_{\rm MS}^2$, and hence gives the fraction
$\mathcal F_{\rm ta}$ of Eq.~\eqref{eq:turnaround_memory_comparison}.
For a spherical formation domain the mean chord length
$\ell_\Sigma=4V/A=4R_\Sigma/3$.  The adopted transfer prescription
weights its surface-to-volume conversion by the nonlinear fraction,
$1/r_{\rm cg}=\mathcal F_{\rm ta}/\ell_\Sigma$, reproducing the
length relation in Eq.~\eqref{eq:rstar_q_comparison}.

\subsection{Finite-radius determination of the Bessel mixture}
For a spatially flat exterior FLRW metric, the areal-radius variable
$R=a(t)\chi$ gives the exact coordinate form
\begin{equation}
 ds^2=-(1-H^2R^2)dt^2-2HR\,dt\,dR+dR^2+R^2d\Omega^2.
 \label{eq:flrw_physical_radius_formation}
\end{equation}
At the turnaround instant the outer matter sphere is stationary in
areal radius, although $H_{\rm ta}\ne0$ outside it.  Its induced lapse
then contains $1-H_{\rm ta}^2R_\Sigma^2$.  With a common time
normalization along a family of neighbouring formation surfaces,
the formation scalar has $\Phi_{\rm form}(R)=-H_{\rm ta}^2R^2/2$,
and therefore $Y_{\rm form}=R^2\Phi_{\rm form}'\propto R^3$.
This establishes the radial datum chosen in
Eq.~\eqref{eq:turnaround_slope_3}.

Using the two homogeneous modes in
Eq.~\eqref{eq:bessel_modes_comparison}, the finite-radius slope
condition determines
\begin{equation}
 q=
 \left.\frac{Rg_1'-3g_1}{3g_2-Rg_2'}\right|_{R=R_\Sigma}.
 \label{eq:q_exact_BY}
\end{equation}
At $z\equiv R_\Sigma/r_{\rm cg}\ll1$,
$g_1=2z+O(z^2)$ and $g_2=1+O(z\log z)$, giving
$q\simeq-4z/3$, as already quoted in
Eq.~\eqref{eq:rstar_q_comparison}.  For
$z=\tfrac34\Delta_{\rm ta}^{-2}\simeq0.02433$,
the finite-radius equation yields $q\simeq-0.03497$.

\subsection{Amplitude from the nonlinear quasilocal energy}
\label{subsec:Cgal-turnaround}
Let $M_{b,L}$ be the baryonic mass of the proto-galactic formation
region. For a homogeneous spherical interior,
$M_{\rm MS}(R)=M_{b,L}(R/R_\Sigma)^3$.  The quadratic part of
Eq.~\eqref{eq:BY_energy_compactness} has surface energy density
\begin{equation}
 \Sigma_{\rm BY}^{(2)}(R)
 =\frac{E_{\rm BY}^{(2)}(R)}{4\pi R^2}
 =\frac{GM_{b,L}^2}{8\pi R_\Sigma^6}R^3.
 \label{eq:Cgal_surface_density_profile}
\end{equation}
Using the radial cut weight specified in
Eq.~\eqref{eq:gal_cumulative_energy}, and the factor of $1/2$
in its normalization, the corresponding formation scalar is
\begin{equation}
 \mathcal E_{\rm ta}^{(2)}(R_\Sigma)
 =\frac{G^2M_{b,L}^2}{5R_\Sigma^3}.
 \label{eq:Cgal_E_response}
\end{equation}
From Eq.~\eqref{eq:gal_Yprime_summary}, the homogeneous
stationary scalar is
$\mathcal E_h(r)=2r_{\rm cg}C_{\rm sph}h_q'(r)/r^2$.
Identifying this scalar with
$\mathcal E_{\rm ta}^{(2)}$ at $R_\Sigma$ gives the
fiducial amplitude $C_{\rm sph}^{\rm BY}$ defined in
Eq.~\eqref{eq:Cgal_BY_transfer}.  This is the amplitude part
of the formation-to-stationary matching prescription.

The Bessel derivative identities imply
\begin{equation}
 h_q'(r)=\frac{2}{r_{\rm cg}}
 \left[I_0(x)-qK_0(x)\right],\qquad
 x=2\sqrt{\frac{r}{r_{\rm cg}}}.
 \label{eq:Cgal_hprime}
\end{equation}
At $q=-\Delta_{\rm ta}^{-2}$ one obtains
$h_q(R_\Sigma)\simeq0.01968$ and
$R_\Sigma h_q'(R_\Sigma)/h_q(R_\Sigma)\simeq2.641$.
Restoring $c$ and astronomical units, the fiducial amplitude is
\begin{equation}
 C_{\rm sph}^{\rm BY}\simeq
 3.96\times10^{-6}
 \left(\frac{M_{b,L}}{10^8M_\odot}\right)^2
 \left(\frac{\mathrm{kpc}}{r_{\rm cg}}\right)
 \mathrm{kpc}\,(\mathrm{km\,s^{-1}})^2.
 \label{eq:Cgal_numerical_revised}
\end{equation}
The dimensionless transfer factor $\xi$ in
Eq.~\eqref{eq:Cgal_BY_transfer} allows the amplitude to change
through collapse and virialization.  The proposed theory-centred
range from the source manuscript is
$\log_{10}\xi\sim\mathcal U(-1,1)$; its use in the SPARC likelihood
requires a matching choice of amplitude prior in the data analysis.

\subsection{Finite-radius continuation to the exterior}
The stationary Bessel functions describe the interior of a finite
hypersurface family. The $I_1$ branch grows as
$xI_1(x)\sim\sqrt{x/(2\pi)}e^x$ for $x\gg1$; at an outer
radius $R_{\rm out}$ the interior solution is joined to the
appropriate exterior geometry. For an isolated, approximately
spherical system whose sources have become negligible, the
weak-field exterior is
$\Phi_{\rm out}(r)=-GM_{\rm ext}/r+C$.
A junction without an additional surface layer has continuous
induced metric and extrinsic curvature, giving
$[\Phi]_{\rm out}=[\Phi']_{\rm out}=0$.
The derivative condition fixes the exterior gravitational mass,
\begin{equation}
 GM_{\rm ext}=R_{\rm out}V_{\rm bar}^2(R_{\rm out})
 +Y_p(R_{\rm out})+C_{\rm sph}
  \bigl[g_1(R_{\rm out})+qg_2(R_{\rm out})\bigr].
 \label{eq:Bessel_mass_appC}
\end{equation}
Outside the matching surface, the circular speed follows the
Keplerian continuation
\begin{equation}
 V_{\rm out}^2(r)=\frac{GM_{\rm ext}}r
 =V_{\rm in}^2(R_{\rm out})\frac{R_{\rm out}}r,
 \qquad r\geq R_{\rm out}.
 \label{eq:matched_kepler_tail_appC}
\end{equation}
The matching fixes $M_{\rm ext}$ and the potential's additive
constant for a specified $R_{\rm out}$.  The finite-domain radius
is global geometrical data; the observed SPARC curves are treated
within the domain $R_{\rm last}<R_{\rm out}$.  For a non-isolated
galaxy, the exterior geometry also contains environmental
multipoles, whose leading contribution to the disc rotation curve
was calculated in Appendix~\ref{app:weak_field_boundary}.
\clearpage

\section{Model overview, Goodness of fit, Model preference,
and large $\hat R$ statistics}
\label{app:overview_models}

In this appendix, we provide an overview of all ND-GR models in Figure \ref{fig:all_models_overview}. The posterior $\chi^2$ values and Bayesian evidences are summarized in Tables \ref{tab:chi2_table} and \ref{tab:evidences}, respectively. 

\noindent
\begin{minipage}[t]{\textwidth}
    \centering
    \captionsetup{type=figure}
    \includegraphics[
        width=\linewidth,
        height=0.80\textheight,
        keepaspectratio
    ]{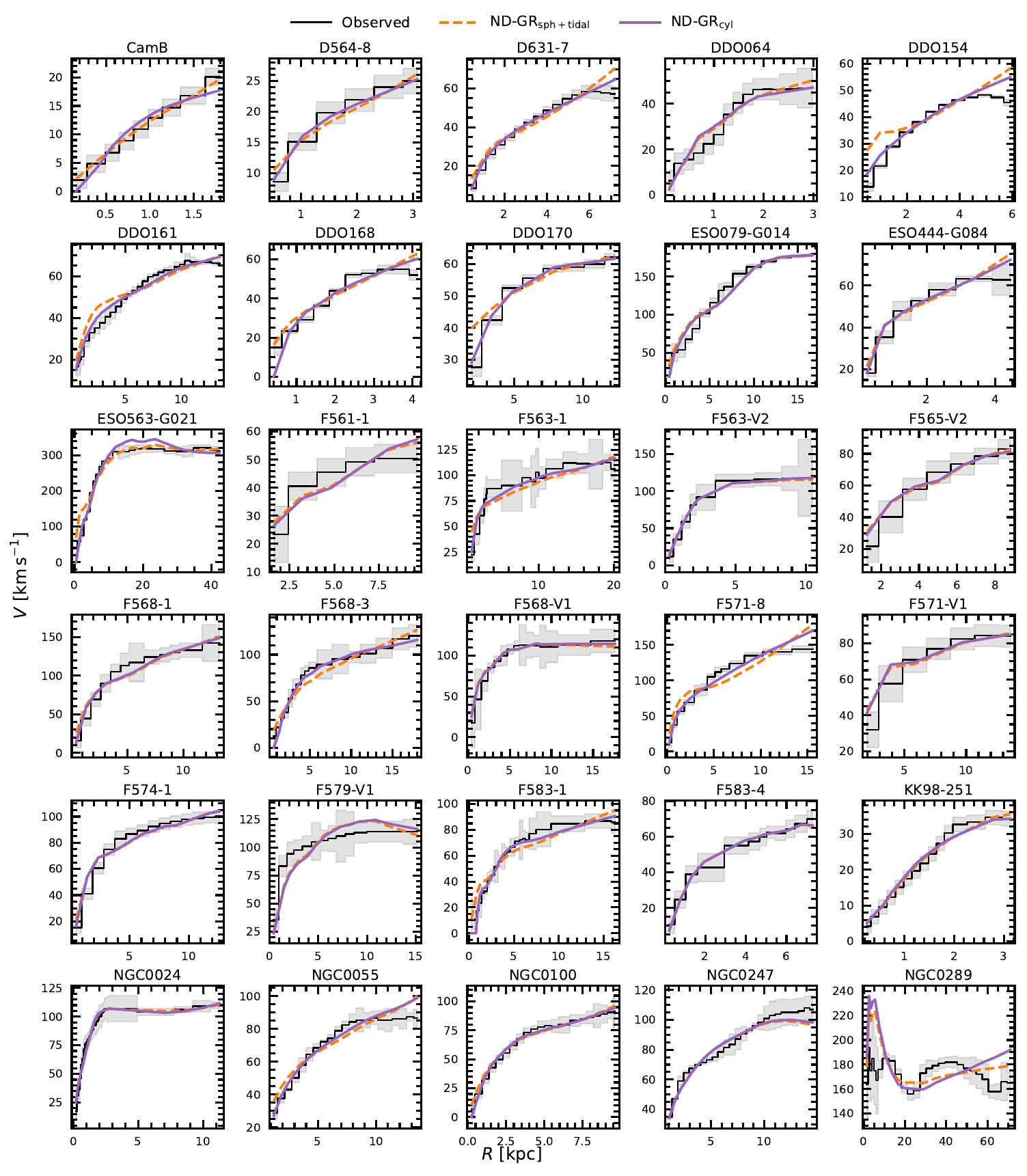}
    \caption{
    Comparison of the observed rotation curves of the 143 SPARC
    galaxies satisfying our posterior convergence criterion with
    the posterior-averaged predictions of \GRtidal~(orange dashed)
    and \GRcyl~(purple solid).
    The black stepped lines represent the observed rotation
    velocities, with grey shaded regions indicating their
    $1\sigma$ observational uncertainties.
    }
    \label{fig:all_models_overview}
\end{minipage}
\par

\centering
\addtocounter{figure}{-1}
\begin{minipage}[t]{\textwidth}
    \captionsetup{type=figure}
    \centering
    \includegraphics[width=\textwidth]{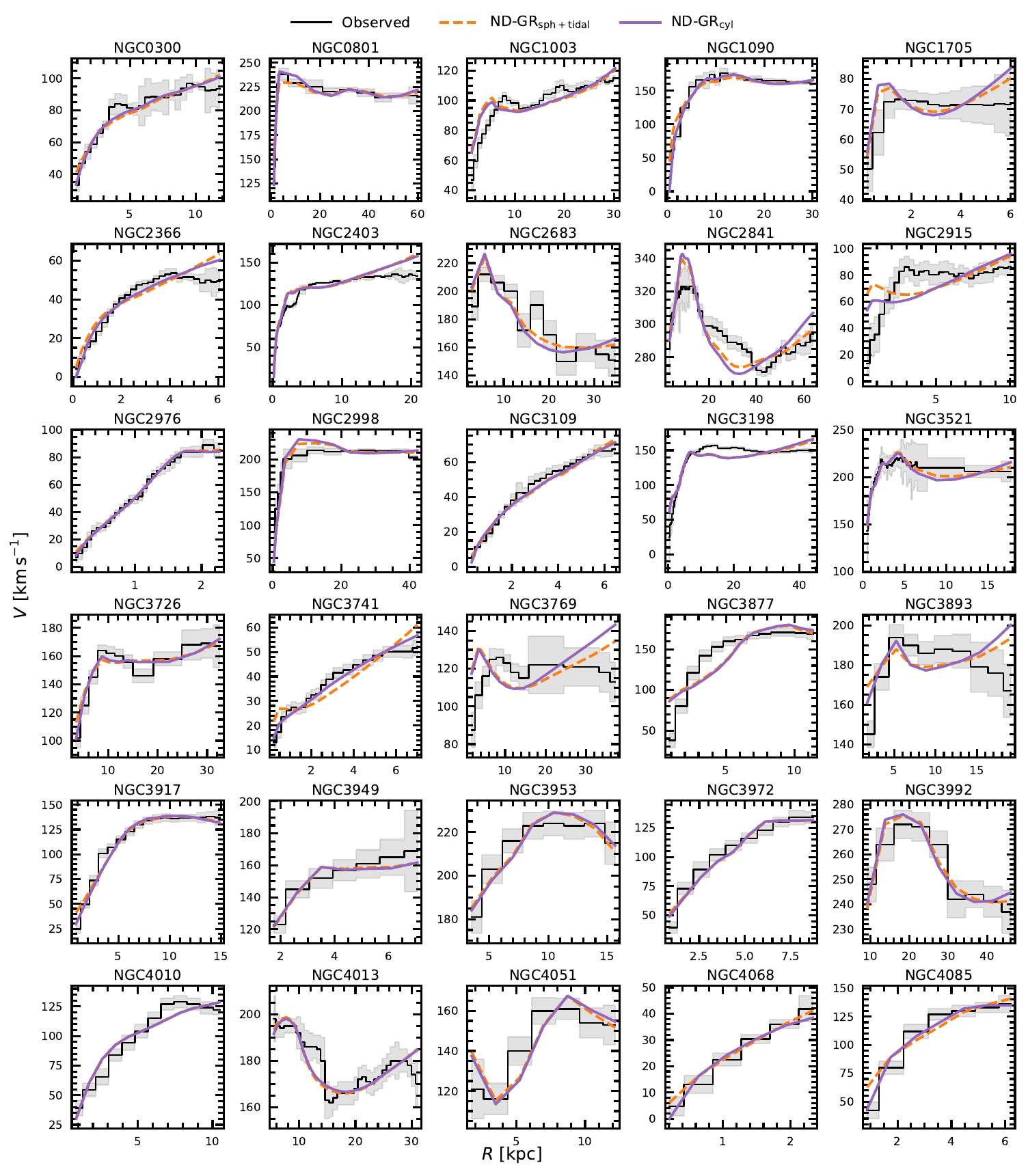}
  \caption{
Comparison of the observed rotation curves of the 143 SPARC
galaxies satisfying our posterior convergence criterion with
the posterior-averaged predictions of \GRtidal~(orange dashed)
and \GRcyl~(purple solid).
The black stepped lines represent the observed rotation
velocities, with grey shaded regions indicating their
$1\sigma$ observational uncertainties.
}
    \captionsetup{list=false}
  
\end{minipage}

\centering
\addtocounter{figure}{-1}
\begin{minipage}[t]{\textwidth}
    \captionsetup{type=figure}
    \centering
    \includegraphics[width=\textwidth]{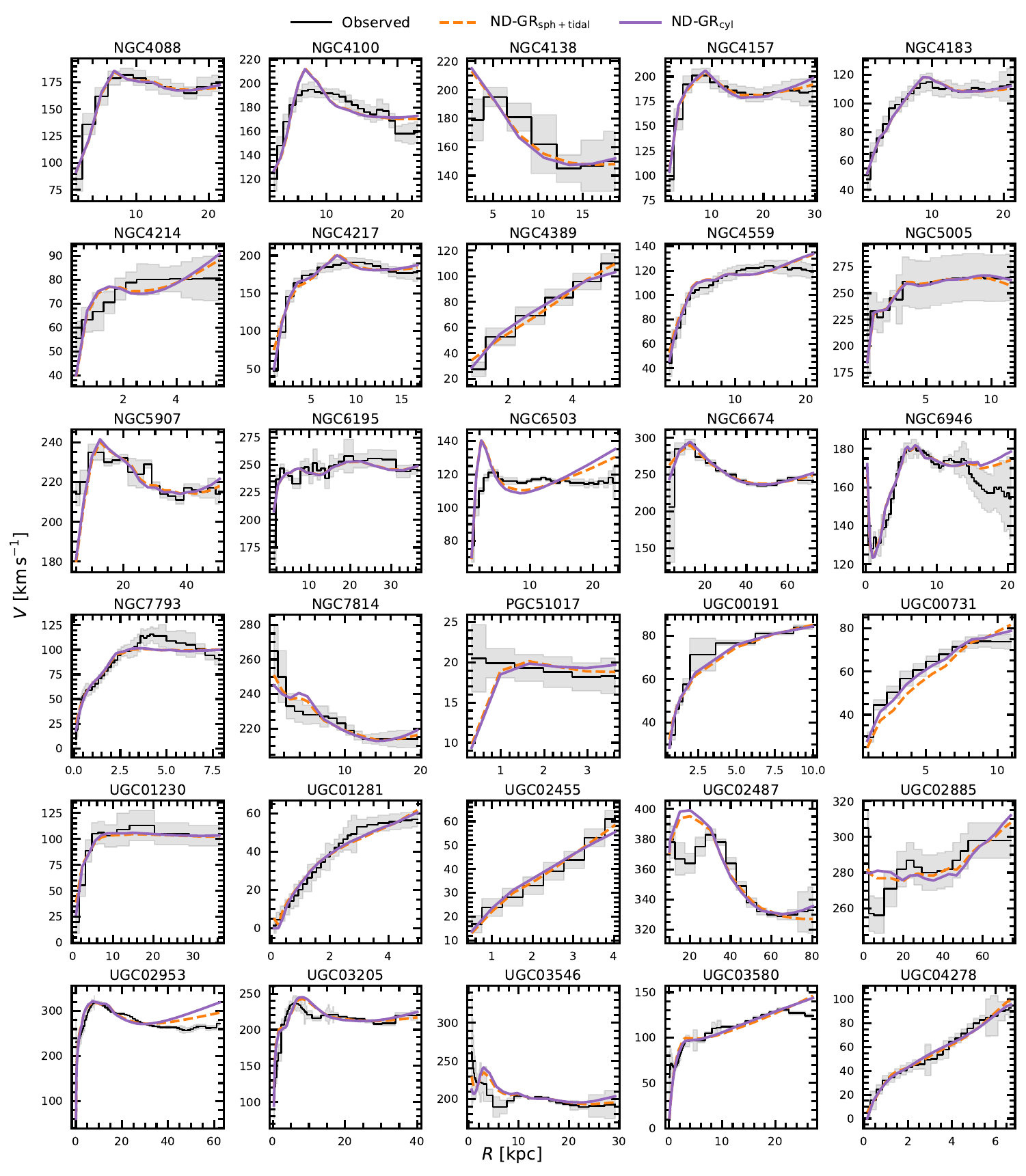}
    \captionsetup{list=false}
\caption{
Comparison of the observed rotation curves of the 143 SPARC
galaxies satisfying our posterior convergence criterion with
the posterior-averaged predictions of \GRtidal~(orange dashed)
and \GRcyl~(purple solid).
The black stepped lines represent the observed rotation
velocities, with grey shaded regions indicating their
$1\sigma$ observational uncertainties.
}
\end{minipage}

\centering
\addtocounter{figure}{-1}
\begin{minipage}[t]{\textwidth}
    \captionsetup{type=figure}
    \centering
    \includegraphics[width=\textwidth]{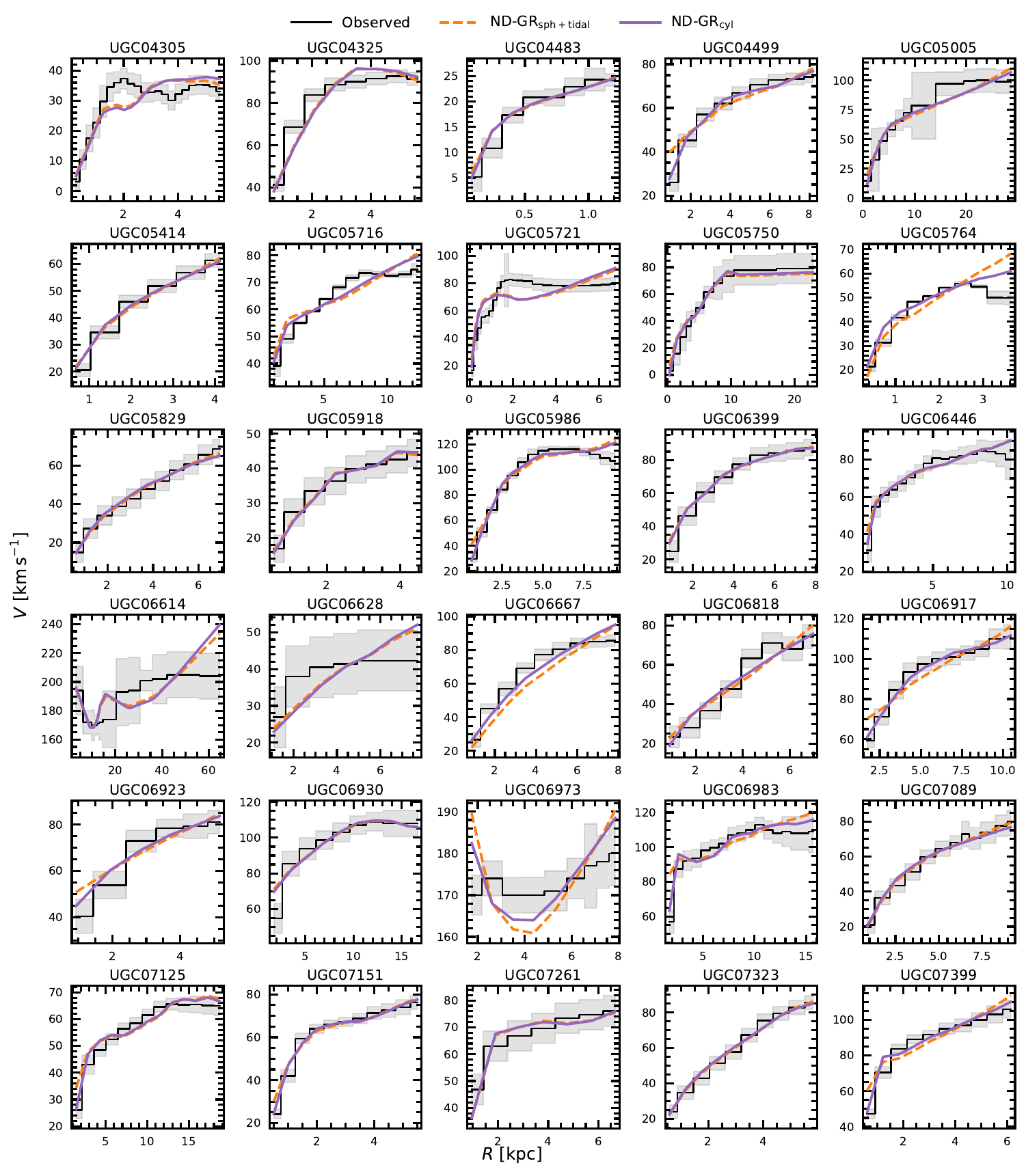}
    \captionsetup{list=false}
 \caption{
Comparison of the observed rotation curves of the 143 SPARC
galaxies satisfying our posterior convergence criterion with
the posterior-averaged predictions of \GRtidal~(orange dashed)
and \GRcyl~(purple solid).
The black stepped lines represent the observed rotation
velocities, with grey shaded regions indicating their
$1\sigma$ observational uncertainties.
}
\end{minipage}

\centering
\addtocounter{figure}{-1}
\begin{minipage}[t]{\textwidth}
    \captionsetup{type=figure}
    \centering
    \includegraphics[width=\textwidth]{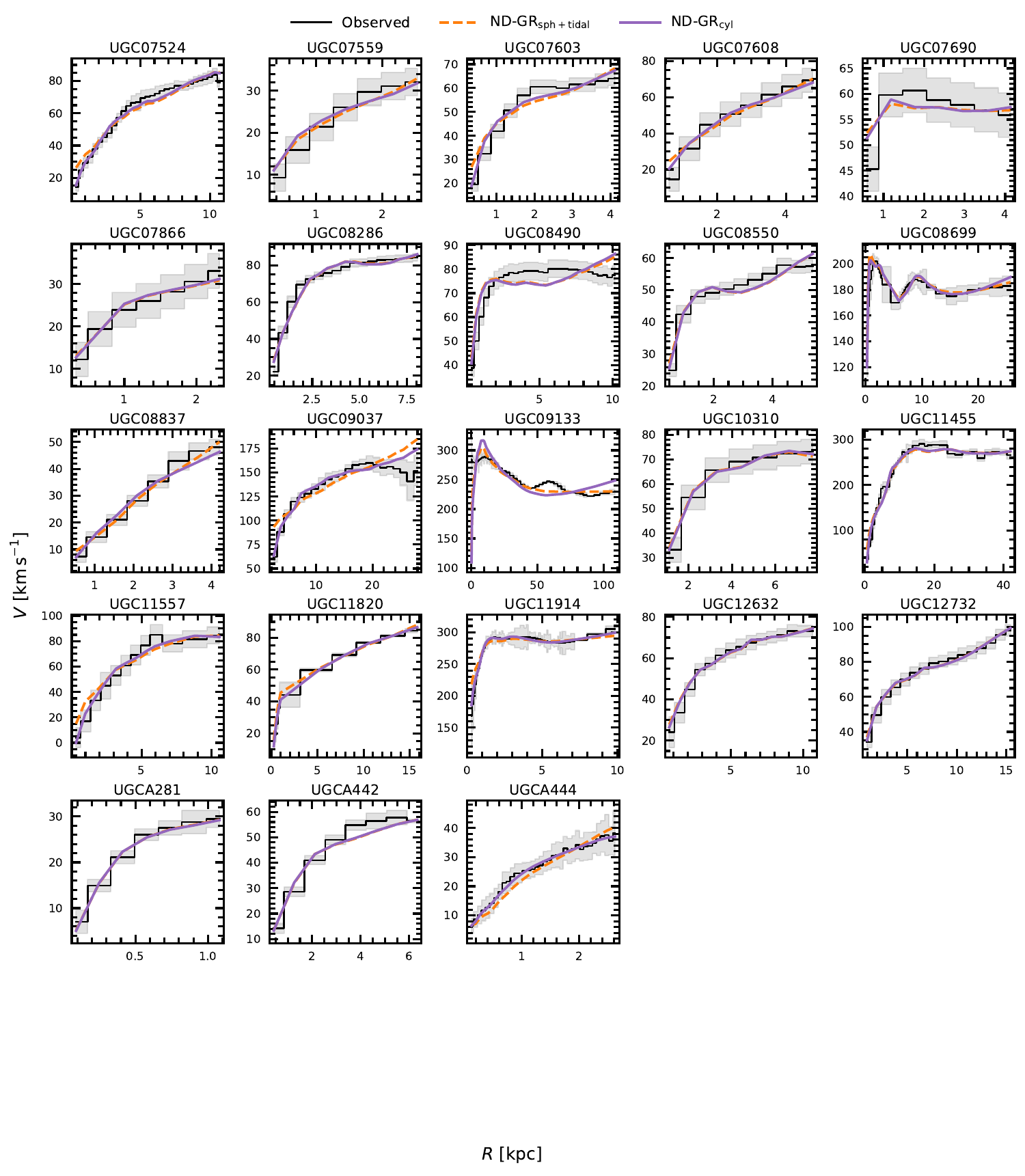}
    \captionsetup{list=false}
   \caption{
Comparison of the observed rotation curves of the 143 SPARC
galaxies satisfying our posterior convergence criterion with
the posterior-averaged predictions of \GRtidal~(orange dashed)
and \GRcyl~(purple solid).
The black stepped lines represent the observed rotation
velocities, with grey shaded regions indicating their
$1\sigma$ observational uncertainties.
}
\end{minipage}

\newpage

\centering


\begin{minipage}[t]{\textwidth}
    \captionsetup{type=table}
    \centering
    \includegraphics[width=0.95\textwidth]{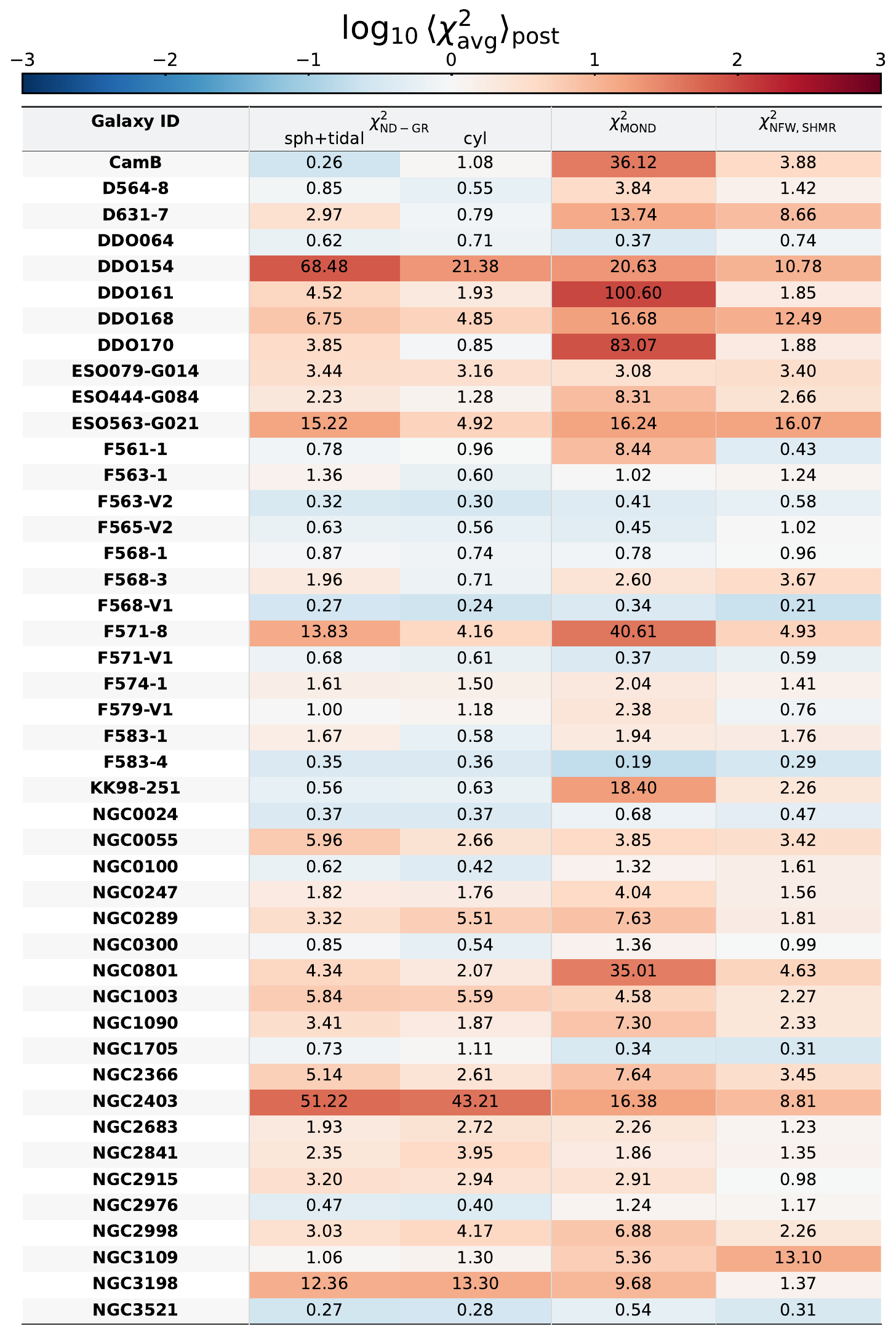}
   \caption{
Goodness-of-fit statistics for the 143 SPARC galaxies satisfying
our posterior convergence criterion, comparing \GRtidal,
\GRcyl, MOND and \NFWSHMR.
The numerical entries report the posterior-averaged normalized
chi-squared statistic $\langle\chi^2_{\rm avg}\rangle_{\rm post}$,
defined in Eq.~\eqref{eq:chi2_posterior_mean}, whereas the
colour coding follows its logarithm,
$\log_{10}\langle\chi^2_{\rm avg}\rangle_{\rm post}$.
Blue and red indicate values below and above unity,
respectively, with white corresponding to unity.
The final row reports the median across the 143 galaxy sample.
}
    \captionsetup{list=false}
    \label{tab:chi2_table}
\end{minipage}

\centering
\addtocounter{table}{-1}
\begin{minipage}[t]{\textwidth}
    \captionsetup{type=table}
    \centering
    \includegraphics[width=0.95\textwidth]{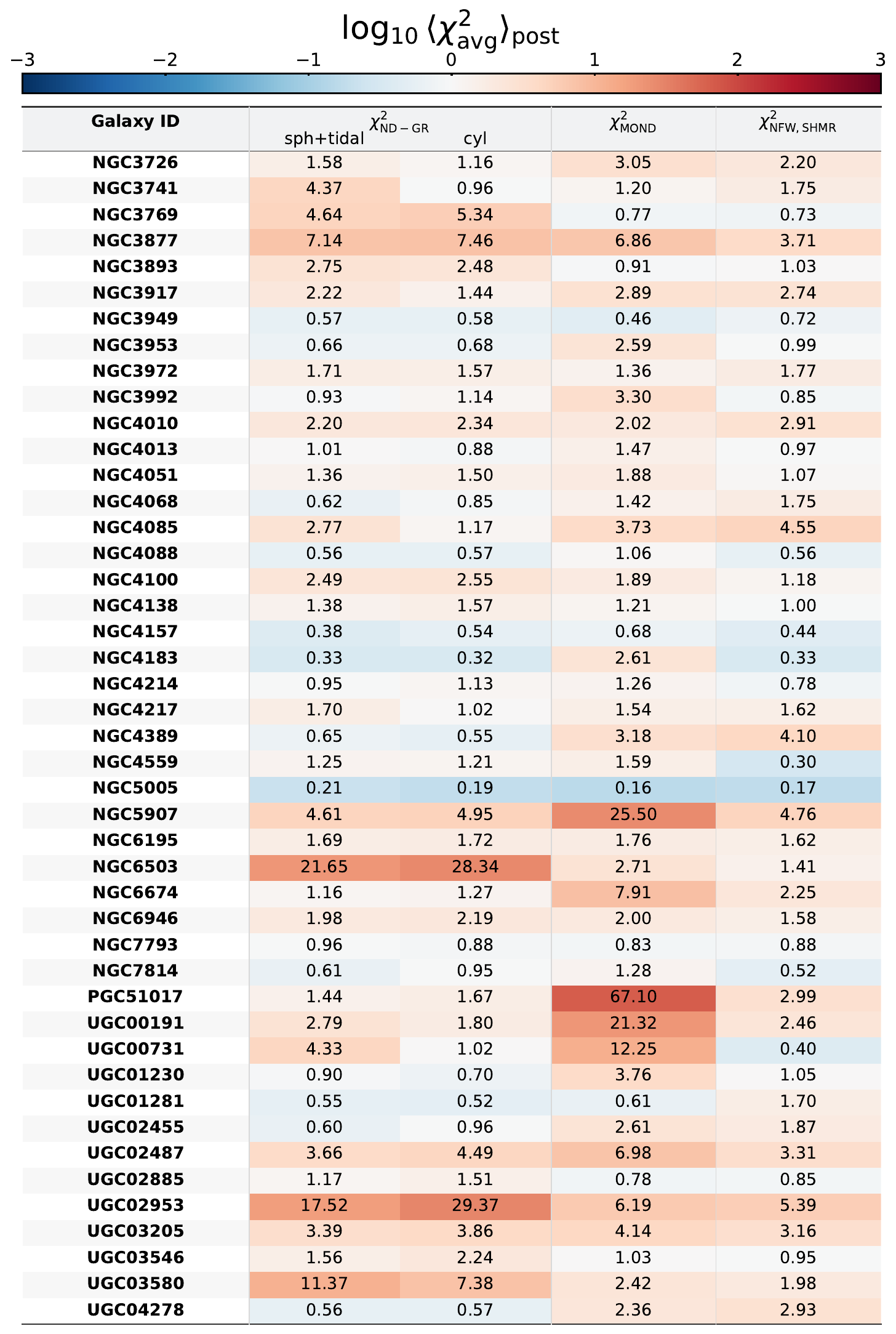}
\caption{
Goodness-of-fit statistics for the 143 SPARC galaxies satisfying
our posterior convergence criterion, comparing \GRtidal,
\GRcyl, MOND and \NFWSHMR.
The numerical entries report the posterior-averaged normalized
chi-squared statistic $\langle\chi^2_{\rm avg}\rangle_{\rm post}$,
defined in Eq.~\eqref{eq:chi2_posterior_mean}, whereas the
colour coding follows its logarithm,
$\log_{10}\langle\chi^2_{\rm avg}\rangle_{\rm post}$.
Blue and red indicate values below and above unity,
respectively, with white corresponding to unity.
The final row reports the median across the 143 galaxy sample.
}
    \captionsetup{list=false}
  
\end{minipage}

\centering
\addtocounter{table}{-1}
\begin{minipage}[t]{\textwidth}
    \captionsetup{type=table}
    \centering
    \includegraphics[width=0.95\textwidth]{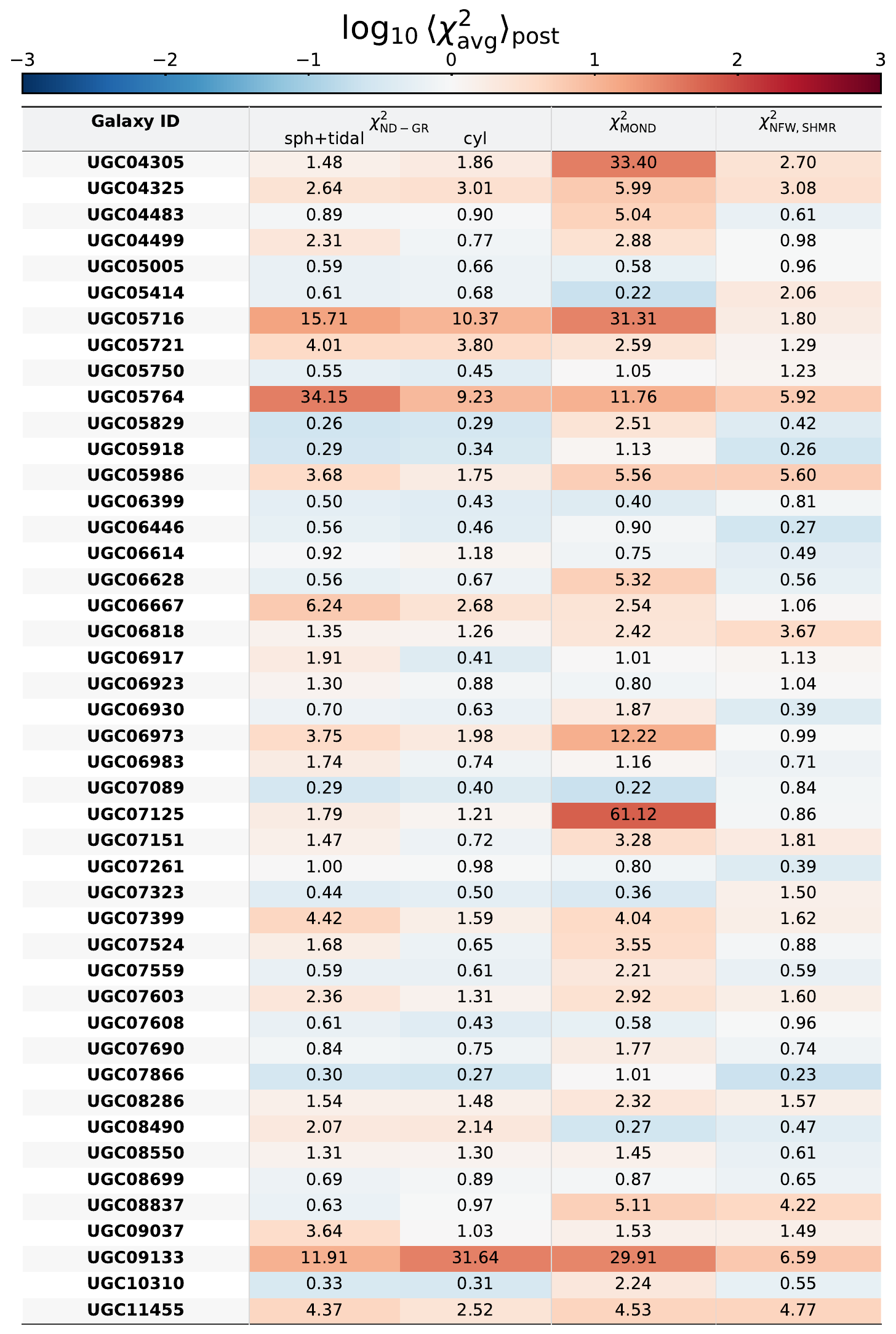}
    \captionsetup{list=false}
\caption{
Goodness-of-fit statistics for the 143 SPARC galaxies satisfying
our posterior convergence criterion, comparing \GRtidal,
\GRcyl, MOND and \NFWSHMR.
The numerical entries report the posterior-averaged normalized
chi-squared statistic $\langle\chi^2_{\rm avg}\rangle_{\rm post}$,
defined in Eq.~\eqref{eq:chi2_posterior_mean}, whereas the
colour coding follows its logarithm,
$\log_{10}\langle\chi^2_{\rm avg}\rangle_{\rm post}$.
Blue and red indicate values below and above unity,
respectively, with white corresponding to unity.
The final row reports the median across the 143 galaxy sample.
}
 
\end{minipage}

\centering
\addtocounter{table}{-1}
\begin{minipage}[t]{\textwidth}
    \captionsetup{type=table}
    \centering
    \includegraphics[width=0.95\textwidth]{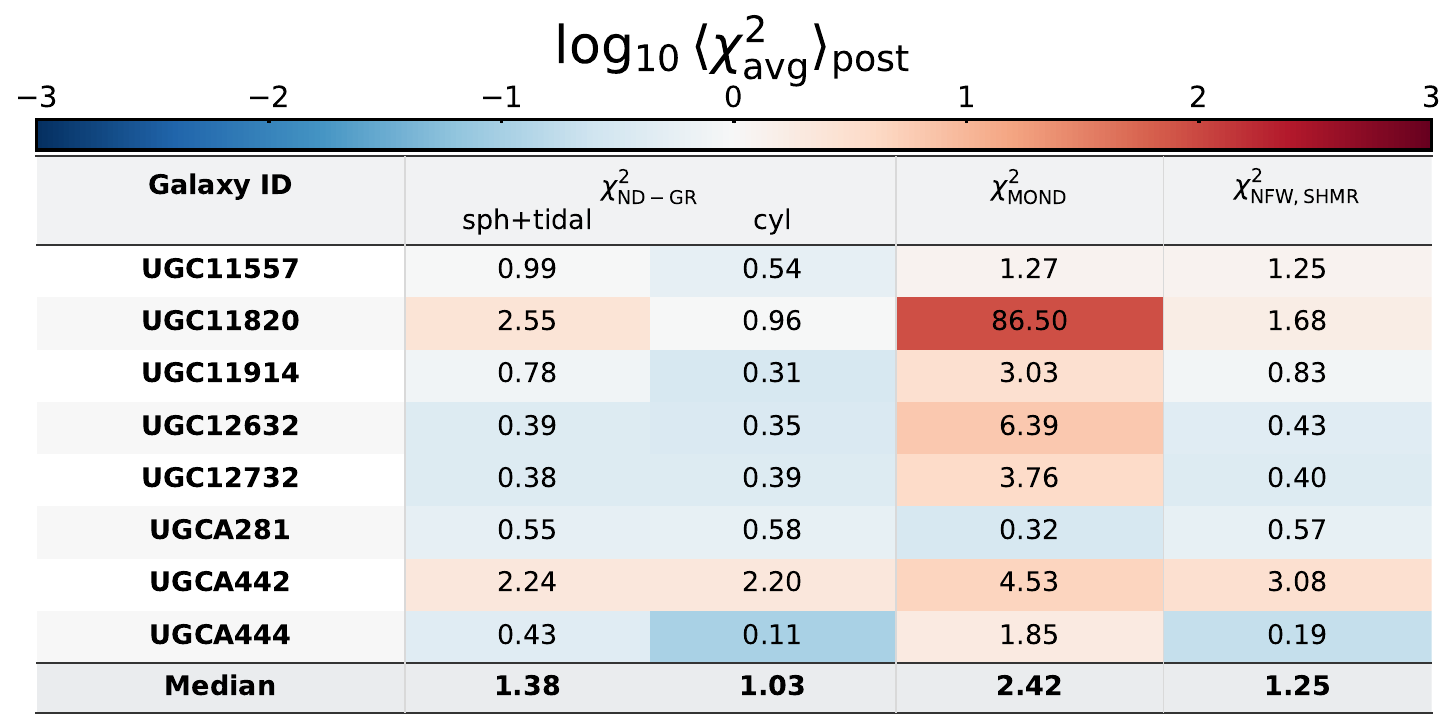}
    \captionsetup{list=false}
\caption{
Goodness-of-fit statistics for the 143 SPARC galaxies satisfying
our posterior convergence criterion, comparing \GRtidal,
\GRcyl, MOND and \NFWSHMR.
The numerical entries report the posterior-averaged normalized
chi-squared statistic $\langle\chi^2_{\rm avg}\rangle_{\rm post}$,
defined in Eq.~\eqref{eq:chi2_posterior_mean}, whereas the
colour coding follows its logarithm,
$\log_{10}\langle\chi^2_{\rm avg}\rangle_{\rm post}$.
Blue and red indicate values below and above unity,
respectively, with white corresponding to unity.
The final row reports the median across the 143 galaxy sample.
}

\end{minipage}


\centering

\begin{minipage}[t]{\textwidth}
    \captionsetup{type=table}
    \centering
    \includegraphics[width=1.0\textwidth]{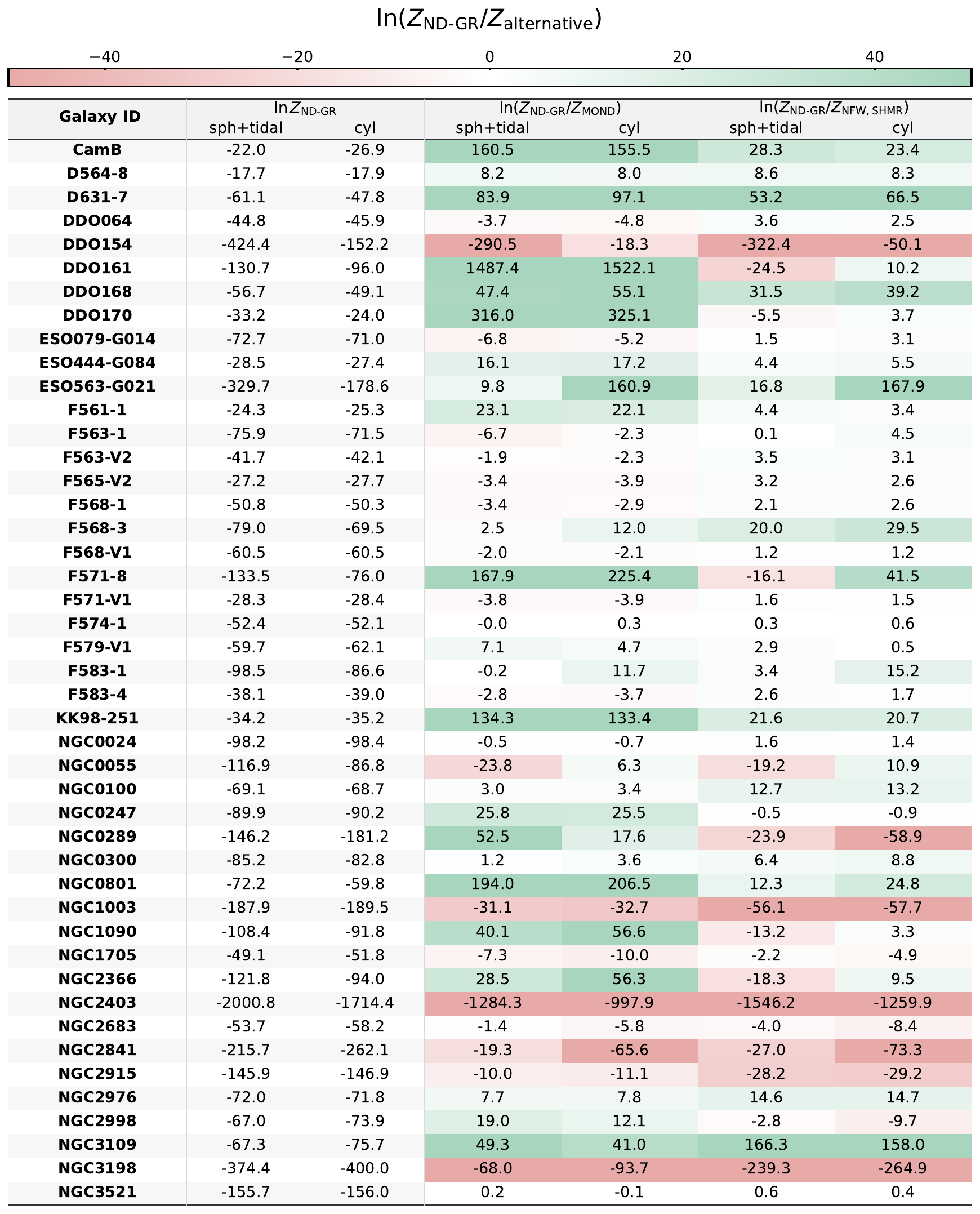}
\caption{
Logarithmic Bayesian evidences and Bayes factors for the
143 SPARC galaxies satisfying the convergence criterion.
Green favours ND-GR, while red favours MOND or \NFWSHMR.
The final row gives the number of galaxies favouring
each ND-GR model.
}
    \captionsetup{list=false}
    \label{tab:evidences}
\end{minipage}

\centering
\addtocounter{table}{-1}
\begin{minipage}[t]{\textwidth}
    \captionsetup{type=table}
    \centering
    \includegraphics[width=1.0\textwidth]{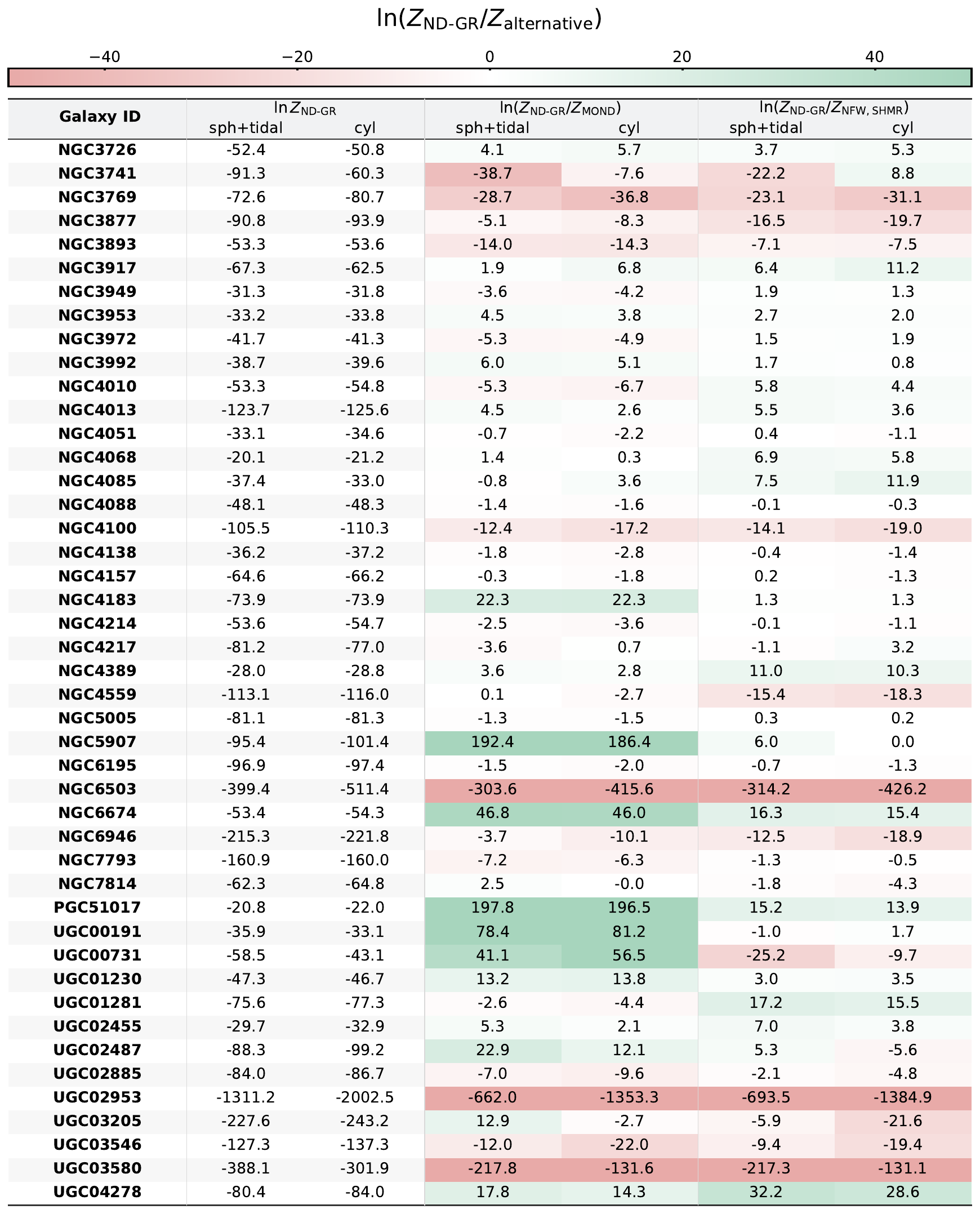}
\caption{
Logarithmic Bayesian evidences and Bayes factors for the
143 SPARC galaxies satisfying the convergence criterion.
Green favours ND-GR, while red favours MOND or \NFWSHMR.
The final row gives the number of galaxies favouring
each ND-GR model.
}
    \captionsetup{list=false}
  
\end{minipage}

\centering
\addtocounter{table}{-1}
\begin{minipage}[t]{\textwidth}
    \captionsetup{type=table}
    \centering
    \includegraphics[width=1.00\textwidth]{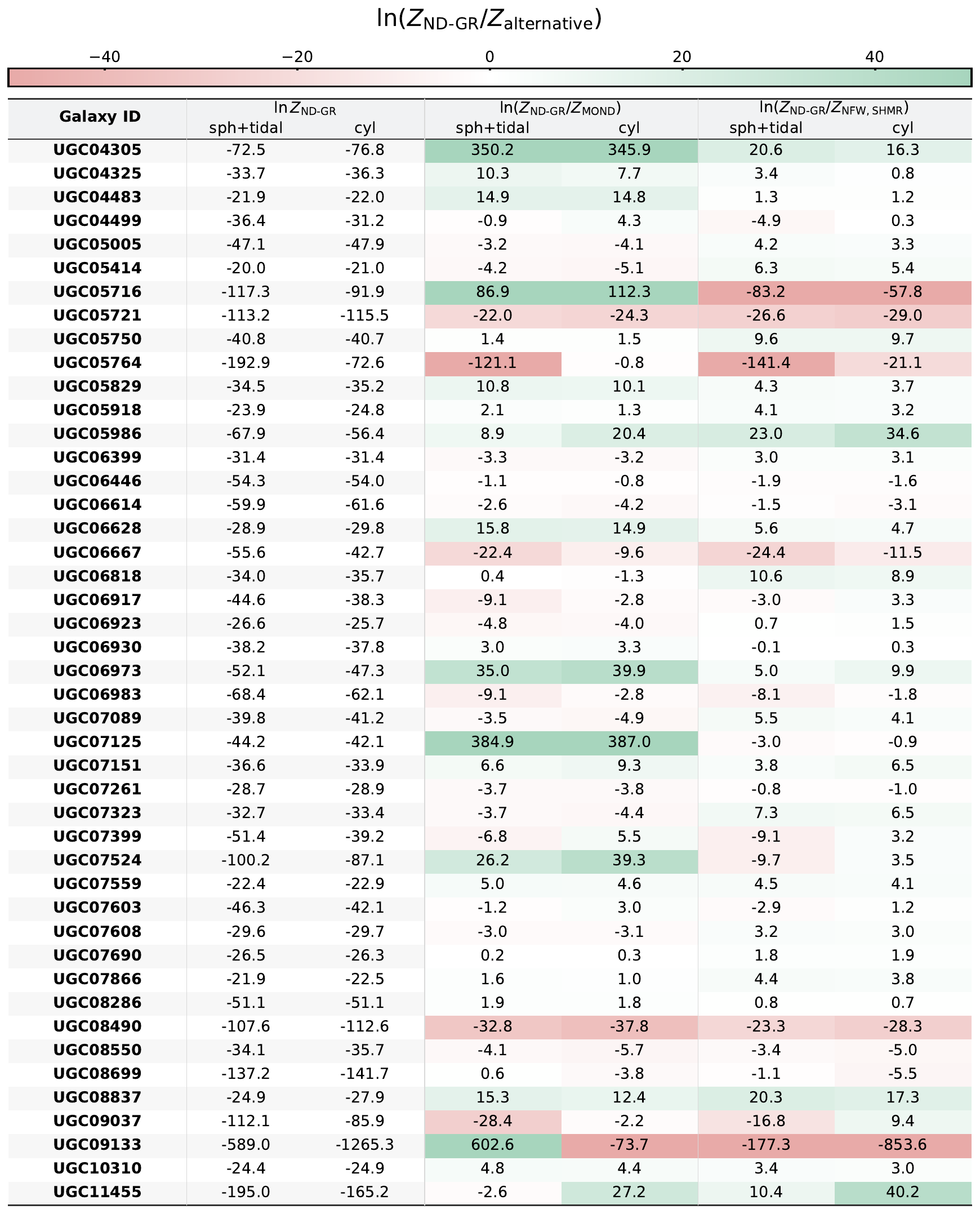}
    \captionsetup{list=false}
\caption{
Logarithmic Bayesian evidences and Bayes factors for the
143 SPARC galaxies satisfying the convergence criterion.
Green favours ND-GR, while red favours MOND or \NFWSHMR.
The final row gives the number of galaxies favouring
each ND-GR model.
}
\end{minipage}

\centering
\addtocounter{table}{-1}
\begin{minipage}[t]{\textwidth}
    \captionsetup{type=table}
    \centering
    \includegraphics[width=1.00\textwidth]{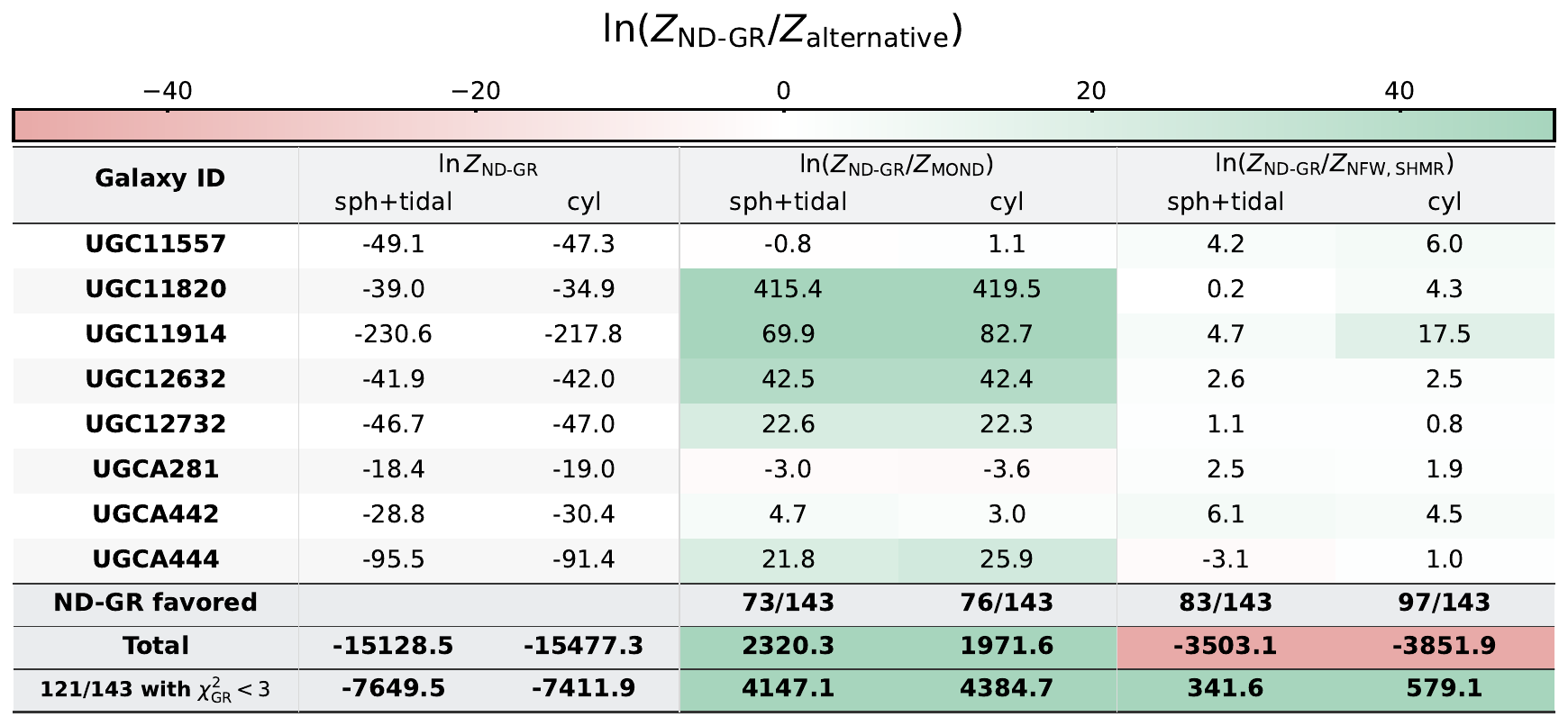}
    \captionsetup{list=false}
\caption{
Logarithmic Bayesian evidences and Bayes factors for the
143 SPARC galaxies satisfying the convergence criterion.
Green favours ND-GR, while red favours MOND or \NFWSHMR.
The final three rows give the number of galaxies favouring
each ND-GR model, the total cumulative evidence, and the cumulative evidence if we only take the 121 of 143 galaxies for which ND-GR models provide fits with a $\langle \chi^2_{\rm avg} \rangle_{\rm post}$.
}
\hspace{1ex}
\end{minipage}

\justifying The cumulative Bayesian evidences are strongly influenced
by a small subset of galaxies, particularly NGC2403,
UGC02953, NGC6503, NGC3198 and UGC09133, for which
the present ND-GR solutions produce substantial systematic
residuals. Several of these galaxies exhibit extended
approximately flat or declining rotation curves, whereas
the geometrical contribution of the interior ND-GR
solutions tends to produce an excessive rise at large
radii. This explains the substantial
difference between the median and cumulative Bayesian
evidence comparisons and motivates further investigation
of the finite-radius matching and more general
axisymmetric realizations of ND-GR.

For 22 galaxies, at least one model posterior fails to meet the $\hat{R}$ convergence criterion (Table \ref{tab:rhat}), predominantly affecting dark matter models. This may indicate that alternative density profiles, such as Einasto or generalized NFW, are more appropriate, although posterior multimodality or parameter degeneracies could also explain the lack of convergence. Further investigation is needed. For the GR models, alternative symmetries, such as ellipsoidal configurations, could be explored in future work.

\begin{table}[H]
\centering
 \begin{minipage}[t]{0.48\textwidth}
        \centering
        \begin{tabular}{lcc}
            \hline
            Galaxy & Model & $\hat{R}$ statistic \\
            \hline
            ESO116-G012 & \GRcyl   & 1.121 \\
            F563-V1     & \NFWSHMR & 1.046 \\
            IC2574      & \NFWSHMR & 2.839 \\
            IC4202      & \NFWSHMR & 1.349 \\
            NGC0891     & \NFWSHMR & 1.081 \\
            NGC2903     & \NFWSHMR & 1.829 \\
            NGC2955     & \NFWfree & 1.210 \\
            NGC5033     & \NFWSHMR & 1.101 \\
            NGC5055     & \GRtidal & 1.199 \\
            NGC5371     & \NFWSHMR & 1.568 \\
            NGC5585     & \GRcyl   & 1.282 \\
            NGC5985     & \NFWSHMR & 1.553 \\
            \hline
        \end{tabular}
    \end{minipage}%
    \hfill
    \begin{minipage}[t]{0.48\textwidth}
        \centering
        \begin{tabular}{lcc}
            \hline
            Galaxy & Model & $\hat{R}$ statistic \\
            \hline
            NGC5985     & \NFWfree & 1.160 \\
            NGC6015     & \GRcyl   & 1.602 \\
            NGC7331     & \GRcyl   & 1.083 \\
            UGC00128    & \NFWfree & 1.214 \\
            UGC02259    & \NFWfree & 1.094 \\
            UGC02916    & \NFWSHMR & 1.055 \\
            UGC02916    & \NFWfree & 1.481 \\
            UGC05253    & \NFWSHMR & 1.063 \\
            UGC06786    & \NFWSHMR & 1.208 \\
            UGC06787    & \NFWSHMR & 1.189 \\
            UGC07577    & \NFWSHMR & 1.077 \\
            UGC12506    & \NFWSHMR & 1.081 \\
            \hline
        \end{tabular}
    \end{minipage}
\caption{Maximum rank-normalised split $\hat{R}$ statistics 
for rotation-curve models that did not satisfy the 
convergence criterion ($\hat{R}<1.04$) after additional 
nested-sampling runs. The 24 galaxy--model combinations 
correspond to 22 distinct galaxies, which are excluded 
from the population-level statistical analysis.}
\label{tab:rhat}
\end{table}

\end{document}